\documentclass[11pt,letterpaper]{article}
\usepackage[letterpaper,hmargin=1.05in,top=1.12in,bottom=1.05in,includefoot,footskip=23pt]{geometry}
\usepackage[T1]{fontenc}
\usepackage{lmodern}
\usepackage[fontsize=11.2pt]{fontsize}
\usepackage[protrusion=false]{microtype}
\usepackage{graphicx,booktabs,amsmath,amssymb,amsthm,mathtools}
\usepackage{xcolor,etoolbox}
\makeatletter
\patchcmd{\l@section}{1.0em}{0.82em}{}{}
\makeatother
\definecolor{links}{RGB}{19,64,109}
\usepackage[colorlinks,linkcolor=links,citecolor=links,urlcolor=links]{hyperref}
\usepackage[all]{hypcap}
\hypersetup{pdftitle={Query Complexity and Noise Sensitivity Share a Threshold in the Binary Perceptron},
 pdfauthor={Dong Zhang, Hao Sun},
 pdfsubject={Adaptive linear measurements and prediction under noise},
 pdfkeywords={binary perceptron, query complexity, noise sensitivity, Gaussian matrices},
 bookmarksopen=false,bookmarksdepth=2,linktoc=all}
\newcommand{\areg}{\alpha_{\rm reg}}
\numberwithin{equation}{section}
\newtheorem{theorem}{Theorem}
\newtheorem{lemma}[theorem]{Lemma}
\newtheorem{proposition}[theorem]{Proposition}
\newtheorem{corollary}[theorem]{Corollary}
\theoremstyle{definition}
\newtheorem*{remark}{Remark}
\theoremstyle{plain}
\newcommand{\E}{\mathbb E}
\newcommand{\R}{\mathbb R}
\newcommand{\one}{\mathbf 1}

\newcommand{\tr}{\operatorname{tr}}
\newcommand{\op}{\mathrm{op}}
\newcommand{\diag}{\operatorname{diag}}

\DeclareMathOperator{\Var}{Var}
\allowdisplaybreaks
\usepackage{tikz}
\usetikzlibrary{arrows.meta}
\definecolor{tealB}{RGB}{0,102,100}
\definecolor{lightB}{RGB}{242,246,250}
\definecolor{rustB}{RGB}{153,63,27}
\newcommand{\testR}{\mathsf{R}}
\newcommand{\sat}{\alpha_{\rm sat}}
\newcommand{\dd}{d_{\rm H}}
\newcommand{\meas}{\mathcal T}
\newcommand{\PP}{\mathbb P}
\begin{document}
\thispagestyle{empty}
\vspace*{0.38in}
\begin{center}
{\huge\bfseries Query Complexity and Noise Sensitivity\\[5pt]
Share a Threshold\\[5pt]
in the Binary Perceptron\par}
\vspace{1.6em}
{\Large Dong Zhang\textsuperscript{\(\dagger\)}
\hspace{1.6em} Hao Sun\par}
\vspace{.75em}
{\large Tianjin University, Tianjin, China\par}
\end{center}
\vspace{1.5em}
\begingroup
\let\small\normalsize
\begin{abstract}
We prove that the Gaussian binary perceptron has the same threshold
for finding a solution with $o(N^2)$ adaptive exact linear measurements
and for predicting a solver's output from a noisy copy of the matrix.
Even with unlimited computation, this threshold is the regular
capacity (about $0.7624$) derived in our companion paper.

A solution is a vector of $N$ signs satisfying $M$ homogeneous linear
inequalities with independent standard Gaussian coefficients.
At fixed positive loads $M/N$ below the threshold, the optimal cost
of solving with high probability is $M\log^*N+O(N)$
scalar measurements or $2\log^*N+O(1)$ matrix-vector products,
where $\log^*$ is the iterated logarithm.
For each fixed positive error tolerance, our polynomial-time solver
attains both bounds with positive margin and remains predictable
under vanishing noise.

Between the regular and storage capacities, finding a solution requires
a constant fraction of the queries needed to read the matrix.
Even if the solver sees the entire matrix, prediction undergoes
a sharp transition at noise level $1/N$.
Write $\delta$ for one minus the entrywise correlation.
For a sufficiently small fixed fraction of sign errors, the optimal
joint probability of solving and predicting tends to one when $N\delta$
vanishes, stays bounded away from zero and one when $N\delta$ tends
to a positive constant, and decays as $\exp[-\Theta(N\delta)]$ when
$N\delta$ diverges. This transition persists even if the predictor first
makes a sufficiently small constant fraction of $MN$ adaptive exact
linear queries.
\end{abstract}
\endgroup
\vfill
\begingroup
\footnotesize
\setlength{\parindent}{0pt}
\hrule width .32\linewidth height .4pt
\vspace{.55em}
\makebox[1em][l]{\textsuperscript{\(\dagger\)}}Corresponding author\quad Dong Zhang
(\href{mailto:yanyandreamer@tju.edu.cn}{\texttt{yanyandreamer@tju.edu.cn}})\par
\endgroup
\clearpage
\pdfbookmark[1]{Contents}{contents}
\tableofcontents
\clearpage

\section{Introduction}\label{sec:intro}

How many measurements of a random system of inequalities suffice
to satisfy every row with one signing? If a solver sees the entire
system, can an observer with a noisy copy predict its choice?

For the Gaussian binary perceptron, both answers change at the
regular capacity, about $0.7624$ inequalities per sign.
Below this load a solver can use the optimal number of queries
and still make its output predictable under vanishing noise.
Between this load and storage capacity, finding one solution
costs a constant fraction of the measurements needed to read
the matrix. Even a solver with the entire matrix must make
a choice that is sensitive to noise.

\paragraph{Model.}
Let $G\in\R^{M\times N}$ have independent standard Gaussian entries,
$A=G/\sqrt N$ and $M/N\to\alpha>0$. We call $\alpha$ the load.
A signing $x\in\{-1,1\}^N$ is feasible if $Ax\ge0$ coordinatewise
and has margin at least $b>0$ if $Ax\ge b\one$.
Here $\one$ is the all-ones vector and $y_\pm=\max\{\pm y,0\}$
coordinatewise. High probability means probability tending to one.
A capacity is the supremum of loads at which success holds with
high probability for every such sequence. Write $\sat$ for the
Gaussian storage capacity, where only the existence of a signing matters.

Write $\areg$ for the regular capacity of Zhang and Sun \cite{Reg}.
Regularity requires a Lipschitz approximation at each fixed
accuracy with a dimension-independent Lipschitz constant
(Section~\ref{sec:bridge}). We impose no regularity on the queries
or the predictor. Figure~\ref{fig:regimes} compares the two tasks,
with $\delta$ equal to one minus the correlation of matching entries.

\begin{figure}[htbp]
\centering
\begin{tikzpicture}[x=1cm,y=1cm,font=\normalsize]
\fill[tealB!5] (0,0) rectangle (6.9,2.66);
\fill[rustB!5] (7.02,0) rectangle (13.92,2.66);
\draw[tealB,line width=1pt] (0,2.66)--(6.9,2.66);
\draw[rustB,line width=1pt] (7.02,2.66)--(13.92,2.66);
\node[tealB,font=\bfseries\boldmath] at (3.45,2.20) {$0<\alpha<\areg$};
\node[rustB,font=\bfseries\boldmath] at (10.47,2.20) {$\areg<\alpha<\sat$};
\node at (3.45,1.57) {$M\log^*N+O_\alpha(N)$ scalar queries};
\node at (10.47,1.57) {$\Theta_\alpha(N^2)$ scalar queries};
\node at (3.45,1.06) {$2\log^*N+O_\alpha(1)$ products};
\node at (10.47,1.06) {$\Theta_\alpha(N)$ products};
\node[tealB] at (3.45,.42) {Predictable for $\delta=o(1)$};
\node[rustB] at (10.47,.42) {Prediction window at $\delta\asymp N^{-1}$};
\end{tikzpicture}
\caption{Query complexity and prediction
at fixed Gaussian loads. Below $\areg$, each fixed positive Hamming tolerance
admits a polynomial-time selector predictable with high probability
when $\delta=o(1)$. Above $\areg$ and below $\sat$, even the best
selector and predictor face a transition at $\delta\asymp1/N$.}\label{fig:regimes}
\end{figure}

\subsection{The cost of finding a solution}
A scalar measurement returns $\langle Q_t,G\rangle_F$ for a chosen
$M\times N$ matrix $Q_t$. A product returns either $Av$ or $A^\top u$.
The solver learns about $G$ only through these answers. Its queries,
stopping decision and output may depend measurably on all earlier
answers and independent coins. We count worst-case queries and
allow nonuniform strategies with unlimited computation.

An arbitrarily small change in one answer may alter every later
query. This freedom leaves the threshold unchanged.

\begin{theorem}[Query capacity]\label{th:capacityB}
For Gaussian inputs the query capacities satisfy
\[
 \boxed{\alpha_{\mathrm{scalar},\,o(N^2)}
       =\alpha_{\mathrm{product},\,o(N)}=\areg .}
\]
For each fixed $\alpha>\areg$ there are $\beta,c,\varepsilon>0$
such that any solver using at most $\beta N^2$ scalar queries
or at most $\beta N$ products has probability at most $e^{-cN}$
of returning a signing with clipped deficit
\[
       V_A(x):=M^{-1}\sum_i\min\{1,((Ax)_i)_-\}\le\varepsilon .
\]
Consequently, at every fixed $\areg<\alpha<\sat$, exact feasibility
with high probability requires and admits $\Theta_\alpha(N^2)$
scalar queries or $\Theta_\alpha(N)$ products.
\end{theorem}

Reading $G$ costs $MN$ scalars or $\min(M,N)$ products.
Write $\log^*N$ for the number of natural logarithms needed
to reach a value at most one.

\begin{theorem}[The cost of satisfying every row]\label{th:countB}
At every fixed $0<\alpha<\areg$, the optimal numbers of queries
for exact feasibility with high probability are
\begin{align*}
       M\log^*N+O_\alpha(N) &\qquad\text{for scalar measurements},\\*
       2\log^*N+O_\alpha(1) &\qquad\text{for products with } A \text{ or } A^\top.
\end{align*}
One polynomial-time algorithm attains both upper bounds with a
fixed positive margin. For each fixed $\alpha>0$ there are $C_\alpha,c_\alpha>0$
such that with at most $M\log^*N-C_\alpha N$ scalar measurements
or $2\log^*N-C_\alpha$ products, success has probability at most
$\exp(-c_\alpha\sqrt N)$.
\end{theorem}

\begin{remark}[No uniform exponential rate below $\areg$]\phantomsection\label{rem:fixedbudget}
Fix $0<\alpha<\areg$. For each $\eta>0$, a strategy using
$O_{\alpha,\eta}(1)$ products succeeds with probability greater
than $e^{-\eta N}$ for all sufficiently large $N$. The same holds
with $O_{\alpha,\eta}(N)$ scalar queries. Thus neither budget in
Theorem~\ref{th:countB} admits a uniform $e^{-c_\alpha N}$ bound.
The \hyperref[proof:fixedbudget]{construction in Section~\ref*{sec:prodmajority}}
uses all reserved columns in one weighted majority step.
\end{remark}

\subsection{Predicting which solution is selected}\label{sec:predictionintro}

For an independent copy $Z$ of $G$ put
$G_\rho=\rho G+\sqrt{1-\rho^2}Z$ and $\delta=1-\rho\in[0,1]$.
Let $\dd(x,y)=\#\{j:x_j\ne y_j\}$. A selector $f$ sees all of $G$.
A predictor $g$ observes $G_\rho$. They may share independent
randomness, and both return signings. Write
\[
  P_\varepsilon(f,g;\delta)=
  \Pr\{Af(G)\ge0,\ \dd(f(G),g(G_\rho))\le\varepsilon N\}.
\]
Only the selector must satisfy the constraints. We score the predictor by Hamming distance.

\begin{theorem}[Prediction scale]\label{th:predictB}
For fixed $\alpha>\areg$ and all sufficiently small fixed
$\varepsilon>0$, there is $c>0$ such that, uniformly over
measurable $f,g$ and $0\le\delta\le1$,
\begin{equation}\label{eq:predictionB}
                 P_\varepsilon(f,g;\delta)\le 2e^{-cN\delta}.
\end{equation}
If also $\alpha<\sat$, a selector attains a fixed positive margin
with high probability and admits, for each $\delta$, a predictor
with $P_\varepsilon(f,g;\delta)\ge c_1e^{-C_1N\delta}$ for constants
$c_1,C_1>0$ independent of $N,\delta$. For $N\delta\to0$ one can
attain probability tending to one. Section~\ref{sec:matchnoise} constructs the selector.

The same bounds hold for independent standardized uniformly
subgaussian entries when $g$ observes $G$ with each entry
independently redrawn from its own law with probability $\delta$.
For Gaussian inputs at $0<\alpha<\areg$, each $\varepsilon>0$
admits a polynomial-time selector attaining both query bounds
in Theorem~\ref{th:countB}. Running the same algorithm on the
noisy copy with shared coins gives $P_\varepsilon\to1$ whenever
$\delta\to0$. The additive terms in the two query bounds can
depend on $\varepsilon$ (Corollary~\ref{cor:jointsolver}).
\end{theorem}

\paragraph{Two signings that solve both instances.}
Fix $\areg<\alpha<\sat$ in the Gaussian model. Let $f$ be any
selector that attains a fixed margin $b>0$ with high probability.
Run it on $G$ and $G_\rho$ with the same seed. At $\delta=N^{-1/2}$,
with high probability \emph{both outputs solve both instances,
yet differ in $\Omega(N)$ signs}.

Indeed, given $G$ and the seed, if $Af(G)\ge b\one$ then each
field of $G_\rho f(G)/\sqrt N$ is Gaussian with mean at least
$\rho b$ and variance $1-\rho^2$. A union bound puts the chance
of any violation below $M\exp[-\rho^2b^2/(2(1-\rho^2))]=o(1)$.
Exchangeability gives the other direction. By \eqref{eq:predictionB}
with $g=f$, the probability of $\dd(f(G),f(G_\rho))\le\varepsilon N$
is at most $2e^{-c\sqrt N}+o(1)$ for small fixed $\varepsilon$.

\paragraph{Combining exact and noisy observations.}
Can the predictor use exact queries to learn which part of the
matrix determines the choice? The next theorem allows a record
of exact answers before the noisy copy arrives.

\begin{theorem}[Prediction after exact measurements]\label{th:bothB}
Fix a Gaussian load $\alpha>\areg$. For some $\beta,c>0$ and
all sufficiently small fixed $\varepsilon>0$ the following holds. Form a
record $\meas(G)$ of at most $\beta N^2$ adaptive exact scalar
queries \emph{before} seeing $G_\rho$. For arbitrary measurable
$f,g$ with shared independent coins,
\begin{equation}\label{eq:bothB}
 \Pr\{Af(G)\ge0,\ \dd(f(G),g(\meas(G),G_\rho))\le\varepsilon N\}
     \le 2\exp(-cN\delta).
\end{equation}
The selector has full access to $G$. For $\areg<\alpha<\sat$
the negative logarithm of the supremal probability in \eqref{eq:bothB} is
of order $N\delta$ whenever $N\delta\to\infty$.
\end{theorem}

At $\rho=0$, having both parties return the query solver's output
recovers the scalar feasibility bound. For clipped deficit use
Theorem~\ref{th:hybrid} and $D_{\alpha,A}\le2V_A$ (Section~\ref{sec:target}).

Write $P^*_{\varepsilon,N}(\delta;\beta)$ for the supremum in
\eqref{eq:bothB} over all admissible rules. For independent replacement
use the same notation with $\beta=0$ and the observation of
Theorem~\ref{th:predictB}. Fix the input law in each case.

\subsection{The critical window and two consequences}
At $\delta=\lambda/N$ the bound $2e^{-c\lambda}$ exceeds one for small $\lambda$.
A direction of large posterior variance gives a strict bound for every $\lambda>0$.

\begin{corollary}[Strict prediction window]\label{cor:window}
Fix $\alpha>\areg$. There are $\beta_0,\varepsilon_0,c,C>0$ such
that the following holds for Gaussian noise with
$0\le\beta\le\beta_0$ and for independent replacement as in
Theorem~\ref{th:predictB} with $\beta=0$. For all large $N$,
$0<\varepsilon\le\varepsilon_0$ and $0<\delta\le1$,
\begin{equation}\label{eq:strictgap}
 P^*_{\varepsilon,N}(\delta;\beta)
       \le 1-c\exp\!\left(-\frac C{N\delta}\right).
\end{equation}
If $\areg<\alpha<\sat$, then for every fixed $\lambda>0$
and every such fixed $\varepsilon,\beta$,
\begin{equation}\label{eq:critical}
 \boxed{\displaystyle
  0<\liminf_{N\to\infty}P^*_{\varepsilon,N}(\lambda/N;\beta)
   \le\limsup_{N\to\infty}P^*_{\varepsilon,N}(\lambda/N;\beta)<1 .}
\end{equation}
The same $\varepsilon_0$ works for every $\lambda$. The liminf
is at least $c_\varepsilon e^{-C_\varepsilon\lambda}$.
For $0<\lambda\le1$, writing $P_N^*=P^*_{\varepsilon,N}(\lambda/N;\beta)$,
\begin{equation}\label{eq:smallwindow}
 c e^{-C/\lambda}\le\liminf_N(1-P_N^*)
 \le\limsup_N(1-P_N^*)\le C_\varepsilon\sqrt\lambda .
\end{equation}
\end{corollary}

Sections~\ref{sec:matchnoise} and~\ref{sec:window} prove the bounds.
The same variance estimate gives a local version of the example in
Section~\ref{sec:predictionintro}. Below, $c,\beta_0$ are small and $C$ is large.

\begin{corollary}[Local changes with common solutions]\label{cor:localfront}
Let $\alpha>\areg$. Suppose a signing rule $f$ has fixed margin $b>0$
throughout a measurable set $E$ of
probability at least a fixed $p>0$. There are $G,H\in E$ such that
\emph{both signings solve both instances} and
$\dd(f(G),f(H))\ge cN$. For Gaussian inputs, given any deterministic strategy using
at most $\beta_0N^2$ adaptive scalar queries, we may choose the pair so that
\[
   \|G-H\|_F\le C/\sqrt N,\qquad \meas(G)=\meas(H).
\]
For independent standardized uniformly subgaussian inputs,
there is a pair differing on at most $C\sqrt N$ entries, each by
at most $C$, with at most $C\log N$ changes per row or column.
Here the entrywise bounds replace the Gaussian distance and
transcript conditions.
\end{corollary}

A polynomial of large degree can have a single Hermite term.
Even allowing arbitrarily high degree, a short expansion cannot
approximate a successful selector above $\areg$.

\begin{corollary}[Exponentially many Hermite terms]\label{cor:sizefront}
Fix $\alpha>\areg$ and $0<p\le1$ in the Gaussian model. Assume
$\Pr\{Af(G)\ge0\}\ge p$ for a signing rule $f$ and a vector
polynomial $P$ satisfies $\E\|P-f(G)\|^2\le\epsilon N$.
For sufficiently small fixed $\epsilon>0$, after any orthogonal
change of coordinates on the raw entries,
\[
 \#\{\nu:\text{the product Hermite coefficient of }P
                    \text{ at }\nu\text{ is nonzero}\}\ \ge\ e^{cN}.
\]
The bound is uniform in degree. On the orthogonal complement of
the measured span we may choose the basis and coefficients from
a transcript of at most
$\beta_0N^2$ adaptive scalar measurements. Under the same
unconditional mean square error bound, the size lower bound
then holds with probability at least $p/2$ over the record.
\end{corollary}

\begin{proof}[Proof of Corollaries~\ref{cor:localfront} and~\ref{cor:sizefront}]
Take $D=\log(1/p)$ in Theorem~\ref{th:localchange}.
The perturbations change each normalized row field by at
most $C/\sqrt N$ and $C^2\log N/\sqrt N$, respectively.
Both are less than $b$ for large $N$. For the second corollary
apply Theorem~\ref{th:hermitesparse} and
Corollary~\ref{cor:hybsparse}, using $D_{\alpha,A}(x)=0$ for feasible
signings (Section~\ref{sec:target}). Take $\beta_0$ small enough for both applications.
\end{proof}

In the interval $\areg<\alpha<\sat$, the optimal approximation
degree at sufficiently small fixed error is $\Theta(N)$ by
Corollary~\ref{cor:sharplow} and Theorem~\ref{th:noisematch}.
Above $\areg$, rounding a degree-$o(N)$ polynomial $P$ with
$\E\|P\|^2=O(N)$ at independent uniform thresholds in $[-1,1]$
succeeds with probability $o(1)$ even at zero margin
(Corollary~\ref{cor:roundlow}).

\paragraph{Notation.}
In proofs $a$ denotes the limiting load $\alpha$. The cube is
$[-1,1]^N$. Norms are Euclidean for vectors, Frobenius ($\|\cdot\|_F$)
or operator ($\|\cdot\|_{\op}$) for matrices. Write $\phi,\Phi$ for
the standard normal density and distribution function. Uniform
subgaussianity means $\sup_{N,i,j}\E e^{G_{ij}^2/K^2}\le2$ for some
fixed $K$. Constants may depend on $K$, the load and fixed tolerances.
Asymptotic probability bounds hold for all sufficiently large $N$.

\subsection{Why the two thresholds coincide}\label{sec:strategy}

\begin{figure}[p]
\subsection*{Proof roadmap}
\addcontentsline{toc}{subsection}{Proof roadmap}
\begingroup
\newcommand{\routesec}[1]{\S\ref{#1}}
\newcommand{\routesecs}[2]{\S\S\ref{#1}--\ref{#2}}
\newcommand{\routehead}[3]{{\color{#1}\bfseries #2}\hfill{\normalsize #3}\par\smallskip}
\newcommand{\routebox}[5]{%
  \fill[#3!5] (#1,#2) rectangle ++(7.75,-#4);
  \draw[#3,line width=1.05pt] (#1,#2) -- ++(7.75,0);
  \node[anchor=north west,text width=7.23cm] at (#1+.25,#2-.20) {#5};}
\newcommand{\routewide}[3]{%
  \fill[links!5] (0,#1) rectangle ++(16.02,-#2);
  \draw[links,line width=1.05pt] (0,#1) -- ++(16.02,0);
  \node[anchor=north west,text width=15.48cm] at (.28,#1-.20) {#3};}
\noindent\makebox[\linewidth][c]{%
\begin{tikzpicture}[x=1cm,y=1cm,
 every node/.style={inner sep=0pt,outer sep=0pt,align=left,font=\normalsize},
 pathproof/.style={-{Stealth[length=4.5pt,width=4.6pt]},line width=.82pt,links!80}]
\routewide{0}{2.98}{%
 \routehead{links}{The regular capacity test $\testR(a)$}{\routesec{sec:bridge}\quad Eq.~\eqref{eq:identify}\quad\cite[Thm.~3]{Reg}}
 The correction $D$ to a Brownian row field $Z$ must give $Z_1+D\ge0$.
 The column variance must cover the full cost and the cost remaining at each $t$.%
 \[
 a\,\E D^2\le\int_0^1 h^2,\qquad
 a\,\E(D-\E[D\mid Z_{\le t}])^2\le\int_t^1 h^2
 \quad (0\le t\le1).
 \]}
\foreach \xx in {3.875,12.145} {
 \draw[pathproof] (\xx,-3.00) -- (\xx,-3.46);
 \draw[pathproof] (\xx,-5.69) -- (\xx,-6.15);
 \draw[pathproof] (\xx,-8.38) -- (\xx,-8.84);}
\routebox{0}{-3.51}{tealB}{2.16}{%
 \routehead{tealB}{Exact products}{\routesec{sec:products}}
 Compare row costs with column gains after each block of Gaussian
 innovations.}
\routebox{8.27}{-3.51}{rustB}{2.16}{%
 \routehead{rustB}{Noisy observations}{Apps.~\ref{sec:bulk}, \ref{sec:predict}, \ref{sec:resampling}}
 Reveal a few bits of the selected signing.
 Control its conditional mean to get the first exponent $N\delta^K$.}
\routebox{0}{-6.20}{tealB}{2.16}{%
 \routehead{tealB}{Scalar queries}{\routesec{sec:msim}, App.~\ref{sec:mgmatrix}}
 Simulate the record exactly in law. An operator norm bound transfers
 the lower bound in Theorem~\ref{th:capacityB}.}
\routebox{8.27}{-6.20}{rustB}{2.16}{%
 \routehead{rustB}{Doubling noise time}{\routesec{sec:sharpnoise}}
 Compare conditional means across noise levels to improve the exponent
 to $N\delta$ in Theorem~\ref{th:predictB}.}
\routewide{-8.89}{1.84}{%
 \routehead{links}{Exact queries before Gaussian noise}{\routesec{sec:hybrid}\quad Theorem~\ref{th:bothB}}
 Fix the measured projection. Bound the known shifts and the remaining correction
 together by \eqref{eq:hybproj}, then apply doubling and simulation.}
\node[anchor=west,font=\normalsize\bfseries] at (0,-11.31) {Matching constructions};
\routebox{0}{-11.78}{tealB}{2.56}{%
 \routehead{tealB}{Optimal counts}{\routesecs{sec:prodrounds}{sec:scalarcount}\quad Thms.~\ref{th:capacityB}--\ref{th:countB}}
 Use fresh columns to correct the last violations.
 Count forward runs or scalar batches for the lower bounds.}
\routebox{8.27}{-11.78}{rustB}{2.56}{%
 \routehead{rustB}{Predictable choices}{\routesec{sec:matchnoise}\quad Thms.~\ref{th:predictB}--\ref{th:bothB}}
 Repair a maximizer of a random score.
 Shifting the field gives success at least $c e^{-CN\delta}$ below $\sat$.}
\node[anchor=west,font=\normalsize\bfseries] at (0,-14.92) {What follows from the prediction bounds};
\routewide{-15.39}{3.37}{%
 \routehead{links}{The window and local changes}{\routesec{sec:window}, App.~\ref{sec:sensitivity}\quad Corollaries~\ref{cor:window}--\ref{cor:localfront}}
 Lemma~\ref{lem:postdir} gives a direction of large conditional variance. It yields a strict prediction
 gap for both channels and distant outputs on nearby inputs.\par
 \smallskip
 \routehead{links}{Polynomial algorithms and approximation}{App.~\ref{sec:rotated}\quad Corollaries~\ref{cor:sizefront}, \ref{cor:roundlow}}
 Shared thresholds give a degree bound. Approximation needs $e^{cN}$ product Hermite
 terms after any orthogonal change of input coordinates.}
\end{tikzpicture}}
\par
\endgroup
\caption{The two proofs meet in Theorem~\ref{th:bothB}.
Below $\areg$, one solver attains the optimal query counts and
is predictable under vanishing noise
(Corollary~\ref{cor:jointsolver}). Above $\areg$, a short exact record
leaves the critical noise scale unchanged up to storage capacity.}\label{fig:roadmap}
\end{figure}
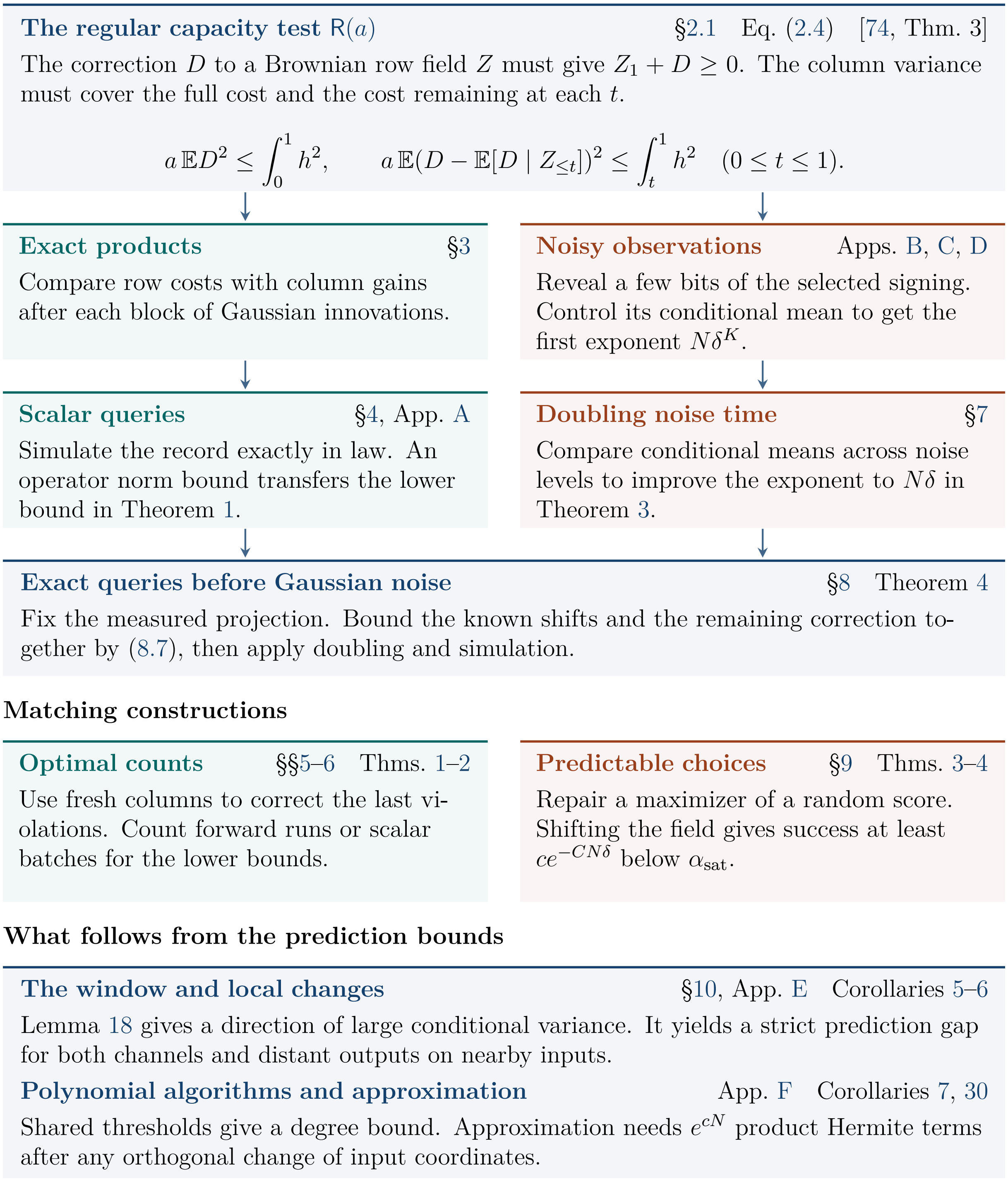

Both the exact transcript and the noisy observation constrain
the variance available to correct a row. The same constraint
characterizes regular capacity \cite[Theorem~3]{Reg}.
Proposition~\ref{prop:intrinsic} states the common implication.
Figure~\ref{fig:roadmap} shows how to prove it in the two models.

\paragraph{What remains unknown.}
Consider a sign $S$ and the information $\mathcal F$ revealed
so far. If $t=\E[(\E[S\mid\mathcal F])^2]$, then
$\E\operatorname{Var}(S\mid\mathcal F)=1-t$.
Only part of this variance can correct a particular row.
The amount depends on how the variance is distributed among the
columns. Section~\ref{sec:bridge} expresses it as
$\int_t^1 h^2\le1-t$. The remaining correction must fit within
this bound \emph{for every $t$}. A bound on total cost would miss
the case where the solver learns which rows need correction only
after fixing most of the signs.

\paragraph{What an exact transcript determines.}
Forward products reveal Gaussian innovations on the rows.
Transpose products direct some of the remaining column variance
toward rows the solver has observed. The final signing may depend
on all the answers at once. Section~\ref{sec:products} compares
row and column variances uniformly over these final choices.

\paragraph{How to simulate a discontinuous strategy.}
Rounding a single answer can change the solver's output completely.
Theorem~\ref{th:msim} simulates the entire transcript
with its exact law. For a small fixed $b>0$, a strategy making
$k\le b^{5/2}N^2$ scalar queries costs at most $2k/(b^{3/2}N)$
products in the simulation. The two normalized designs differ by
$O(b^{1/8})$ in operator norm with exponentially high probability.
This controls the change in average deficit for the
\emph{same} signing, so \eqref{eq:prodcolumn} and \eqref{eq:prodrow} apply.

\paragraph{Why the last violated row costs more.}
At and below $\areg$, a constant number of alternating products
suffices at any fixed accuracy in mean squared deficit
\cite[Lemma~10]{Reg}. A single violated row can escape this guarantee.
Below $\areg$ we reserve a small fraction of the columns, choose
their signs in blocks by transpose products and update the margins
by forward products. From an unused fraction $r$ we can leave
about $\exp(-r^{-1/3})$ for the next step before the final cutoff.
This gives $\log^*N+O_\alpha(1)$ steps.
Conversely, Section~\ref{sec:prodlower} bounds how fast the distance
to the forward span can shrink. Each new forward run needs an
intervening transpose product, giving the factor two.
Section~\ref{sec:scalarcount} counts batches of nearly $M$ scalar
queries by an analogous argument.

\paragraph{What a noisy observation leaves uncertain.}
On the event of successful prediction, the observer nearly knows
the selected signs. We reveal a few additional bits of the output
to control the remaining fluctuations in every direction.
The joint spectral inequality of \cite[Lemma~22]{Reg} then bounds
how much the conditional mean can shift the rows and reduce their
noise. We extend the argument to the law conditioned on success
and to fractional outputs that can still be completed. This gives
a first probability bound with exponent $N\delta^K$.

\paragraph{From a power of the noise to the sharp exponent.}
Draw two inputs conditionally independently given the same noisy
copy. If both predictions succeed, the two signings are close.
Under the original law, reversibility doubles the noise time
between these inputs. Section~\ref{sec:sharpnoise} controls
the entropy cost of conditioning at each doubling and obtains
the exponent $N\delta$. With an exact record, the known row shifts
interact with the later drift. Section~\ref{sec:hybrid} bounds
their combined cost in \eqref{eq:hybproj} and applies doubling in
the unmeasured subspace.

At $\delta=\lambda/N$, a direction of large conditional variance
gives the strict gap in Corollary~\ref{cor:window}, even for
$\lambda$ so small that $2e^{-c\lambda}>1$.

% A single-page vector figure. All section and result numbers are live links.
\clearpage

\subsection{Related work}\label{sec:related}

At zero margin, the threshold depends on what a solver can
observe and when it must commit to its signs.
\begin{center}
\normalsize
\begin{tabular}{@{}lll@{}}
\toprule
Task & Restriction & Load threshold\\
\midrule
Online signing & Sign each column on arrival
 & $\alpha_{\rm on}\in(0.32747,0.36664)$ \cite{JL}\\
Regular signing & Lipschitz approximation
 & $\areg\simeq 0.7624$ \cite{Reg}\\
Adaptive queries & $o(N^2)$ scalars or $o(N)$ products
 & $\areg$ (Theorem~\ref{th:capacityB})\\
Storage & Existence of a signing
 & $\sat\simeq0.8330786$ \cite{Shmalo}\\
\bottomrule
\end{tabular}
\end{center}

\paragraph{Storage.}
Following Gardner and Derrida \cite{GD}, Krauth and M\'ezard
\cite{KM} predicted the Ising threshold. Rigorous work includes
half-cube intersection bounds \cite{AT,KR}, a small-load
free-energy formula \cite{BNSX}, sharp thresholds \cite{NS,Xu}
and universality \cite{NS}. Ding and Sun \cite{DS} and Huang
\cite{Huang} proved conditional lower and upper bounds at the
predicted value. Shmalo \cite[Theorem~1.1]{Shmalo} reports a
computer-assisted verification placing $\sat$ in
$[0.833078599,0.833078600]$, about $0.0707$ above the query
threshold using the bounds of Zhang and Sun \cite[Theorem~1]{Reg},
\[
                  0.7624006147\le\areg<0.7624262932 .
\]
These numerical estimates locate the interval $\areg<\alpha<\sat$.
Our probability bounds use the variational characterization of
$\areg$ and the definition of $\sat$. They do not depend on the
precision of either numerical estimate.

\paragraph{Information and commitment.}
Jo and Lee \cite[Theorems~1.1 and~1.2]{JL} characterize the online
threshold by Brownian control. Their solver sees each column in
full but must sign it immediately. Our solver may mix all columns
in a query and defer all signs. For example, one transpose product
tests a block against the current deficits in
Section~\ref{sec:prodmajority}. Online discrepancy instead
controls two-sided imbalance \cite{GKPXDisc,JLDisc}.

\paragraph{Constructing a signing.}
Full-information approaches include message passing for discrete
synapses \cite{MaxSum,BBBZ}, successive blocks \cite{KR},
discrepancy algorithms \cite{LSZ} and iterated linear programs
\cite{ZL}. Partial coloring \cite{Bansal,LM,Rothvoss} is also useful
when a repair must change few coordinates
(Section~\ref{sec:repair}). We count the products used in initialization as well
as correction. Related work asks which variance profiles yield
optimal spectral rounding \cite{RoundingPrep} and how capacity
depends on the fraction of squared norm supplied by the spectral
walk after unrestricted initialization \cite{TailPrep}.

\paragraph{Projection pursuit and regularity.}
A typical direction can give nearly Gaussian projections
\cite{Meckes}, yet data-dependent directions can be exceptional
\cite{MZ}. Montanari and Zhou \cite{MZalg} study iterative
algorithms on the sphere. Huang, Sellke and Sun \cite{HSS}
characterize projection laws of dimension-free Lipschitz algorithms
on the sphere and, with approximation, the cube. Their methods
include branching \cite{HS} and incremental forms of approximate
message passing \cite{BM,BMN,DMM}. Related constructions appear
in spin glasses \cite{AMS,MontSK} and the negative spherical
perceptron \cite{EAS}.

Zhang and Sun \cite[Theorem~3]{Reg} identify regular capacity
directly through the remaining variance of one column and one row.
We use their fixed-accuracy initialization \cite[Lemma~10]{Reg}
and joint spectral inequality \cite[Lemma~22]{Reg}.
The latter permits directions chosen from the matrix provided
the accumulated covariance has operator norm $o(N)$ and trace
$O(N)$. For a Lipschitz map, a bound on its derivative controls
the covariance. Here the selector may be any measurable function.
We obtain the covariance bound after conditioning on successful
prediction and revealing a small number of output bits
(Appendix~\ref{sec:pin}). The resulting process has a matrix drift
and can end at a fractional vector. Appendix~\ref{sec:revpath}
treats both changes.

\paragraph{Matrix queries and sensing.}
Bilinear queries \cite{RWZ} and quadratic trace probes \cite{WWZ}
are scalar measurements. Matrix-vector oracles \cite{SWYZ}
also feature in eigenvector lower bounds \cite{SAR}. Hardt and Woodruff \cite{HW} adapt the input to a fixed sketch.
Here the input stays fixed and the queries adapt.

Kacham and Woodruff \cite{KW} bound the rounds and measurements
needed to recover a low-rank signal from noisy linear observations.
We seek one signing from exact measurements of an unplanted
Gaussian matrix. Theorem~\ref{th:msim} reproduces the scalar
transcript law using products on a nearby matrix. The last
violated row requires a separate argument
(Sections~\ref{sec:prodrounds}--\ref{sec:scalarcount}).

\paragraph{Geometry and selection.}
Entropy and computational difficulty \cite{HK,HWK} motivate the
study of dense regions and low-loss paths \cite{Dense,LocalEntropy,Barbier}.
Efficient algorithms can reach rare connected clusters
\cite{ALSCluster}. Other work studies isolated solutions under
stable \cite[Theorem~1.4]{GHLS} or online choices \cite{LSOnline}
and solutions at prescribed distances from a reference
signing \cite{GeometryPrep}. Our prediction bounds cover every
selector. In Corollary~\ref{cor:localfront} both outputs even
remain feasible on both inputs.

For symmetric constraints, related questions include capacity
and contiguity \cite{ALS,APZ}, freezing and atypical clusters
\cite{BEKZ,PX}, and stable search and sampling \cite{EAG,GKPX}.
The window in \cite{Altschuler,SS} varies the constraint count
near capacity. We vary noise at fixed load.

\paragraph{Noise and polynomial representations.}
Noise sensitivity \cite{BKS,KK}, Gaussian stability \cite{MN}
and disorder chaos \cite{Chatterjee} compare correlated inputs.
We allow distinct selection and prediction rules. Reverse
hypercontractivity applies to the Gaussian residual \cite{Borell}
and, via Section~\ref{sec:replacementgap}, to unrevealed product
coordinates \cite{MOS}.

Low-degree bounds concern optimization \cite{GJW,Wein}, stable
local optima \cite{HSLow} and estimation \cite{SW}.
Corollary~\ref{cor:roundlow} treats the random thresholds of
\cite[Eq.~(1.5)]{HSLow} at zero margin. Degree alone allows
short chaos expansions \cite{LMS}. Appendix~\ref{sec:rotated}
excludes them even in a basis chosen from the exact record.

\section{Remaining variance after partial observations}\label{sec:regular}

An exact query reveals a linear functional of the matrix.
A noisy observation gives partial information about every entry.
In both cases we ask whether the information still hidden can
suffice to complete a fractional vector to a feasible signing.

\subsection{The regular capacity and its variance test}\label{sec:bridge}
A Gaussian load is regularly attainable if for each $\eta>0$
a polynomial-time solver finds, with high probability, a feasible
signing within $\eta\sqrt N$ of a map $F_N$ satisfying
$\E\|F_N\|^2=N$ and $\operatorname{Lip}(F_N)\le L_\eta$ uniformly
in $N$. The map acts on the raw matrix and independent auxiliary
Gaussians. Further independent seeds are allowed with both bounds
conditional on the seed. The solver may depend on $\eta$.
Write $\areg$ for the supremum of these loads, as in \cite{Reg}.
The approximating map need not be evaluated by the solver.

We use the characterization in \cite[Theorem~3]{Reg}. We give
the definitions here because our observation processes can start
or end partway through the variance allocation.

\paragraph{The law of a sign coordinate.}
A conditional mean lies in $[-1,1]$ and becomes a sign at the end
of the observation process. We allow any starting law $\mu_0$
on this interval so that the same definition applies after a
partial observation.
Set $r_*=1-\int x^2\,d\mu_0(x)$. A column pair consists of a
weakly continuous family $(\mu_u)_{0\le u\le1}$ of coordinate laws
and a measurable family $(K_u)_{0\le u\le1}$ of probability measures
on $[-1,1]$ describing the allocation of variance. We require
\begin{equation}\label{eq:fp}
 \int f\,d\mu_u-\int f\,d\mu_0
 =\frac{r_*}{2}\int_0^u\int f''(x)\,dK_s(x)\,ds
 \qquad(f\in C^2([-1,1])) .
\end{equation}
In particular $\int(1-x^2)d\mu_u=r_*(1-u)$ and $\mu_1$ is
supported on the two signs. Use the affinity
\[
 h(u)=\int\sqrt{d\mu_u\,dK_u},
\]
defined by taking both densities relative to their sum. This
notation includes singular rate measures. For example a diffusion
$dX_u=\sqrt{r_*}w_u\,dW_u$ with $\E w_u^2=1$ gives the rate
measure $\E[w_u^2\one_{\{X_u\in dx\}}]$.

In second-moment time $t=1-r_*+ur_*$ the coefficient of the second
derivative is $1/2$ when $r_*>0$. Here $t=\int x^2\,d\mu_u$.

\paragraph{The correction of a row.}
Start all coordinates at zero. Set $\mu_0=\delta_0$, $r_*=1$
in \eqref{eq:fp} and write $t$ for time, so $\int x^2d\mu_t=t$.
For a Brownian motion $Z$ in its natural filtration, constant $x$ and
square-integrable predictable $v$, define the margin $Y_t$, row cost
$b(t)$ and available column variance $c(t)$ by
\[
 Y_t=x+Z_t+\int_0^t v_s\,dZ_s,\quad
 b(t)=a\E v_t^2,\quad c(t)=h(t)^2 .
\]
We ask for $Y_1\ge0$ almost surely and
\begin{equation}\label{eq:carry}
   a x^2+\int_0^1 b\le \int_0^1 c,\qquad
   L(t):=\int_t^1(c-b)\ge0\quad(0\le t\le1).
\end{equation}
For $D=Y_1-Z_1$, write $\E_tD=\E[D\mid Z_{\le t}]$.
It\^o's isometry gives the equivalent conditions
\begin{equation}\label{eq:terminal}
  a\E D^2\le\int_0^1 h^2,\qquad
  a\E(D-\E_tD)^2\le\int_t^1 h^2 .
\end{equation}
The first includes the squared mean $(\E D)^2=x^2$.
The second bounds the expected conditional variance remaining at $t$.
Brownian martingale representation recovers $v$ from $D$.

Write $\testR(a)$ if some column pair starting at $\delta_0$ and
some $D\in L^2(\sigma(Z_{\le1}))$ satisfy $Z_1+D\ge0$ almost surely
and \eqref{eq:terminal}. By \cite[Theorem~3 and Eq.~(2.5)]{Reg},
for every positive load $a$,
\begin{equation}\label{eq:identify}
        \boxed{\testR(a)\quad\Longleftrightarrow\quad a\le\areg .}
\end{equation}
In particular the variance test holds at equality.

\paragraph{Passing to a limit.}
We use the compactness argument of \cite[Section~2.3]{Reg}
also for constraints with errors tending to zero.
Equation~\eqref{eq:fp} gives subsequential uniform weak convergence
of the state laws and weak convergence of the space-time rate
measures. On every interval $I$,
\[
 \int_I h^2=\inf_{z>0}\int_I\mu_t(z(t,\cdot))K_t(1/z(t,\cdot))\,dt ,
\]
where $z$ is continuous and $\mu(f)=\int f\,d\mu$.
The right side is upper semicontinuous, including for singular
rates. On canonical Wiener space, a uniform total cost bound
gives weak $L^2$ compactness of $D$. Both costs in
\eqref{eq:terminal} and the mean negative part of $Z_1+D$ are
weakly lower semicontinuous. Thus a single weak limit satisfies
all the inequalities when the errors and the mean negative
part vanish.

\subsection{Which fractional outputs can still be completed?}\label{sec:target}
Conditional means of signings need not be signings. For example,
two independent completions of an observation may give different
signs in the same coordinate. We test a conditional mean by asking
whether its column and row laws admit a continuation. This uses
the continuation in \cite[Eq.~(2.2)]{Reg}, with the initial
row field kept on its original scale.

At column second moment $Q<1$,
take $r_*=1-Q$, an initial row field $U$ and a Brownian motion
$B$ independent of $U$. A continuation consists of a column pair and a row
volatility progressively measurable in $(U,B)$, satisfying
\begin{equation}\label{eq:capacity}
  0\le\sigma_u\le1,\qquad U+\sqrt{r_*}\int_0^1\sigma_u\,dB_u\ge0
  \quad\text{a.s.},\qquad
      a\E(1-\sigma_u)^2\le h(u)^2\quad\text{a.e.}
\end{equation}
For $x\in[-1,1]^N$ define $\mu_x=N^{-1}\sum_j\delta_{x_j}$ and
$\nu_{A,x}=M^{-1}\sum_i\delta_{(Ax)_i}$.
Let $\mathcal S_a$ be the set of pairs of laws on $[-1,1]$ and
$\R$ with finite second moments that admit such a continuation,
taking the first law as $\mu_0$ and the second as the law of $U$.
At $Q=1$ we require only that the row law be nonnegative.
Use the sum of bounded Lipschitz distances (test functions bounded
by one with Lipschitz constant at most one). Define
$D_{a,A}(x)=\operatorname{dist}((\mu_x,\nu_{A,x}),\mathcal S_a)$.
Pairing corresponding rows gives, uniformly on the cube,
\[
 |D_{a,A}(x)-D_{a,A'}(x)|\le \frac{\|(A-A')x\|}{\sqrt M}
                  \le\sqrt{N/M}\,\|A-A'\|_{\op}.
\]
For signings, clipping negative fields to zero gives $D_{a,A}(x)\le2V_A(x)$.
This comparison lets us prove the query and prediction bounds for
the same target, even when intermediate estimates lie in the cube.

The set $\mathcal S_a$ is closed under weak convergence whenever
the limiting row law has finite second moment. To prove this,
take increasing row quantiles
on a common uniform variable. They converge almost surely,
and the continuation volatilities $\sigma_u$ have a subsequential weak $L^2$ limit
with the required budget by the compactness argument of Section~\ref{sec:bridge}.
The factor $\sqrt{1-Q}$ in \eqref{eq:capacity}
converges by boundedness of the column coordinates. The terminal inequality passes
to the limit by testing against bounded nonnegative tests restricted
to increasing sets of initial quantiles on which convergence is
uniform, by Egorov's theorem. Project the volatility onto the filtration of the
limiting initial field and Brownian motion by conditional expectation. The case $Q\to1$ follows directly, as all initial
row laws are nonnegative by conditional expectation. This proves
the closure assertion.

\subsection{A necessary condition for partial information}
\label{sec:intrinsic}

The next proposition gives a common necessary condition for
success in the two models. At $\delta=1$ the noisy copy is
independent of the input and the two probability scales agree.

\begin{proposition}[Observation and prediction force the same test]
\label{prop:intrinsic}
Fix $M/N\to a>0$. Either condition below along a subsequence
for some deterministic $\eta_N\downarrow0$ implies $\testR(a)$.
\begin{enumerate}
\item On Gaussian inputs a strategy using $o(N^2)$ scalar measurements
or $o(N)$ products returns a signing $x$ with $V_A(x)\le\eta_N$
with probability $\exp(-o(N))$.
\item In either model of Theorem~\ref{th:predictB}, take
$N\delta\to\infty$. The selected signing $x$ and prediction $\widehat x$
satisfy $V_A(x)\le\eta_N$ and $\dd(x,\widehat x)\le N\eta_N$
jointly with probability
$\exp(-o(N\delta))$. In the Gaussian case the predictor may first
collect an exact record of $o(N^2)$ scalar measurements as in
Theorem~\ref{th:bothB}.
\end{enumerate}
All maps
are measurable and may share independent coins.
\end{proposition}

\begin{proof}
If $\testR(a)$ fails, Theorem~\ref{th:products} and the scalar
bound in Section~\ref{sec:msim} exclude the first case.
Theorems~\ref{th:sharpnoise} and~\ref{th:hybrid} exclude the
second. Use $D_{a,A}(x)\le2V_A(x)$ and
$\|x-y\|^2=4\dd(x,y)$ for signings.
\end{proof}

\section{From adaptive products to the scalar test}
\label{sec:products}

Forward products reveal row innovations and transpose products
reveal column innovations. The estimates must hold even for weights
chosen after the last answer.

\begin{theorem}[Exponential bound for product queries]\label{th:products}
Let $M/N\to a>0$ and suppose $\testR(a)$ fails. For Gaussian
inputs there are $\delta,\epsilon,c>0$ such that every strategy
using at most $\delta N$ products has output $x$ satisfying
\begin{equation}\label{eq:prodexp}
 \Pr\{x\in[-1,1]^N,\ D_{a,A}(x)\le\epsilon\}\le e^{-cN} .
\end{equation}

\end{theorem}
A union bound allows arbitrary selection from $\exp(o(N))$
strategies using the full input, at a smaller $c$.

\subsection{Gaussian innovations and coefficients chosen after the queries}
\label{sec:innovations}

Normalize both forward $v_i$ and transpose $u_j$ queries to
$\sqrt N$, orthogonalizing within each type. For $o(N)$ calls
we may pad each step with an ignored query of the other type
to fix the chronology and append a forward call putting the
cube output $x$ in the forward span. Use dummy orthogonal
directions for redundant calls and replace outputs outside the
cube by zero.

Write $\prec$ for chronological order. Conditional on the past,
the restriction of $G$ to the orthogonal complements of both
query spans is standard Gaussian in orthonormal bases. Each
query reveals one row or column of this restriction. We may use
independent standard Gaussian vectors $R_i\in\R^M$, $C_j\in\R^N$
to represent the successive innovations, giving
\[
 Av_i=(I-\Pi_i)R_i+\sum_{j\prec i}u_j C_j^\top v_i/N,
\]
where $\Pi_i$ projects onto the earlier $u_j$. Indeed in the
inner product $(A^\top u_j)^\top v_i$ all earlier forward
components vanish. With $a_i=v_i^\top x/N$, $b_j=C_j^\top x/N$,
\begin{equation}\label{eq:prodrep}
 \sum_i a_i^2=\|x\|^2/N,\quad \sum_j b_j^2=O(1),\quad
 Ax=\sum_i a_i R_i+\sum_j b_j u_j+o(\sqrt N).
\end{equation}
Here each fixed tolerance fails with probability $e^{-\Omega(N)}$,
so we may select realizations with vanishing errors on any event
of probability $e^{-o(N)}$. Indeed both innovation matrices have
norm $O(\sqrt N)$ by sphere nets \cite{Vershynin}. The omitted coefficient matrices
\[
 (\one_{\{j\prec i\}}u_j^\top R_i/N)_{ji},\qquad
 (\one_{\{i\prec j\}}C_j^\top v_i/N)_{ji}
\]
have norm $o(1)$. Each fixed unit bilinear form is a sum of
conditionally Gaussian increments of total conditional variance
at most $1/N$ by orthogonality. Apply the exponential martingale
bound on $1/4$-nets of size $e^{o(N)}$.

\paragraph{Blocking.}
Partition the chronology into a bounded number $l$ of consecutive
blocks, possibly chosen after seeing all the observations.
For block $s$ form the variables
\begin{align*}
 & A_s=\sum_{i\in s}a_i^2,\quad B_s=\sum_{j\in s} b_j^2,
 \qquad V_s=\sum_{i\in s}a_i v_i,\qquad H_s=\sum_{j\in s}b_j C_j,\\
 & G_s=\sum_{i\in s}a_i R_i,\qquad U_s=\sum_{j\in s}b_j u_j .
\end{align*}
We use weak subsequential empirical limits on the columns
$(V_s,H_s)_{s\le l},x$ and on the rows $(G_s,U_s)_{s\le l}$.
The same letters denote the scalar random variables in the
limit, and likewise for limits of $A_s,B_s$. Second moments
are bounded by the norm bounds. Put
$Q=\lim\|x\|^2/N=\sum_s A_s$ and $t_s=\sum_{r\le s}A_r$.
In the limit we have
\begin{align}
 &H_s\sim\mathcal N(0,B_s)\ \text{independent of }
                      (V_r,H_r)_{r<s},\notag\\
 &G_s\sim\mathcal N(0,A_s)\ \text{independent of }
                      (G_r,U_r)_{r<s},\label{eq:prodfresh}\\
 &x=\sum_s V_s,\quad \E x^2=Q,\quad
       \E xV_s=A_s,\quad \E xH_s=B_s,\notag\\
 &\E\Big(\sum_s l_s V_s\Big)^2\le\sum_s l_s^2 A_s,\qquad
  a\E\Big(\sum_s l_s U_s\Big)^2\le\sum_s l_s^2 B_s
                          \qquad(l_s\in\R).\notag
\end{align}
The limiting field law is the law of $Y=\sum_s(G_s+U_s)$.

We need these limits even when the solver chooses all coefficients
after seeing the answers. First fix the cuts and coefficients. Given the past at a block start,
$H_s$ has independent normal entries of variance $B_s$.
For any bounded Lipschitz test with the past blocks, Hoeffding
gives exponentially small failure at fixed tolerance after
integrating out this normal. The same holds for $G_s$.
There are $e^{o(N)}$ choices of cut points and coefficient
vectors on fixed-mesh nets.
The matrix norm bounds extend the tests to the entire balls,
including zero variances. Diagonalize over countably many tests
and shrinking tolerances. The remaining identities follow from
orthogonality and boundedness of $x$, using uniform integrability
only for first moments and lower semicontinuity for second moments.

\subsection{Comparing the column second moment and the row variance}\label{sec:prodclocks}

\paragraph{Interpolating a column step.}
For a law $\pi$ on $[-1,1]$ with quantile function $F_\pi^{-1}$,
put $\Gamma(\pi)=\E[H F_\pi^{-1}(\Phi(H))]$ for $H\sim\mathcal N(0,1)$.
As in the Gaussian rearrangement of \cite[Lemma~12]{Reg}, related
to martingale transport \cite{BBHK}, we apply this covariance
to a conditional law. Let $X,X'\in[-1,1]$ satisfy $\E[X'\mid X]=X$
and $s=\E X^2<t=\E(X')^2$. Write $\pi_X$ for the conditional law
of $X'$ given $X$. Then $g=\E\Gamma(\pi_X)>0$ since $t>s$ makes the conditional
quantile nonconstant with positive probability.
For an independent Brownian motion $W$, the martingale
$M_u=\E[F_{\pi_X}^{-1}(\Phi(W_1))\mid X,W_{\le u}]$ joins the two laws.
Write $dM_u=\xi_u\,dW_u$. Projection onto the first Gaussian chaos
gives $\E\xi_u=g$ almost everywhere. Thus $q(u)=\E M_u^2$ satisfies
$q'(u)=\E\xi_u^2\ge g^2$. In second-moment time $r=q(u)$ the
diffusion coefficient is $\xi_u/\sqrt{q'(u)}$. Conditional Jensen
given $M_u$ yields $h(q(u))\ge g/\sqrt{q'(u)}$. Integrating gives
\begin{equation}\label{eq:gridinterp}
                  \int_s^t h(r)^2\,dr\ge g^2 .
\end{equation}

\paragraph{From the transcript to a column path.}

Suppose \eqref{eq:prodexp} fails. Sending $\delta,\epsilon,c$ to
zero gives $o(N)$ calls with $D_{a,A}(x)=o(1)$ at probability
$e^{-o(N)}$. Take the preceding limits. By closure the limiting
pair admits a continuation from second moment $Q$ to one. For $Q=0$
the norm bound gives $Y=0$ and \eqref{eq:capacity} already gives
$\testR(a)$ by projecting onto the driving Brownian motion.

Symmetrize all limiting column variables, multiplying them by
one independent fair sign. This preserves \eqref{eq:prodfresh},
and the symmetrized continuation still works by concavity of
affinity. In the column filtration of successive pairs
$(V_s,H_s)$ let $X_s$ be the conditional expectation of $x$,
with $X_0=0$ and $X_l=x$. Its second moment $p_s=\E X_s^2$ satisfies
\begin{equation}\label{eq:prodlead}
      p_s\ge t_s,\qquad p_0=t_0=0,\qquad p_l=t_l=Q .
\end{equation}
Indeed $\sum_{r\le s}V_r$ has squared norm at most $t_s$ in
$L^2$ and inner product $t_s$ with $X_s$. If $B_s>0$, the
fresh standard normal $H_s/\sqrt{B_s}$ has covariance
$\sqrt{B_s}$ with $X_s$, and is independent of $X_{s-1}$.
Conditional rearrangement gives
\[
      \E\Gamma(\operatorname{Law}(X_s\mid X_{s-1}))\ge\sqrt{B_s}.
\]
Therefore the heat interpolation \eqref{eq:gridinterp}, with
zero length intervals omitted, gives a column pair up to $Q$
with squared affinity $c(t)$ and
\begin{equation}\label{eq:prodcolumn}
     \int_{p_{s-1}}^{p_s} c(t)\,dt\ge B_s,\qquad
     \int_{t_s}^{Q} c(t)\,dt\ge\sum_{r>s} B_r .
\end{equation}

Realize the $G_s$ as Brownian increments on $[t_{s-1},t_s]$
by adding independent bridges. Use the independent future of
this motion $Z$ for the continuation from $Y$ to $Y_1\ge0$.
In the filtration of $Z$ alone, write
$\E_tY_1=Z_t+m+\int_0^t v\,dZ$, with $m=\E Y$.
For $t>Q$, its volatility is the predictable projection of
the continuation volatility. Thus $b(t)=a\E v_t^2\le c(t)$
there. At $Q$ the displacement from $Z_Q$ is the projection
of $\sum_s U_s$ onto the $\sigma$-field generated by all $G_s$. For every $s$, the projection
of $\sum_{r\le s} U_r$ only uses $G_1,\ldots,G_s$ because
future innovations in \eqref{eq:prodfresh} are jointly independent
of the earlier pairs. Orthogonal projection and the row bound
in \eqref{eq:prodfresh} give
\begin{equation}\label{eq:prodrow}
 a m^2+\int_0^Q b\le \sum_s B_s,\qquad
       \int_{t_s}^Q b\le \sum_{r>s} B_r .
\end{equation}

To cover every $t$, fix $\gamma>0$ before taking limits.
Isolate each $a_i^2>\gamma$ and group the remaining terms in
order, starting a new block whenever $A_s$ would exceed $\gamma$.
There are $O(1+1/\gamma)$ blocks since adjacent ordinary blocks
in a run have combined mass above $\gamma$.
Equations \eqref{eq:prodcolumn}--\eqref{eq:prodrow} give
\eqref{eq:carry} at every boundary. Inside an ordinary block
the error is at most $\gamma$ since $c\le1$, $b\ge0$.
For a large singleton combine the left row bound and right
column bound, which match since $B_s=0$.
Let $\gamma\downarrow0$ and use closure to obtain $\testR(a)$,
a contradiction.

\section{Simulating arbitrary scalar linear observations}
\label{sec:msim}

A single rounded answer can change every later query. We preserve
the transcript law exactly and control the change in the input
uniformly over all output signings.

\begin{theorem}[Simulation in operator norm]\label{th:msim}
Let $m+n\le C_0N$. A strategy observes a standard Gaussian
$m$ by $n$ matrix $X$ through $k$ adaptive scalar linear
measurements, with arbitrary measurable computation.
For any fixed $0<b<b_0(C_0)$ and $k\le b^{5/2}N^2$,
there is a simulator using at most
\begin{equation}\label{eq:msimcount}
                         \frac{2k}{b^{3/2}N}
\end{equation}
adaptive matrix-vector products in either direction on a
standard Gaussian matrix $G$, with arbitrary computation and
independent coins. Its transcript has the exact law of the
original one, including the output. Moreover there is a coupling
in which the simulated transcript is the original strategy's
transcript on $X$ and, for all sufficiently large $N$,
\begin{equation}\label{eq:msimerror}
   \Pr\{\|X-G\|_{\op}>C b^{1/8}\sqrt N\}\le e^{-c\sqrt b\,N}.
\end{equation}
Constants $C,c>0$ depend only on $C_0$. In particular, for
$k=o(N^2)$ one can use $o(N)$ products at each fixed accuracy.
\end{theorem}
The simulator spends a product when scalar answers have
sufficiently reduced the variance in a row or column direction.

\paragraph{Noisy auxiliary matrix.}
Orthogonalize the scalar measurements in Frobenius norm,
answering redundant queries from the past. For independent
standard Gaussian matrices $T,W$, couple
$X=\sqrt{1-\tau}\,T+\sqrt\tau\,W$ with $\tau=b^{1/4}$.
Then $\|X-T\|_{\op}\le C\sqrt{\tau N}$ except with probability
$e^{-\Omega(N)}$. In addition to the scalar answers seen by the
strategy we disclose products of $T$ in batches.

Let $U\subset\R^m$ and $V\subset\R^n$ be the orthogonal complements
of the queried transpose and forward directions. Call $U\otimes V$,
spanned by $uv^\top$ for $u\in U,v\in V$, the active space. Given
all answers, $T$ has mean $\mu$ and covariance zero off this space
and $I-L$ on it, with
\begin{equation}\label{eq:msimlow}
                        0\preceq L\preceq (1-\tau)I .
\end{equation}
Indeed conditional on $T$, successive orthogonal measurements
of $W$ supply fresh standard normals. On the active space the
measurement operator is a compression of orthonormal rows.
Thus the posterior precision lies between $I$ and
$I+(1-\tau)I/\tau$ by Gaussian regression at the realized
directions. Each scalar update increments $\mu$ by a conditionally
centered Gaussian of active covariance $C_i$, rank and trace
at most one, and adds $C_i$ to $L$. Initially both $\mu,L$ vanish.

\paragraph{One batch of products.}
Choose the new direction spaces $U_1\subset U$ and $V_1\subset V$
before observing the batch. Let $Q$ project onto the newly observed
subspace $(U_1\otimes V)+(U\otimes V_1)$, $P=I-Q$, and $J=QLQ$.
Write $I_Q$ for the identity on $\operatorname{ran}Q$. For a standard
Gaussian $g$ on this subspace, independent of the past, the mean increment is
\begin{equation}\label{eq:msimupdate}
             D=(I-L)Q(I_Q-J)^{-1/2}g .
\end{equation}
Its $Q$ component gives the new observed value after adding
the old mean. Its $P$ component has covariance
\[
         H=PLQ(I_Q-J)^{-1}QLP,\qquad L_{\rm new}=PLP+H .
\]
These regression formulas imply
\begin{equation}\label{eq:msimspill}
       \tr H\le(1-\tau)\tr J,\qquad
       PLP+H\preceq \tau^{-1}PLP .
\end{equation}
For the first, $QLPLQ=QL^2Q-J^2\preceq
(1-\tau)J-J^2\preceq(1-\tau)J(I_Q-J)$. Take the trace after
multiplication by $(I_Q-J)^{-1}$. For the second use
$H\preceq \tau^{-1}PL^2P\preceq
\tau^{-1}(1-\tau)PLP$.

\paragraph{When to disclose products.}
Keep the positive operator
\[
       K=\sum_{\text{scalars so far}} C_i+
                           \sum_{\text{batches so far}} H
\]
in the original coordinates. Write $K_{\rm r},K_{\rm c}$ for the
row and column partial traces (Appendix~\ref{sec:mgmatrix}).
When the compression of either to $U$ or $V$, respectively, has
operator norm at least $bN$, query all eigenvectors in orthonormal
eigenbases of both compressions with eigenvalue at least $\tau bN$.
Each compression dominates the corresponding partial trace of $L$
and has norm below $bN$ after a batch.

These claims hold initially and scalar updates add the same
term on both sides, increasing norms by at most one. In a batch,
compression by $P$ reduces the partial traces of $L$ to at most
the respective active compressions, since projection on the
opposite side can only decrease them. Add $H$ to both sides
to preserve domination. By \eqref{eq:msimspill},
$H\preceq(\tau^{-1}-1)PLP$, so the new active norms for $K$
are below $\tau bN/\tau=bN$. Subsequent increments vanish on the removed eigenspaces. Thus
\begin{equation}\label{eq:msimK}
                 \|K_{\rm r}\|_{\op},\|K_{\rm c}\|_{\op}
                                      \le bN+1 .
\end{equation}

Each batch lowers $\tr L$ by $\tr J-\tr H\ge\tau\tr J$.
Scalar increases total at most $k$, so
$\sum\tr J\le k/\tau$ and
$\tr K\le k+(1-\tau)\sum\tr J\le k/\tau$.
Each product permanently removes at least $\tau bN$ from
one active partial trace. Their final full traces sum to
$2\tr K$, giving at most $2k/(\tau^2 bN)$ products,
as in \eqref{eq:msimcount}.

\paragraph{Simulation and the error martingale.}
Sample scalar answers by conditional Gaussian regression with
private coins. For each batch use actual products of $G$, removing
previously known components, to obtain $g=QG$ in
\eqref{eq:msimupdate}. By orthogonal innovation the active
remainder stays conditionally standard. This realizes the
correct observation law inductively. The following completion is used only in the proof. Add $(I-L)^{1/2}g_*$ to $\mu$ for the final active part
$g_*$ of $G$, then sample $X$ given $T$ and the history.

We now bound the error $T-G$ as a sum of conditionally centered
Gaussian increments. These are the scalar mean updates, the batch differences
$D-g$, and the last difference $((I-L)^{1/2}-I)g_*$.
The sum of their conditional covariances is at most $4I$.
Indeed the increments for $T$ alone have total covariance $I$
by telescoping posterior covariances including completion.
Those for $G$ alone have total covariance $I$ by orthogonality.
Apply $(u-v)^2\le2u^2+2v^2$ to every scalar projection.

For the partial traces, a batch difference has covariance
bounded by $2J+2H$, since its component on $Q$ has covariance
$(I_Q-(I_Q-J)^{1/2})^2\preceq J$. The last difference has
covariance at most the final $L$. Thus it suffices by
\eqref{eq:msimK} to control the two partial traces of $\sum J$.
Decompose $Q=Q_1+Q_2$ into the orthogonal projections onto
$U\otimes V_1$ and $U_1\otimes(V\cap V_1^\perp)$, respectively. We have
\[
             J\preceq 2Q_1 L Q_1+2 Q_2 L Q_2 .
\]
The column partial trace of $Q_1 L Q_1$ is supported on the newly
disclosed column directions and has norm at most $bN+1$ by
the partial trace domination and compression. These spaces are
orthogonal over batches. The column partial trace of $Q_2 L Q_2$
has norm at most the number of new row directions since $L\preceq I$.
Summed over batches these numbers are at most
$2k/(b^{3/2}N)\le 2bN$. Interchanging sides gives the other
bound. Thus both error partial traces have norm at most $C bN$.
Apply Lemma~\ref{lem:mgmatrix} with a constant multiple of $b$,
choosing $b_0$ small enough. Together with the estimate on
$X-T$, this proves Theorem~\ref{th:msim}.

\paragraph{Exponential bound for scalar queries.}
If $\testR(a)$ fails, let $\delta_0,\epsilon_0,c_0$ be the
constants in Theorem~\ref{th:products}. By Section~\ref{sec:target}
and \eqref{eq:msimerror}, simulation changes the target distance
by at most $Cb^{1/8}\sqrt{N/M}$ except with probability
$e^{-c\sqrt b\,N}$. Fix $b$ making this change less than
$\epsilon_0/2$, then take $\delta\le\min(b^{5/2},\delta_0 b^{3/2}/2)$.
By \eqref{eq:msimcount} the simulator uses at most $\delta_0N$
products. Thus for any cube output $x$ after at most $\delta N^2$
scalar queries, \eqref{eq:prodexp} gives
$\PP\{D_{a,A}(x)\le\epsilon_0/2\}\le e^{-c'N}$.

\begin{proof}[Proof of Theorem~\ref{th:capacityB}]
For $a>\areg$, \eqref{eq:identify} rules out $\testR(a)$.
Apply the product and scalar bounds and use $D_{a,A}(x)\le2V_A(x)$ for
signings. For $a<\areg$ the algorithm in
Sections~\ref{sec:prodrounds}--\ref{sec:scalarcount} uses
$o(N)$ products or $o(N^2)$ scalar measurements. For
$\areg<a<\sat$ reading the matrix and searching all signings
suffices.
\end{proof}

\section{The optimal number of forward and transpose products}
\label{sec:prodrounds}

Small average deficit can hide a violated row. To satisfy every
row, the solver must alternate forward and transpose products
nearly as often as the construction in Section~\ref{sec:prodmajority}.

\subsection{Why the algorithm needs many forward runs}\label{sec:prodlower}
For $k=O(\log^*N)$ calls, analyze each fixed sequence of forward
and transpose queries separately and take a union bound over
the at most $2^{k+1}$ possible sequences of types. Orthogonalize within types without extra
calls, then append one forward call putting $x$ in the forward
span. A run is a maximal stretch of one type.

For a forward run, let $P$ project onto the forward span at its end.
By Section~\ref{sec:innovations}, conditional on the past at its start,
\begin{equation}\label{eq:runrep}
                         APx=z+R b,
\end{equation}
where $R$ collects this run's independent $R_i$, $b$ its
coefficients $a_i$, and $z$ belongs to the span of earlier
forward answers and transpose directions, fixed of dimension
at most $k+1$. Except with probability $e^{-\Omega_a(N)}$,
$\|A\|_{\op},\|R\|_{\op}/\sqrt N\le C$, hence
$\|z\|\le2C\sqrt N$, $\|b\|\le1$. Uniformly over these choices,
outside probability $e^{-c_a\sqrt N}$,
\begin{equation}\label{eq:rundeficit}
 \frac1N\|(z+R b)_-\|^2\ \ge\ \exp(-C_1/\|b\|^2)
                \quad\text{if }\ \|b\|^2\ge C_2/\log N .
\end{equation}
For fixed $z,b$, at least half the entries of $z$ are bounded
above by a constant. The corresponding fields fall below $-1$
independently with probabilities at least $e^{-C_0/\|b\|^2}\ge
N^{-1/4}$ for large $C_2$. Apply Chernoff on $N^{-2}$-nets
of the admissible $z/\sqrt N,b$, of log size $O_a((k+1)\log N)$.
Extension costs $(1+C)N^{-2}$ in normalized deficit norm
and $o(1)$ in $1/\|b\|^2$, absorbed by increasing $C_1$.

On success, let $r_j$ be the squared distance divided by $N$
of $x$ from the forward span after the $j$-th forward run.
Then $r_0=1$, $r_{\rm last}=0$, and $\|b\|^2=r_{j-1}-r_j$.
The remaining part of $x$ can correct negative fields of
squared norm at most $C^2 N r_j$. Consequently for a constant
$K$ sufficiently large,
\[
 r_{j-1}\ge 2C_2/\log N\quad\Longrightarrow\quad
                    r_j\ge \exp(-K/r_{j-1}).
\]
Indeed either the run uses at least half the residual energy,
so \eqref{eq:rundeficit} applies, or $r_j>r_{j-1}/2$.
This recursion needs at least $\log^* N-O_a(1)$ forward runs
to reach zero. To check the additive constant, put $w=2K/r$.
While the estimate applies, $w_{\rm next}\le2K e^{w/2}\le e^w$
after increasing $K$. To leave the range one must exceed a
constant times $\log N$. Consecutive forward runs are separated
by at least one transpose query. Subtracting the appended call gives the lower bound.

\subsection{A constant number of products for initialization}
\label{sec:rotation}

\paragraph{What the initializer provides.}
Let $H$ be an $m\times n$ matrix with independent
$\mathcal N(0,1/n)$ entries and $m/n\to\beta\in(0,\areg]$.
Fix $\eta,\zeta>0$.
By \eqref{eq:identify} and \cite[Lemma~10]{Reg}, a polynomial-time
algorithm uses at most $k=\lfloor\eta^{-2}\rfloor+1$ products
of each type and returns a signing $s$ with
\begin{equation}\label{eq:initialstart}
 \|(Hs)_-\|\le\eta\sqrt n,\qquad \|s-F_n\|\le\zeta\sqrt n
\end{equation}
with high probability. The map $F_n$ acts on the raw input
$\sqrt n H$ and independent auxiliary Gaussians, with Lipschitz
constant independent of $n$ and $\E\|F_n\|^2=n$. The algorithm
uses only the products and its own randomness. The map is used
for analysis.

This fixed-accuracy conclusion includes the threshold itself.
Above it, Theorem~\ref{th:products} rules out a sublinear number
of products for sufficiently small fixed $\eta$, since a signing
satisfies $D_{\beta,H}(s)\le2\|(Hs)_-\|/\sqrt m$.
To satisfy every row we now use two kinds of slack. Extra rows
give a positive shift, and unused columns correct the remaining
deficits.

\paragraph{Converting load slack to margin.}
We use the rotation from \cite[Section~3.3]{Reg} and verify
its cost in the product model.
Append independent rows to the
$m_0\times n$ Gaussian design $A$ at the same scale $1/\sqrt n$,
giving $\bar A$ with $m_1$ rows. Assume both row-to-column ratios have
positive finite limits and $m_0/m_1$ tends to a number in $(0,1)$.
Let the orthogonal map $O^\top$ send the normalized indicator of the first group
to the normalized all-ones vector, fixing the orthogonal
complement of the two group indicators. Use $H=\Pi O^\top\bar A$
with an independent uniform permutation $\Pi$. For any signing
$s$ put $y=Hs$.
With $\overline y=m_1^{-1}\sum_{j=1}^{m_1} y_j$, the original margins satisfy
\begin{equation}\label{eq:rotation}
 (As)_i=(\Pi^\top y)_i+\sqrt{m_1/m_0}\,\overline y
        -m_0^{-1}\sum_{j\le m_0}(\Pi^\top y)_j,\quad i\le m_0 .
\end{equation}
If $s$ depends only on $H$ and independent coins, then $\Pi$
is independent of $(H,s)$ by Gaussian invariance. Sampling
without replacement gives $\overline y+o_{\PP}(1)$ for the
last average since $\|y\|^2=O(n)$ with high probability.

We need the shift estimate on the same run as the finite-precision
initializer. Let $u$ be its exact real iterate before rounding,
denoted by $y$ in \cite[Eq.~(I.5)]{Reg}.
For the computed iterate $\tilde u$ and its nearest signing $s$,
the estimates there give, at arbitrarily small fixed $\tau>0$,
\[
 \|\tilde u-u\|=o(\sqrt n),\qquad
 \|s-u\|\le\operatorname{dist}(u,\{-1,1\}^n)+2\|\tilde u-u\|
            \le(\tau+o(1))\sqrt n
\]
with high probability. Apply the sampling argument to $Hu$
first, since $(H,u)$ is independent of $\Pi$. On
$\|H\|_{\op}=O(1)$, replacing $Hu$ by $Hs$ changes either average
in \eqref{eq:rotation} by at most
$\|H\|_{\op}\|s-u\|/\sqrt{m_0}=O(\tau)+o(1)$.
This comparison only needs the independence of the ideal iterate.

Uniformly over all signings the mean absolute field exceeds a fixed
$\ell>0$ with high probability. Indeed for a fixed signing the
lower tail is at most $(e\ell\sqrt{2/\pi})^{m_1}$ by exponential
Markov at $1/\ell$ and the Gaussian density bound. Choose
$\ell$ small and sum over $2^n$ signings. A sufficiently small
root mean squared deficit then gives $\overline y\ge\ell/2$,
so the shift is at least
$(\sqrt{m_1/m_0}-1)\ell/2-O(\tau)-o_{\PP}(1)$.
After fixing the load gap choose the initialization count large
and $\tau$ small to retain a positive constant. For later use, an exactly feasible signing chosen by exhaustive
search on $H$ gives the same positive shift with no rounding
error whenever the higher load admits feasibility with high probability.

\subsection{A weighted majority completion in fresh columns}
\label{sec:prodmajority}

We adapt the block construction of Kim and Roche \cite{KR}.
A row receives weight proportional to its current deficit.
One transpose product then determines all signs in the block.
Choose a rational $\beta$ with $a<\beta<\areg$ and reserve $\lfloor r_0N\rfloor$
columns with $a/(1-r_0)<\beta$. Set $n=N-\lfloor r_0N\rfloor$. Scale the first $n$ columns
by $1/\sqrt n$, pad to $\lfloor\beta n\rfloor$ rows and apply
the initializer \eqref{eq:initialstart} at load $\beta$ after the rotation
and permutation of \eqref{eq:rotation}. For forward calls zero the reserved
coordinates and append simulated rows before transforming.
For transpose calls undo the transformation first, retain only
the first $n$ coordinates, and add simulated contributions locally.
Each call costs one product.
Approximating the orthogonal transformation in operator norm
to inverse-polynomial accuracy adds $o(1)$ per step to the
normalized error recursion of \cite[Appendix~I]{Reg}.
With the normalization cutoffs there, the number of steps is
fixed and all intermediate vectors have norm $O(\sqrt n)$ on
the good event. Thus the computed iterate remains within
$o(\sqrt n)$ of $u$ on the same Gaussian input and auxiliary draws.
One more forward call gives the original fields $y$ on scale
$1/\sqrt N$, independent of the reserved columns.
By \eqref{eq:rotation}, for $\kappa>0$ uniform over small $r_0$
and arbitrarily small fixed $\epsilon>0$, with high probability
\begin{equation}\label{eq:majorstart}
         \|(\kappa\one-y)_+\|\le\epsilon\sqrt N
\end{equation}
where $\epsilon$ is chosen after $r_0$.

For unused fraction $r>(\log N)^{-5/2}$ reserve
$r'=\max\{\exp(-r^{-1/3}),(\log N)^{-3}\}$ for later,
rounding the count up. Otherwise use all remaining columns.
The current block fraction $d$ satisfies $r/3\le d\le r$
and the next fraction is at most $r/2$. There are at most
$\log^*N+O(1)$ blocks. Until the lower cutoff $(\log N)^{-3}$ determines $r'$,
$z=r^{-1/3}/4$ grows to at least $2^{-1/3}e^{4z/3}/4\ge e^z$
for small $r_0$, including rounding.

At block $i$ let $\kappa_i$ be the target margin, with $\kappa_1=\kappa$. Put
$w=(\kappa_i\one-y)_+$. Maintain
\[
                       \|w\|\le r\sqrt N/12 .
\]
This holds initially by \eqref{eq:majorstart} with sufficiently
small fixed $\epsilon$. If $w\ne0$ take the block signing to be
$\operatorname{sign}(A_{\rm block}^\top w)$, and otherwise
take constant signs. Update $y$ by its block fields and reduce
$\kappa_i$ by $r^{1/4}$. These steps take at most two products per
block, with zeros outside the current block as needed.

A transpose call returns coordinates in every block. During
initialization and each correction, discard all coordinates
in future blocks before any further computation or stopping
decision. Forward queries vanish there.
The retained history consists only of the answers kept so far
and the independent randomness used up to that point. It is
measurable in the earlier blocks and those coins, so the current
block is independent of it. This convention costs no extra calls.

Conditional on this retained history, for $w\ne0$ and $e=w/\|w\|$
the increment has distribution
\[
           \frac{1}{\sqrt N}\sum_{j=1}^{dN}|g_j|\,e
                +\sqrt d\,(I-ee^\top)Z ,
\]
where the $g_j$ and the vector $Z\in\R^M$ are independent standard
Gaussians. Except with probability $e^{-c dN}$ the first
term dominates $w$ coordinatewise. For $w=0$ use just
$\sqrt d\,Z$. In all cases the centered noise has coordinate
variances at most $r$ and covariance norm at most $r$.
Conditional on the $g_j$ for which the first term dominates
$w$ (or unconditionally for $w=0$), the expected deficit norm
divided by $\sqrt N$ is at most
$C\sqrt r\exp(-c/\sqrt r)$ by marginal Gaussian tail integration
and Jensen. On a nonfinal block this is at most $r'/48$ by
the choice of schedule and small $r_0$. The normalized deficit norm
is $\sqrt{r/N}$-Lipschitz in $Z$, so the next deficit bound fails
with probability at most $\exp(-c N/(\log N)^6)$ in addition
to the first-term failure. On the final block the probability
of any deficit is at most $M\exp(-1/(2\sqrt r))=o(1)$ plus
the first-term failure. All blocks have $dN\gg N/(\log N)^4$.
The sum of target decreases is bounded by a constant times
$r_0^{1/4}$, less than $\kappa/2$ by the initial choice. This proves
the positive-margin bound.

The disjoint blocks cost $O(MN)$ additional arithmetic.
For bit complexity accumulate fields and round targets and
nonnegative weights to coordinate accuracy $N^{-10}$.
The resulting correction error is absorbed by half the target
decrease. A nonzero rounded vector on this mesh has norm
at least $N^{-10}$. Hence $N^{-20}$ accuracy per transpose
answer suffices by conditional Gaussian small-ball bounds
and a union bound. Schedule rounding by one extra column
and either decision within $1/N$ of a cutoff preserve the
estimates. This proves the product bound in Theorem~\ref{th:countB}.

\phantomsection\label{proof:fixedbudget}
\begin{proof}[Proof of the remark after Theorem~\ref{th:countB}]
Reserve $\lfloor rN\rfloor$ columns for a small fixed $r>0$.
By \eqref{eq:majorstart}, with probability $1-o(1)$ the initial
fields satisfy $\|w\|\le r\sqrt N/12$ for $w=(\kappa\one-y)_+$,
with $\kappa>0$ independent of $r$. Use all reserved columns in one
block with signs $\operatorname{sign}(A_{\rm block}^\top w)$,
taking constant signs if $w=0$.

Conditional on this initialization, put $e=w/\|w\|$ if $w\ne0$
and $e=0$ otherwise. In the decomposition above with
$d=\lfloor rN\rfloor/N$, the first term dominates $w$ with
probability $1-o(1)$ independently of $Z$. Set $h=\kappa/(4\sqrt r)$
and $q_r=\Pr\{|Z_1|\le h\}$. Given $\|Z\|_\infty\le h$, the coordinates
remain independent, centered and of variance at most one. Thus
$\Pr\{|e^\top Z|\le h\mid\|Z\|_\infty\le h\}\ge1-h^{-2}\ge1/2$
for small $r$. On $\{\|Z\|_\infty\le h,\ |e^\top Z|\le h\}$ we have
$\|\sqrt d\,(I-ee^\top)Z\|_\infty\le2\sqrt d\,h\le \kappa/2$.
Since $y+w\ge \kappa\one$, the output $x$ satisfies
\[
 \Pr\{Ax\ge(\kappa/2)\one\}\ge \tfrac12(1-o(1))q_r^M .
\]
Choose $r$ so that $-\alpha\log q_r<\eta$, possible since
$q_r\to1$ as $r\downarrow0$. This gives the claim as $M/N\to\alpha$.
Initialization takes $O_{\alpha,r}(1)$ products and the final step
at most two. Each product costs at most $\max(M,N)$ scalar queries.
Both budgets eventually fall below the cutoffs in Theorem~\ref{th:countB}.
\end{proof}

\section{Optimal scalar cost and prediction below capacity}
\label{sec:scalarcount}

\subsection{The leading constant for scalar measurements}

\begin{proof}[Scalar bound in Theorem~\ref{th:countB}]
In Section~\ref{sec:prodmajority} each transpose product uses
only the current block, costing one scalar per reserved column
in total. Initialization costs $O_a(N)$ more. The leading
term comes from the $M$ scalars per forward update.

For the converse, track the average residual variance of the
row fields in a chosen direction. Pad early stopping with zero queries. Given the
first $t$ answers, $X=\sqrt N A$ has mean $P_t X$ and covariance
$I-P_t$, where $P_t$ projects onto the span of the first $t$ query
matrices. For $w\in\R^N$ define $E_w:\R^M\to\R^{M\times N}$ by
$E_w y=yw^\top$. Let $B_t=(P_t)_{\rm c}/M$ be the normalized
column partial trace (Appendix~\ref{sec:mgmatrix}). With $\mathrm{HS}$
denoting the Hilbert--Schmidt norm, put
\[
 V_t(w)=M^{-1}\|(I-P_t)E_w\|_{\rm HS}^2
       =\|w\|^2-w^\top B_t w .
\]
This is the mean conditional row variance of $Xw$ for fixed
$w$. Since $0\preceq B_t\preceq I$ and $\tr B_t\le t/M$,
the span $D_t$ of eigenvectors of $B_t$ with eigenvalues at least $\tau=N^{-1/8}$
has dimension at most $t/(M\tau)=O_a(N^{1/8}\log^* N)$
for the $O_a(N\log^*N)$ times of interest.
For unit $x$ let $d_t(x)=\operatorname{dist}(x,D_t)$.
For $s<t$ with $t-s\le(1-\delta)M$ and $0<\delta\le1$,
\begin{equation}\label{eq:scalarrank}
                \sqrt{V_t(x)}\ge\sqrt\delta\,d_s(x)-\sqrt\tau .
\end{equation}
When $d_s(x)>0$, put $u=P_{D_s^\perp}x/d_s(x)$. Then
\[
 E_u^*(I-P_t)E_x=
    d_s(x) I_M-E_u^*P_s E_x-E_u^*(P_t-P_s)E_x .
\]
The middle term has Hilbert--Schmidt norm at most
$\sqrt{\tau M}$ by the definition of $D_s$ and $\|E_x\|_{\op}=1$.
The last term has rank at most $(1-\delta)M$. Restriction to
its kernel gives the lower bound after division by $\sqrt M$,
since $\|E_u^*\|_{\op}=1$. The case $d_s(x)=0$ is immediate.

Inequality~\eqref{eq:scalarrank} limits the progress of one batch.
We next show that a feasible unit vector must stay away from
$D_t$ whenever appreciable variance remains.
Except on an event of probability $\exp(-\Omega_a(\sqrt N))$,
at each of these times
\begin{equation}\label{eq:scalarfresh}
 V_t(x)\ge (\log N)^{-1/3}
       \quad\Longrightarrow\quad
           d_t(x)\ge \exp(-C_a/V_t(x)^2)
             \qquad\text{for all such }x .
\end{equation}
Indeed, $\|X\|_{\op},\|P_t X\|_{\op}\le C\sqrt M$ outside
exponentially small probability by sphere nets, conditional
Jensen on exponentials of bilinear forms and a union over $t$.
Given a transcript satisfying the mean bound, take a measurable
$N^{-1}$-net of the unit ball of $D_t$. Its log size is
$O_a(N^{1/8}\log^*N\log N)$. At a center $w$ with
$v=V_t(w)\ge(\log N)^{-1/3}/2$, the conditional covariance
of $Xw$ is at most identity. At least $Mv/2$ coordinates
have variance at least $v/2$, and at most $Mv/4$ have absolute
mean above $2C/\sqrt v$. For at least $Mv/4$ coordinates both bounds hold, so each falls below
$-1$ with probability at least $e^{-C'/v^2}$.
Hence $\E[\|(Xw)_-\|\mid\text{record}]\ge\sqrt M e^{-C''/v^2}$
by the $\ell^1$ bound. Gaussian concentration gives at least half this bound except with probability $\exp(-N^{1-o(1)})$, enough for all centers
and times. Every $x$ lies within $d_t(x)+N^{-1}$ of a center.
If this exceeds $\sqrt{V_t(x)}/4$ the claim follows directly.
Otherwise $\sqrt{V_t}$ is 1-Lipschitz, giving $v\ge9V_t(x)/16$.
If $x$ is feasible, compare the deficit at the center with
$C\sqrt M(d_t(x)+N^{-1})$ to get \eqref{eq:scalarfresh}.

\paragraph{Counting nearly full batches.}
Append the $M$ fields of the output $x$ normalized to unit length, so
$d_t(x)$ drops from one to zero. Use successive batches of
$\lfloor(1-\delta_j)M\rfloor$ observations with
$\delta_j=(j+1)^{-2}$, shortening only the last. Starting at
$l_0=1$, \eqref{eq:scalarrank} and \eqref{eq:scalarfresh}
propagate a positive lower bound on the distance by
\[
 l_j=\exp(-C(j+1)^4/l_{j-1}^4)
 \quad\text{while}\quad
 \delta_j l_{j-1}^2\ge4(\log N)^{-1/3},
\]
since the ending variance is then at least $\delta_j l_{j-1}^2/4$.
For large fixed $K$, $z_j=K(j+2)^4/l_j^4$ satisfies
$z_j\le\exp(z_{j-1})$. The condition can fail only when
$z_{j-1}>(K/16)(\log N)^{2/3}$. Thus at least
$\log^*N-O_a(1)$ batches are needed. Summability of $\delta_j$,
rounding, the last shortening and the appended fields cost
only $O_a(N)$ measurements in total.
\end{proof}

The lower bound holds for any nonzero real output with
nonnegative fields, by normalization. It uses exact feasibility.

\subsection{One solver for both tasks}\label{sec:regsolver}

The optimal query counts and the prediction guarantee below the
threshold can be attained simultaneously. The reason is that
only the reserved columns need to react to the last few violated
rows. We can make this fraction as small as the desired accuracy
requires.

\begin{corollary}[Predicting a query-optimal signing]\label{cor:jointsolver}
Fix $0<a<\areg$ and $\varepsilon>0$ in the Gaussian model.
There is a polynomial-time solver $f$ with the query bounds
of Theorem~\ref{th:countB} that attains a fixed positive margin
with high probability. With the same random seed on both inputs,
uniformly for $0\le\delta\le1$,
\[
 P_\varepsilon(f,f;\delta)\ge 1-C_{a,\varepsilon}\delta-o(1).
\]
The additive terms are $O_{a,\varepsilon}(N)$ for scalar queries
and $O_{a,\varepsilon}(1)$ for products.
\end{corollary}
\begin{proof}
Fix $0<\gamma<\sqrt\varepsilon$ for the approximation in
Section~\ref{sec:bridge}.
Choose $\beta$ first, then take $r_0$ small enough for the construction
of Section~\ref{sec:prodmajority} and for $2\sqrt{r_0}<\gamma/2$. Apply
\eqref{eq:initialstart} with $\zeta<\gamma/2$ and deficit
tolerance small enough for \eqref{eq:majorstart}.
Condition on $\Pi$. On the raw scale, adjoining independent
Gaussian rows and applying $\Pi O^\top$ is an isometry on the
used input and added rows. Compose $F_n$ with this exact transform
and append $N-n$ fixed signs. The resulting map has uniformly
bounded Lipschitz constant and conditional expected squared norm
$n+(N-n)=N$. The solver preserves the first $n$ signs, so its
distance from this map is at most
$\zeta\sqrt n+2\sqrt{N-n}<\gamma\sqrt N$ with high probability.
The comparison in Section~\ref{sec:rotation} uses this same
exact transform before rounding.

Run the solver twice, sharing all the coins and auxiliary Gaussians.
Write $F$ for the resulting map and $L$ for its Lipschitz bound.
Then
\begin{equation}\label{eq:regnoise}
             \E\|F(G)-F(G_\rho)\|^2\le 2(1-\rho)NL^2 .
\end{equation}
Indeed, condition on all shared randomness. For one output coordinate
$F_j$ of $F$, the derivative of $\E[F_j(G)F_j(G_r)]$ at correlation
$0<r<1$ equals
$\E\langle\nabla F_j(G),\nabla F_j(G_r)\rangle$ by Gaussian integration
by parts. Its absolute value is at most $L^2$. Integrate from
$\rho$ to one and sum over coordinates. Convolution with a
Gaussian and passage in $L^2$ justify the calculation for Lipschitz $F_j$.

Except on an event of
probability $o(1)$, the first signing is feasible and both
approximations are within $\gamma\sqrt N$ of their signings.
A Hamming error larger than $\varepsilon N$ then requires
$\|F(G)-F(G_\rho)\|>2(\sqrt\varepsilon-\gamma)\sqrt N$.
Markov's inequality gives the claim with
$C_{a,\varepsilon}=L^2/[2(\sqrt\varepsilon-\gamma)^2]$.
Both failure probabilities for the approximation depend only
on the marginals, so the error is uniform in $\delta$.
\end{proof}

\section{From a power bound to the sharp noise exponent}
\label{sec:sharpnoise}

Below regular capacity, Corollary~\ref{cor:jointsolver} gives
reliable prediction for every vanishing noise level.
Above it we allow the predictor to use an entirely different
algorithm and unlimited computation. We prove an upper bound
even for a fractional output whose laws are close to admitting
a continuation.

Our starting bound, Theorem~\ref{th:resampling} in
Appendix~\ref{sec:predict}, has exponent $N\delta^K$ for some
finite $K$. This exponent can vanish even as $N\delta$ diverges.
We transfer a putative successful prediction to a larger noise
level by repeatedly doubling $s=-\log(1-\delta)$ for $\delta<1$.
Each doubling costs relative entropy because we condition on success.

\begin{theorem}[Linear noise exponent]\label{th:sharpnoise}
Let $M/N\to a>0$ and suppose $\testR(a)$ fails.
Use either Gaussian correlation $1-\delta$
or independent replacement at rate $\delta$ as in
Theorem~\ref{th:resampling}. Let $G,G'$ denote the two raw inputs
and $A=G/\sqrt N$. There exist $c,\epsilon>0$ such that for all
$0\le\delta\le1$ and all measurable cube-valued $f,g$ with shared
independent coins,
\begin{equation}\label{eq:sharpnoise}
 \boxed{\quad
 \Pr\left\{D_{a,A}(f(G))\le\epsilon,\quad
            \frac{\|f(G)-g(G')\|^2}{N}\le\epsilon\right\}
                         \le 2e^{-cN\delta} .\quad}
\end{equation}
\end{theorem}
\subsection{Refining a conditional mean}\label{sec:refinement}

A label of bounded conditional entropy lets us control both the realized prediction error
and the conditional variance in every direction.

In this section use $\langle x,y\rangle=x^\top y/N$ and $|x|=\|x\|/\sqrt N$.
The corresponding covariance operator $\operatorname{Cov}_{\rm Hilbert}$
is the usual covariance matrix divided by $N$.

\begin{lemma}\label{lem:refinement}
Let $Z$ take values in the Hilbert unit ball in finite dimension,
and condition on a state $S$. For $0<\eta<1/4$ we can append
a countably valued label $L$ to $S$ with conditional entropy
$H(L\mid S)$ at most
$C\eta^{-C}$, uniformly in dimension and the conditional law.
Writing $S'=(S,L)$ and $m=\E[Z\mid S']$, we have
\begin{align}
 \|\operatorname{Cov}_{\rm Hilbert}(Z\mid S')\|_{\op}
                         &\le\eta,\notag\\
 \big||Z-m|^2-(|Z|^2-|m|^2)\big|&\le\eta\qquad\text{a.s.}
                                                \label{eq:refinement}
\end{align}
If $p(S)$ is a predictor in the unit ball, we can also require
\begin{equation}\label{eq:refinepred}
                    |Z-m|^2\le |Z-p(S)|^2+2\eta
                           \qquad\text{a.s.}
\end{equation}
The label $L$ is a measurable function of $(S,Z)$.
\end{lemma}
\begin{proof}
Condition on $S$ and partition the range of $|Z|^2,|Z-p(S)|^2$ into intervals of length $\eta/8$,
omitting the second if needed. Recursively split each cell of
mean $m_0$ as follows.
\begin{enumerate}
\item If the covariance norm exceeds $\eta/2$, partition the projection onto a measurable unit eigenvector for the
largest eigenvalue into intervals of length $\eta/8$. Conditional variance
decomposition increases expected squared mean by at least $\eta/4$.
\item Otherwise split by whether $\langle Z-m_0,m_0\rangle$
is above, below or inside $[-\eta/16,\eta/16]$. If the outside
mass is at least $\eta/64$, this gains at least $c\eta^3$
in expected squared mean. Recurse on all children.
\item With smaller outside mass recurse only outside. Inside,
$|m-m_0|\le2\eta/64$ and the covariance is bounded by the
old one divided by the inside probability. Hence
$|\langle Z-m,m\rangle|\le\eta/4$ and \eqref{eq:refinement}
holds. The interval for $|Z|^2$ bounds the deviation of $|Z-m|^2$ from
its conditional mean by $\eta$. Optimality of $m$ and the interval for $|Z-p(S)|^2$ give \eqref{eq:refinepred}.
\end{enumerate}
Telescoping the squared mean bounds the expected number of
splits of the first two types by $O(\eta^{-3})$. The third type
stops with probability at least $1/2$ each time, so its expected
count is at most two. Each split contributes at most $\log(C/\eta)$
nats. Thus $L$ is finite almost surely and has the stated entropy.
\end{proof}

\subsection{Doubling noise with a controlled reverse martingale}
\label{sec:doubling}

Suppose \eqref{eq:sharpnoise} fails. As in
Section~\ref{sec:pin}, fix the shared seeds and obtain a
sequence with error tolerance $\epsilon_N\to0$ and joint event
probability $e^{-D_N}$ satisfying
\begin{equation}\label{eq:doublingrate}
                    D_N+1=o(N\delta).
\end{equation}
Indeed a violation with $c\downarrow0$ gives
$D_N+\log 2<cN\delta$. We may suppose $\delta\to0$ by
Theorem~\ref{th:resampling}. Write $s=-\log(1-\delta)$
and denote by $\Pi_s$ the joint law of the two raw matrices.
It is reversible in its arguments and its transition kernels
compose by addition of times, in either model.

\paragraph{Alternating updates.}
Condition on success. Each state consists of a raw matrix and
the sequence of refinement labels (its \emph{marks}), initially
empty. The state determines a vector in $[-1,1]^N$. At the start
of each level $j\ge0$ denote the two vectors by $Z_0,Z_{-1}$.
At level zero these are $f(G),g(G')$. Perform
$r$ updates at tolerance $\eta_j=r^{-4}(j+1)^{-2}$, with $r\to\infty$
slowly. At update $i$, use Lemma~\ref{lem:refinement} to refine
the state carrying $Z_{i-2}$, with $Z_{i-1}$ as the target and
$Z_{i-2}$ as its predictor. Call the new conditional mean $Z_i$.
The two sides take turns predicting each other. Erasing the
last mark on the updated side recovers its previous state. For $e_i=|Z_i-Z_{i-1}|^2$ ($0\le i\le r$),
\begin{equation}\label{eq:doublestep}
 e_i\le e_{i-1}+2\eta_j,\qquad
 \bigl|e_i-|Z_{i-1}|^2+|Z_i|^2\bigr|\le\eta_j\quad(1\le i\le r).
\end{equation}
Summing gives $\sum_{i=1}^r e_i\le1+r\eta_j$, hence
$e_r\le1/r+(1+2r)\eta_j$.

\paragraph{Doubling the reference time.}
Let $S,T$ be the marked states carrying $Z_r,Z_{r-1}$,
respectively. Given $T$, draw $S_1,S_2$ independently from
the conditional law of $S$. This pair starts the next level.
Under the reference law two transitions of length $2^js$ from
a common midpoint give $\Pi_{2^{j+1}s}$ by reversibility.
For the actual pair we bound the departure from that law by
relative entropy.

Both new values share the predictor $Z_{r-1}$, so the bound
on $e_r$ gives initial squared distance at most
$4(1/r+(1+2r)\eta_j)$. By \eqref{eq:doublestep}, uniformly over levels,
\begin{equation}\label{eq:doublemax}
                    e_i\le\epsilon_N+C/r=:\omega_N.
\end{equation}

\paragraph{The cost of one conditional draw.}
Write $\pi$ for the raw input law, $K_j$ for the transition
at time $2^js$ and $\Pi_{2^js}=\pi K_j$ for the reference pair.
Let $d_j$ be the relative entropy of the level-$j$ raw pair
against this reference. Updating marks leaves $d_j$ unchanged.
Let $h_j$ be the sum of the two conditional mark entropies given
their own raw matrices after the $r$ updates. Each new side
inherits one marginal of the preceding pair. Along any one
line of descent there are at most $r$ new labels per level,
each with the entropy bound of Lemma~\ref{lem:refinement}. Hence
\[
 h_j\le 2\sum_{k=0}^j Cr\eta_k^{-C}\le Cr^C(j+1)^C.
\]
This also bounds the entropy of any earlier mark history at
that level, since erasing later marks recovers the earlier ones.

Write the current side as $(B,L)$, with raw matrix $B$ and
marks $L$, and let $A'$ be the opposite raw matrix.
With $\mathcal L$ denoting law under the conditioned construction,
put $d_B=D_{\rm KL}(\mathcal L(B)\Vert\pi)$. In either orientation,
\[
\begin{aligned}
 \E D_{\rm KL}\bigl(\mathcal L(A'\mid B,L)\Vert K_j(B,\cdot)\bigr)
 &=\E D_{\rm KL}\bigl(\mathcal L(A'\mid B)\Vert K_j(B,\cdot)\bigr)
    +I(A';L\mid B)\\
 &\le d_j-d_B+h_j .
\end{aligned}
\]
The equality inserts the intermediate conditional law given $B$.
The chain rule and reversibility give the first term, and the
conditional mutual information is at most $H(L\mid B)$.

\paragraph{The two children of a midpoint.}
Take $(B,L)=T$ and let $A'_1,A'_2$ be the two raw children.
Given $(B,L)$ they are independent. Compare the triple with
$\pi(dB)K_j(B,dA'_1)K_j(B,dA'_2)$ by giving the reference
midpoint the actual conditional mark law given $B$.
There is no entropy charge for that mark. Discarding the marked
midpoint leaves reference law $\pi K_j^2=\Pi_{2^{j+1}s}$ and gives
\[
 d_{j+1}\le d_B+2(d_j-d_B+h_j).
\]
Since $d_0=D_N$ and $\sum_{j\ge0}2^{-j}(j+1)^C<\infty$,
\begin{equation}\label{eq:doubleentropy}
 d_{j+1}\le 2d_j+2h_j,\qquad d_j\le C2^j(D_N+r^C).
\end{equation}

\paragraph{A path read in reverse.}
Within level $j$ write $S_{j,i}$ for the marked state carrying
$Z_i$ just after update $i$, with $S_{j,0}$ the initial side
carrying $Z_0$. Let $z_{j,i}$ be its value function. By construction
\[
 \E[z_{j,i-1}(S_{j,i-1})\mid S_{j,i}]=z_{j,i}(S_{j,i}),
 \qquad
 \mathcal L(S_{j,r})=\mathcal L(S_{j+1,0}).
\]
The second identity holds because a child is a copy of the
updated side, with its marks and value. Start with the marginal
of $S_{J,0}$. For $j=J-1,\ldots,0$ identify the current state
with $S_{j,r}$ and, for $i=r,\ldots,1$, draw from
$\mathcal L(S_{j,i-1}\mid S_{j,i})$ using fresh randomness.
This samples one path, without retaining a sibling or a midpoint.
Induction preserves each adjacent pair law. Given the whole
path sampled so far, the next draw depends only on the current
state. Thus the values form a martingale, ending at $f$ of the
last raw matrix. Its squared jumps are at most $\omega_N$ and
its one-step conditional covariance norms at most $\eta_j$ at level $j$.

Let $Q_{\rm path}$ denote the law of the raw path alone and
$P_{\rm path}$ the chain starting at $\pi$ with $r$ transitions
$K_j$ at each descending level. The initial cost is at most $d_J$
by marginalization. For each transition, conditioning on the
raw past mixes the conditional kernels given the marked past.
Convexity of relative entropy bounds its mean cost by the
one-draw estimate above with $(B,L)=S_{j,i}$. The chain rule gives
\begin{equation}\label{eq:doublepathcost}
 D_{\rm KL}(Q_{\rm path}\Vert P_{\rm path})
 \le d_J+\sum_{j<J}r(d_j+h_j)\le Cr^C2^J(D_N+1).
\end{equation}
No transition or extra conditioning occurs at a level boundary.

\subsection{A martingale with small quadratic variation in every direction}
\label{sec:noisepath}

Choose $r\to\infty$ slowly and $J$ with
$\lambda_N=2^Js\asymp r^{-2}$. By \eqref{eq:doublingrate}
we can ensure $sr^2\to0$ and $r^{C+2K}(D_N+1)/(Ns)\to0$
for the exponent $K$ of Theorem~\ref{th:resampling}.
Then $r\lambda_N\to0$ and \eqref{eq:doublepathcost} is
$o(N\lambda_N^K)$.

\paragraph{Continuous interpolation.}
Sample each reverse transition by a measurable function of
the current state and $\Phi(W_1)$ for an independent Brownian motion $W$.
The conditional expectations of the next value along this
motion give a continuous cube martingale by Brownian representation.
Concatenate, revealing the sampled state at each endpoint.
Let $B_i$ be the increment of the matrix of quadratic covariations
on step $i$, divided by $N$. Its conditional mean $\bar B_i$ given
the state at the start of the step is the conditional covariance
operator of the next vector. Hence
\[
 \left\|\sum_i\bar B_i\right\|_{\op}\le r\sum_{j<J}\eta_j=o(1),
 \qquad \sum_i\E\tr B_i\le1 .
\]
Throughout a step the expected remaining trace given the
history is at most $4\omega_N$ by conditional isometry, since
both endpoints and interpolant lie within $\sqrt{\omega_N}$
of the starting point. Integrate against trace increments,
or stop at deterministic trace levels, to get
$\E(\tr B_i)^2\le8\omega_N\E\tr B_i$.
By martingale orthogonality,
$\E\|\sum_i(B_i-\bar B_i)\|_F^2\le\sum_i\E(\tr B_i)^2=o(1)$.
Thus the unnormalized matrix of quadratic covariations has operator norm $o_{\mathbb P}(N)$.

\paragraph{Why the initial matrix suffices.}
Let $A^0,A^1$ be the normalized initial and final designs.
Their reference correlation is $\exp[-rs(2^J-1)]\to1$.
Under the reference law the raw entry differences are independent centered uniformly
subgaussian with vanishing variance. Hence
\begin{equation}\label{eq:doublefixed}
 \|A^0-A^1\|_{\op}=o_{\mathbb P}(1),\qquad
 \|A^0\|_{\op}=O_{\mathbb P}(1),
\end{equation}
and $A^0$ satisfies Proposition~\ref{prop:unirev}. Indeed
\eqref{eq:roterror}, sphere nets and that proposition give
exponentially small failure at every fixed accuracy.
Transfer these estimates from the reference law $P$ to the
conditioned path law $Q$ using \eqref{eq:doublepathcost} and, for
each failure event $F$,
$Q(F)\log(1/P(F))\le D_{\rm KL}(Q\Vert P)+\log 2$.

For the martingale endpoints $X^0,X^1$, conditioning gives
$D_{a,A^1}(X^1)\le\epsilon_N$. Changing to $A^0$ costs at most
$\sqrt{N/M}\|A^0-A^1\|_{\op}$ in row distance.
Lemma~\ref{lem:fixedpath} applied at the known $A^0$ gives
\begin{equation}\label{eq:doubletarget}
                   D_{a,A^0}(X^0)=o_{\mathbb P}(1).
\end{equation}

\paragraph{The final prediction.}
The first marginal of the level-$J$ pair before updating is the
start of the reverse path. Thus \eqref{eq:doubletarget} controls
its deficit, and \eqref{eq:doublemax} controls the distance to
the other value. Joint success at fixed tolerances has probability
tending to one. Write $(B_i,L_i)$ for the two marked states.
Under $\Pi_{\lambda_N}$ sample the two marks independently,
each from its actual conditional law given its own matrix.
By the chain rule the entropy of the actual marked pair
relative to this reference is
\[
 d_J+H(L_1\mid B_1)+H(L_2\mid B_2)
     -H(L_1,L_2\mid B_1,B_2)
 \le d_J+h_J=o(N\lambda_N^K).
\]
The entropies here use the actual law. Under the reference
each value is a randomized function of its own matrix. Theorem~\ref{th:resampling}
bounds success by $2\exp[-cN(1-e^{-\lambda_N})^K]$, contradicting
the binary entropy inequality. This proves Theorem~\ref{th:sharpnoise}.

\section{Exact measurements together with a noisy full matrix}
\label{sec:hybrid}

An exact transcript fixes part of each row field before the noisy
observation arrives. The measurements can depend on previous
answers, so the known shifts may be correlated with the correction
made from the noisy copy. We account for both in a single variance
bound. This is where the proofs for queries and prediction meet.

\begin{theorem}[Prediction with an exact transcript]\label{th:hybrid}
Let $G$ be a raw standard Gaussian matrix, $A=G/\sqrt N$,
$G_\rho=\rho G+\sqrt{1-\rho^2}\,G'$ for an independent copy
$G'$, and $M/N\to a>0$. Suppose $\testR(a)$ fails.
There are $\beta,c,\epsilon>0$ such that the following holds.
Let $\mathcal T(G)$ be the transcript of any strategy making
at most $\beta N^2$ adaptive scalar linear measurements of $G$.
The strategy uses only previous exact answers and independent
randomness. It completes all measurements before seeing $G_\rho$.
For arbitrary measurable cube-valued $f,g$ and $0\le\rho\le 1$,
\begin{equation}\label{eq:hybrid}
 \Pr\left\{D_{a,A}(f(G))\le\epsilon,\quad
       \frac{\|f(G)-g(\mathcal T(G),G_\rho)\|^2}{N}
                      \le\epsilon\right\}
                \le 2\exp(-cN(1-\rho)).
\end{equation}
Shared independent randomness, including the strategy's coins,
is allowed. The solver $f$ has the full unperturbed matrix.
\end{theorem}

We start with product queries. Section~\ref{sec:hybfinish}
then simulates the scalar record jointly with the noisy copy.

\subsection{Starting the revelation after an adaptive product transcript}
\label{sec:hybridprod}

Write $\mathcal V,\mathcal U$ for the forward and transpose
spans. By Section~\ref{sec:innovations} the undisclosed Gaussian
is standard on $\mathcal U^\perp\otimes\mathcal V^\perp$.
Keep the measured projection fixed and apply Gaussian noise of
correlation $\rho$ on the complement. The resulting transitions
form a reversible semigroup. Both endpoints reproduce
the transcript by induction, and adding fresh noise in the measured subspace recovers the predictor's observation.

For $k=o(N)$ products we first exclude vanishing errors at
probability $e^{-D}$ with $s=1-\rho$ satisfying
\begin{equation}\label{eq:hybpre}
  L_N=\log\frac{N}{D+k+1}\to\infty,\qquad
                      1+\log(1/s)=o(L_N) .
\end{equation}
Take $\rho\ge\sqrt3/2$ as in Section~\ref{sec:pin} and fix
coins by averaging. Use the padded innovations of
Section~\ref{sec:innovations}, omitting the final forward call
on the unknown output. Let $A_0$ be the conditional mean of $A$ given the transcript.
Complete it by adding
$P_{\mathcal U^\perp} W P_{\mathcal V^\perp}/\sqrt N$ with $W$
independent standard Gaussian. For $x=f(G)$ set
$a_i=v_i^\top x/N$, $b_j=C_j^\top x/N$ and $z=P_{\mathcal V}x$.
Then
\begin{equation}\label{eq:hybrep}
     Ax=\sum_i a_iR_i+\sum_j b_j u_j+
                  W(x-z)/\sqrt N+o(\sqrt N)
\end{equation}
with failure probability $e^{-\Omega(N)}$ at each fixed tolerance
for the error divided by $\sqrt N$. The operator estimates
behind \eqref{eq:prodrep} apply uniformly to $z$.
For $x-z$ the known contribution is $\sum_j u_j C_j^\top(x-z)/N$.
Conditional on the transcript and the complement seen by $f$,
the omitted projection of $W(x-z)/\sqrt N$ onto $\mathcal U$
is Gaussian of variance at most one on $o(N)$ dimensions.

\paragraph{Fixing the coefficients.}
Use \eqref{eq:hybrep}, the norm bounds and the uniform block
estimates from Section~\ref{sec:innovations} at slowly improving
accuracies. From \eqref{eq:prodfresh} we use only the two Gaussian
innovation laws with their independence from earlier blocks,
the two quadratic form bounds and the cross moments with the
output. Indeed $\sum_s V_s=z=P_{\mathcal V}x$ and
$\sum_s A_s=\|z\|^2/N\le\|x\|^2/N$ before localization.
The cross moments follow directly from the definitions of
$a_i,b_j$. Each fixed accuracy fails with exponentially small
probability. By averaging, fix a transcript, including the padded innovations,
on which the conditional success probability is at least $e^{-D}/2$.
Localize the two bounded coefficient vectors within $t_N\downarrow0$
of centers $a_i^0,b_j^0$. Restricting to one cell of a Euclidean net increases the negative
log probability by at most $O((k+1)\log(C/t_N))$, preserving
\eqref{eq:pinrates} for slowly decreasing $t_N$. Write
\[
 z^0=\sum_i a_i^0v_i,\qquad
 y^0=\sum_i a_i^0R_i+\sum_j b_j^0u_j,\qquad E_N=\sum_i(a_i^0)^2.
\]
The predictor still receives the original observations.
The centers are used only in the analysis. In choosing the cell
we intersect success with all the preceding good events, including
the bound on the omitted projection. Thus these estimates hold
on the restricted event itself, before any change of law. Substituting them
into \eqref{eq:hybrep} changes the field by $o(\sqrt N)$ in
Euclidean norm by the norm bounds.

Use a Brownian endpoint $W_1=W$ and $W_{\rho^2}/\rho$ for its
noisy copy. The restricted event still depends only on these
two observations. Thus Section~\ref{sec:pin} gives \eqref{eq:pindiffuse} for the posterior mean $X_p$ of $x$.
In particular its matrix of quadratic covariations at time one
has operator norm $o(N)$ in conditional probability. The coefficients of $X_p$ stay in the same Euclidean balls
by conditional expectation. Uniformly,
$\|X_p-z^0\|^2/N=\|X_p\|^2/N-E_N+o(1)$.

\paragraph{Variance contributed by the unmeasured subspace.}
Take subsequential limits $E_N\to E$, $\|X_0\|^2/N\to T_0\ge E$.
Thus $E$ is the limit of $\|P_{\mathcal V} f(G)\|^2/N$.
Let $p$ be the time spent revealing the residual matrix and $t$
the second-moment clock of the columns.
The row variance parameter $q$ starts at $E$ from the record. Revealing
the residual matrix for time $p$ adds $p(t-E)$.

Use fields $Y_p=y^0+W_p(X_p-z^0)/\sqrt N$ with the changed-law
drift included in $W_p$. The terminal error is $o(\sqrt N)$.
We adapt the proof of Lemma~\ref{lem:partialpath} to the
residual matrix. Equations \eqref{eq:revfp}--\eqref{eq:revjoint}
now hold with
\begin{equation}\label{eq:hybclock}
                    q=E+p(t-E),\qquad q\le t .
\end{equation}
In \eqref{eq:revito} replace $X$ by $X-z^0$ in $\mathsf M_X$ and
in the negligible drift $e$. The product drift $b(V)$ is
unchanged since $z^0$ is fixed. At the start of a block with
$p>0$ the frozen vector is
$(X_p-z^0)/\sqrt p$, giving a variance increment $pT+(t-E)P+o(1)$ for block
increments $T$ of $t$ and $P$ of $p$. The joint bound \eqref{eq:joint} needs
only the norm bound on the frozen vector. Attach the terminal continuation as in
Section~\ref{sec:join}. This leaves an interval $T_0\le u\le2$
starting at the limiting laws of $X_0,y^0$ and ending at signs
and nonnegative rows.

\subsection{Combining the transcript and residual variance bounds}
\label{sec:hybcarry}

We use the clock $u=p+t$ from Section~\ref{sec:revpath}, with
primes denoting derivatives in $u$. For the row law $\nu_u$,
$g_u$ is the drift and $L_u$ the measure of local variance rates.
The two terms in \eqref{eq:revjoint} bound the squared drift
and the squared shortfall in row volatility. The known row shifts affect only the drift cost. We must
bound their cross term with the subsequent drift on every
remaining interval.

\paragraph{The initial segment.}
Apply Section~\ref{sec:prodclocks} to the centers at tolerance
$\gamma$, using the scalar empirical limit of $X_0$ as output.
The coefficient bounds for $X_0$ and orthogonality give
\[
 \E X_0 V_s=A_s,\qquad \E X_0 H_s=B_s,\qquad
 \sum_s A_s=E\le T_0=\E X_0^2 .
\]
Indeed the normalized inner products of $X_0$ with $V_s,H_s$
differ from $A_s,B_s$ by $O(t_N)$ before passage to the limit.
Boundedness of $X_0$ and the block norm bounds give uniform
integrability. Symmetrize the column laws and rates throughout, which can
only increase affinity. Reveal $X_0$ itself after the last block,
requiring zero gain on this final step. This allows the column clock to end at $T_0$ even when $E<T_0$. Hence
\[
       \int_{t_s}^{T_0}h^2\,dt\ge\sum_{r>s} B_r,\qquad
       t_s=\sum_{r\le s}A_r,\quad t_0=0 .
\]
Embed $G_s$ as Brownian increments through time $E$, so
$Y_0^*=Z_E+\sum_s U_s$ has the initial row law. The projection
of each prefix sum of $U_r$ onto the full Brownian path uses
only $Z_{\le t_s}$. Fixing the transcript and the coefficient
centers fixes the row shifts $U_s$. Squaring the sum of a shift
and the later drift introduces
a cross term. Equation~\eqref{eq:hyborth} shows that it vanishes
before we take weak limits.

\paragraph{The known row directions.}
For any suffix (including the full and empty ones), write
$U=\sum U_s$, $J=\sum B_s$ over that suffix. Use $U_N$ for
its empirical vector, formed with the fixed centers. Then
$U_N\in\mathcal U$ and $\|U_N\|^2/N\to J$ by orthogonality.
The limiting mark need only satisfy $a\E U^2\le J$.
For the product drift $b_N$ in \eqref{eq:revito} we claim
\begin{equation}\label{eq:hyborth}
           \frac1N U_N^\top\int_0^1 b_N(p)\,dp\to0 .
\end{equation}

First fix the padded transcript and centers. Under the original
Gaussian completion, condition also on the part of $W_1$ used
by the selector. This fixes $x$ but leaves the omitted projection
$P_{\mathcal U}W_1(x-z)/\sqrt N$ Gaussian in at most $o(N)$
dimensions. The resulting high-probability estimate was included
in the restricted event. After conditioning on that event and
revealing the bits, we use only the resulting norm bound. Indeed,
since $X_1=x$,
\[
 \frac{\|P_{\mathcal U}(Y_1-y^0)\|}{\sqrt N}
 \le \frac{\|P_{\mathcal U}W_1(x-z)\|}{N}
       +\frac{\|W_1\|_{\op}}{\sqrt N}\,
        \frac{\|z-z^0\|}{\sqrt N}=o(1).
\]
Here the design norm is bounded in conditional probability by
\eqref{eq:pindiffuse} and the Brownian norm bound.

Under the changed law, decompose
$Y_1-y^0=M^Y_1+\int_0^1(b_N+e_N)\,dp$ as in \eqref{eq:revito}.
Since $U_N$ is known at time zero, Section~\ref{sec:revpath} gives
\[
 \left\langle N^{-1}U_N^\top M^Y\right\rangle_1
 \le\frac{\|U_N\|^2}{N}\frac{\|\langle M^Y\rangle_1\|_{\op}}{N}
 =o_{\mathbb P}(1).
\]
The projected error is at most
$(\|U_N\|/N)(\int_0^1\|e_N\|^2dp)^{1/2}=o_{\mathbb P}(1)$.
Stopping at
a small bracket and using the isometry makes the projected
martingale negligible. Subtraction gives \eqref{eq:hyborth}
in conditional probability, simultaneously for the finitely
many suffixes at fixed $\gamma$. Select the limiting paths
only after imposing these bounds. The cancellation is over
the whole interval and need not hold on individual blocks.

\paragraph{Variance bounds conditional on the initial row data.}
Retain the initial marks $(G_s,U_s)_{s\le l}$ in the row state
laws. For the rate equations use successively finer finite
partitions generating their Borel sets, with null boundaries
under the limiting mark law. Fix them on the chosen transcripts
before sampling the path. Multiplying row tests by label indicators
leaves the frozen-gradient and oscillation bounds unchanged.
Use a diagonal subsequence, keeping the finite part of the
quadratic rates on each label. At the join, condition the
continuation on the terminal row alone. Thus \eqref{eq:revjoint}
holds for the marked laws $\nu,g,L$ at each finite resolution.

For a bounded label approximation $\widetilde U$ put
$e=a\E|U-\widetilde U|^2$ and
$\mathcal C=\int_{T_0}^2(a/p)
 \int(\sqrt{q'\,d\nu_u}-\sqrt{dL_u})_+^2du$,
zero where $p=0$. With $0/0=0$,
\begin{equation}\label{eq:hybshift}
 a\int_{T_0}^2 p'\int
           (g/p'+\widetilde U)^2\,d\nu_u\,du +\mathcal C
       \le \int_{T_0}^1 h(t)^2\,dt+J+C\sqrt e
                                      + C e .
\end{equation}
To see why the full-interval cancellation suffices, keep the
drift norm in every block inequality of Section~\ref{sec:revpath}.
Put $P_I=\Delta p$ and $b_I=\int_I b_N\,dp$. For $P_I>0$,
\[
 \frac{\|b_I+P_IU_N\|^2}{NP_I}
 =\frac{\|b_I\|^2}{NP_I}
  +\frac{2U_N^\top b_I}{N}
  +P_I\frac{\|U_N\|^2}{N}.
\]
For $P_I=0$ both drifts vanish. Sum with unit weight over all
blocks. The last two terms together contribute $J+o(1)$ by
\eqref{eq:hyborth} and $\sum_I P_I=1$. Omitting early blocks
could spoil this cancellation. Near $p=0$ keep just the drift
bound, valid without dividing by the starting time of the block,
\[
 \frac{\|b_I\|}{\sqrt{NP_I}}\le
 \frac1N\sum_j\left(\int_I (V_pV_p^\top)_{jj}\,dp\right)^{1/2}.
\]
Indeed sum the $j$th contributions to $b(V_p)$ by the triangle
inequality and apply Cauchy--Schwarz in time to each. Elsewhere
retain both terms of \eqref{eq:joint}, testing volatility only
away from $p=0$ and then exhausting $p>0$.

Now dualize the shifted square. For a bounded row test $l$ the
new linear term is $2\sum_I P_I l_I^\top U_N/N$. Replacing
left endpoints by current values costs $o(1)$ by the averaged
oscillation estimate and $\|U_N\|^2/N=O(1)$. Retain the full mark
in the weak state limit for this term. Truncation is valid by
uniform integrability of its first moment. If $Y$ is the current
field and $\ell$ the finite label, put
$m_u(Y,\ell)=\E[U\mid Y,\ell]$ under the time-$u$ state law.
The drift dual at this resolution becomes
\[
 a\sup_l\int_{T_0}^2\!\int
 \{2l(g+p'm_u)-p'l^2\}\,d\nu_u\,du
   =a\int_{T_0}^2 p'\!\int(g/p'+m_u)^2\,d\nu_u\,du .
\]
Together with $\mathcal C$ this costs at most
$J+\int_{T_0}^1 h^2\,dt$. The attached continuation contributes
only to $\mathcal C$, since $p'=0$ there. The label approximation
$\widetilde U$ is $\ell$-measurable. Conditional Jensen and the
fixed mark marginal give
\[
 a\int_{T_0}^2 p'\!\int(m_u-\widetilde U)^2\,d\nu_u\,du
 \le a\E(U-\widetilde U)^2\int_{T_0}^2p'\,du=e .
\]
The triangle inequality for the drift norm gives \eqref{eq:hybshift}.
In particular no convergence of empirical second moments of
the marks is required.

\paragraph{Projection with initial marks.}
Use Section~\ref{sec:projection} with $T=T_0$, $Y_*=Y_0^*$,
the full initial marks and $Z_{\le E}$, extending $Z$ independently.
At label resolution $m$, the projection gives one pair of
controls $(F^{(m)},C^{(m)})$ satisfying \eqref{eq:projectioncost}.
Each bounded label approximation $\widetilde U_m$ is known
at the start. By the shifted estimate in Section~\ref{sec:projection},
the \emph{same} pair satisfies
\[
 a\int_{T_0}^2\E\big[(F^{(m)}_u+\sqrt{p'}\widetilde U_m)^2+
                   (C^{(m)}_u)^2\big]\,du
 \le J+\int_{T_0}^1 h^2\,dt+o_m(1)
\]
as soon as $\widetilde U_m\to U$ in $L^2$. Such approximations
exist for all suffixes by truncation and conditional expectation
on the increasing labels. The shift converges strongly because
$\int p'\,du=1$. On the common space of initial marks and
Brownian paths, take one weakly convergent subsequence of the
pairs. Bounded linearity of \eqref{eq:hybL} preserves weak
convergence of the terminal values, so the closed convex cone
of nonnegative variables contains the limit. Lower semicontinuity
for each shifted norm and on each interval for the unshifted
cost gives
\begin{align}
       a\E(F_u^2+C_u^2)&\le t'h(t)^2\quad\text{a.e.},\notag\\
       a\int_{T_0}^2\E[(F_u+\sqrt{p'}U)^2+C_u^2]\,du
            &\le J+\int_{T_0}^1 h^2\,dt
                             \quad\text{for every suffix}. \label{eq:hybproj}
\end{align}

\paragraph{Conditional variance on each remaining interval.}
The map $\mathcal L$ in \eqref{eq:hybL} is a contraction and
$\mathcal L(\sqrt{p'}U,0)=U$. Project \eqref{eq:endprojection}
onto the path of $Z$ alone. Use this nonnegative variable
in \eqref{eq:terminal}. Its difference $\Delta$ from $Z_1$ is the projection of
$\sum_s U_s+\mathcal L(F,C)$.

For the total squared cost use the full suffix and contraction
in \eqref{eq:hybproj}. For $t\ge T_0$ the projection of
$\sum_s U_s$ uses only $Z_{\le E}$, and that of the control
contribution through column time $t$ uses only $Z_{\le t}$,
since $q\le t$ and the Brownian future is independent of
the initial information. The unshifted bound on the rest
gives the remaining inequality. At an earlier boundary
$t_s\le E$ the projection of $\sum_{r\le s}U_r$ uses only
$Z_{\le t_s}$. Apply the shifted bound and contraction with
$U=\sum_{r>s}U_r$ to obtain
\[
  a\E|\Delta-\E_{t_s}\Delta|^2
        \le \sum_{r>s}B_r+\int_{T_0}^1 h^2
        \le \int_{t_s}^1 h^2 .
\]
For $E\le t\le T_0$ use the empty suffix. Interpolate the
remaining inequalities inside the blocks with error at most
$\gamma$ as in Section~\ref{sec:prodclocks}, and then let
$\gamma\downarrow0$. Closure in Section~\ref{sec:bridge} gives
$\testR(a)$, a contradiction. Thus \eqref{eq:hybpre} precludes vanishing errors.

\subsection{Sharpening the exponent and simulating the transcript}
\label{sec:hybfinish}

For products \eqref{eq:hybpre} gives constants $\epsilon,c,K>0$
such that prediction at tolerance $\epsilon$ has probability at most
\begin{equation}\label{eq:hybpreexp}
                    2\exp\{k-cN(1-\rho)^K\}.
\end{equation}
Otherwise use $\epsilon=1/j,c=e^{-j},K=j$ to obtain
$D+k+\log2<e^{-j}N(1-\rho)^j$, contradicting \eqref{eq:hybpre}.
Failure of the sharp estimate for all small linear budgets would
give $k=o(N)$ and $D+1=o(N(1-\rho))$, hence $1-\rho\to0$.
Apply Section~\ref{sec:doubling} to the reversible complement
channel. The record is recovered from either endpoint.
At time $t$ the conditional difference is a projected Gaussian
scaled by $\sqrt{2(1-e^{-t})}$, so \eqref{eq:doublefixed} follows
by sphere nets. Choose $r$ slowly enough that also
$k=o(N\lambda_N^K)$. Then \eqref{eq:hybpreexp} gives the same
final entropy contradiction. This proves the sharp bound for
at most $\beta_0N$ products for some $\beta_0>0$.

\paragraph{Arbitrary linear measurements.}
In Theorem~\ref{th:msim} let $X$ be the original matrix and
$G$ the simulator's input. Given the entire simulated history,
$G_*$ remains standard Gaussian on the active space. Regression
gives the joint completion
\begin{equation}\label{eq:hybregress}
               X=m+K G_*+LZ,\qquad KK^*+LL^*\preceq I,
\end{equation}
with known coefficients and an independent standard Gaussian $Z$.
Indeed $T$ is affine in $G_*$, and conditioning on successive
linear observations at their realized directions only decreases
covariance. Take the private coins for scalar answers to be their
standardized innovations, so they reveal no further information.

The selector uses $G$ and the shared coins to compute $f(X)$.
The predictor knows the history from the exact product record
and the coins. From the active part $G_{*,\rho}$ of its noisy
copy, the shared $Z$ and a fresh standard Gaussian $V$, it forms
\[
     \rho m+K G_{*,\rho}+\rho LZ+
               \sqrt{1-\rho^2}(I-KK^*)^{1/2}V .
\]
Given the completion data this has mean $\rho X$ and covariance
$(1-\rho^2)[KK^*+(I-KK^*)]=(1-\rho^2)I$. This reproduces the
joint law without using the noisy copy to choose queries.

Choose the fixed $b$ in Theorem~\ref{th:msim} sufficiently
small relative to the product prediction tolerance and
then $\beta$ small enough to require at most $\beta_0N$
products. As in Section~\ref{sec:msim}, the operator bound
transfers the target estimate to the simulated input, adding
at most $e^{-c_bN}$ to \eqref{eq:hybrid}. Decreasing the final $c$
absorbs this error, using the trivial bound one when
$N(1-\rho)$ is small. This proves Theorem~\ref{th:hybrid}.

\begin{proof}[Proof of Theorem~\ref{th:bothB}]
Apply \eqref{eq:identify} and Theorem~\ref{th:hybrid} with
$D_{a,A}=0$ and $\|x-y\|^2=4\dd(x,y)$ for feasible $x$ and
a signing $y$. Theorem~\ref{th:noisematch} matches the exponent
by ignoring the record, since $N\delta\to\infty$.
\end{proof}

\section{Matching the prediction bound below storage capacity}
\label{sec:matchnoise}

We now construct a selector that attains the exponent of
Theorems~\ref{th:predictB} and~\ref{th:bothB}. It can ignore the
exact measurements. The difficulty is to choose among many
signings so that a small change in the matrix has a controlled
effect on the choice. We maximize a random linear score penalized
for deficient rows. A small translation of the score favors the
same signing on a noisy input. The selector can then repair the
signing provided it changes few coordinates.

\subsection{Repairing a small squared deficit}\label{sec:repair}
\begin{lemma}\label{lem:smallrepair}
Fix $b>0$ and $\zeta>0$. For independent standardized uniformly
subgaussian entries, with high probability every signing $x$ with
$\|(b\one-Ax)_+\|\le\epsilon\sqrt N$ admits a signing within
$\zeta\sqrt N$ of $x$ of margin at least $b/4$, for sufficiently
small fixed $\epsilon>0$.
\end{lemma}
\begin{proof}
We combine the uniform correction of \cite[Section~3.1]{Reg}
with the displacement bound in \cite[Lemma~6]{Reg}.
Here every estimate must hold for all signings at once, since
we will choose the signing after observing the matrix.

Fix small rational $\theta>0$ and rational floors
$3b/4<k_0<b$ and $b/2<k_1<2b/3$.
For small enough $\theta$, $(1-\theta)k_0>k_1$.
The deficit at $k_0$ is bounded by the deficit at $b$.
Thus, for small enough $\epsilon$, the correction gives a cube
point $y$ with
\[
 Ay\ge k_1\one,\qquad \|y-x\|\le 2\theta\sqrt N+o(1),\qquad
 r=1-\|y\|^2/N\le 4\theta+o(1).
\]
The uniform row bound in \cite[Eq.~(3.4)]{Reg} holds with high
probability under exactly our entry assumptions.
Apply the rounding lemma with residual bound $5\theta<1/4$.
It gives a signing $z$ with
\[
 \|z-y\|\le\sqrt{Nr}+O(1),\qquad
 \min_i(A(z-y))_i\ge -C\sqrt\theta\log^2(e/\theta)-o(1).
\]
Choose $\theta$ first so that $2\theta+\sqrt{5\theta}<\zeta$
and the limiting loss is less than $b/4$, then choose $\epsilon$.
This proves the claim.
\end{proof}

\subsection{One penalty for existence and selection}\label{sec:score}
For $b,B>0$ and a field $h\in\R^N$ independent of $G$, maximize over
signings with a fixed tie rule
\begin{equation}\label{eq:score}
 F(G,h,x)=h^\top x-B L_b(x),\qquad
 L_b(x)=\sum_i\ell(b-(Ax)_i),\qquad
 \ell(z)=\tfrac12(z_+^2-(z-1)_+^2).
\end{equation}
Let $x=x(G,h)$ denote the maximizer. Both $\ell$ and $\ell'$
are 1-Lipschitz. The penalty grows only linearly for large deficits. To use
Lemma~\ref{lem:smallrepair}, we must turn a small value of
$L_b(x)/N$ into a bound on the squared deficit.
To obtain it we control the largest row losses by omitting the
corresponding rows from the optimization.

Write $\ell_i$ for the row losses. For each set $I$ of $k$ rows,
let $x^{(-I)}$ maximize the score omitting $I$. Adding the
optimality inequalities gives
$\sum_{i\in I}\ell_i(x)\le\sum_{i\in I}\ell_i(x^{(-I)})$.
Given $h$ and the other rows the latter losses are independent
and uniformly subgaussian. A tail bound summed over
$\binom Mk\le(eM/k)^k$ choices and all $k$ bounds the $k$-th
largest loss by $C\sqrt{\log(eM/k)}$ with high probability.
Thus for any fixed $0<\eta<1$, summing the largest $\eta M$
squares and bounding the rest by their maximum times the sum,
\[
 \frac{\|(b\one-Ax)_+\|^2}{N}
 \le C\left(\eta\log(e/\eta)+\sqrt{\log(e/\eta)}\,L_b(x)/N\right),
\]
since $z_+^2\le C(\ell(z)+\ell(z)^2)$. The probability estimate
is uniform in the independent field.

\begin{proposition}\label{th:nearstatic}
For every $0<a<\sat$ the independent standardized uniformly
subgaussian model admits, with high probability, a signing
with a fixed positive margin.
\end{proposition}
\begin{proof}
Take $h=0$ and $R_N=\min_x L_b(x)/N$. At a higher feasible
Gaussian load, use a measurable selector after the rotation in
Section~\ref{sec:rotation}. For some fixed $b>0$ this gives
$R_N=0$ with high probability at load $a$. A fixed signing
bounds $\E R_N^2$ uniformly, so $\E R_N\to0$.

To transfer this expectation, convolve $\ell$ with a smooth
probability density supported on $[-\xi,\xi]$ and denote the
resulting loss by $L_b^\xi$. For fixed $\xi,\beta>0$,
\[
 Q=-\frac1{\beta N}\log\sum_x e^{-\beta L_b^\xi(x)},\qquad
 |Q-R_N|\le (M/N)\xi+\frac{\log2}{\beta}.
\]
The smoothed penalty has bounded first three derivatives.
In one raw entry the $j$-th derivative of each loss is
$O_\xi(N^{-j/2})$ for $1\le j\le3$. Differentiating the log
sum gives $|\partial^3 Q|\le C_{\xi,\beta}N^{-5/2}$ from a
third derivative, a covariance and a third centered moment.
Matching two moments and summing the Taylor remainders over
$MN$ replacements changes $\E Q$ by $O_{\xi,\beta}(N^{-1/2})$.
Let $N\to\infty$, then $\xi\downarrow0$ and $\beta\to\infty$.
Thus $\E R_N\to0$ also for the independent array.
Markov's inequality and the preceding deficit estimate with
small $\eta$ allow Lemma~\ref{lem:smallrepair} at margin $b$.
\end{proof}

\paragraph{Choosing and repairing the maximizer.}
Now take a feasible positive margin $b$ from
Proposition~\ref{th:nearstatic} and an independent standard
Gaussian $h$. On feasibility and $\|h\|\le2\sqrt N$ the maximizer
$x=x(G,h)$ satisfies $L_b(x)\le4N/B$. Choose $\eta$ small,
then $B$ large. By the same deficit estimate and
Lemma~\ref{lem:smallrepair}, the nearest signing $f(G,h)$ of
margin $b/4$ lies within $\zeta\sqrt N$ of $x$ with high
probability for any prescribed $\zeta>0$. Use a fixed tie rule
and a default signing on failure, so repair depends only on $G,x$.

\paragraph{Increasing the score gap by translating the Gaussian field.}\label{sec:gaps}
For $0<s\le N$ translate $h$ by $(s/N)x$. For every other signing $y$, the score difference
$F(G,h+(s/N)x,x)-F(G,h+(s/N)x,y)$ is at least
\begin{equation}\label{eq:scoregap}
                    (s/2N)\|x-y\|^2 .
\end{equation}
Hence the translated regions of maximization are disjoint. On
$\|h\|\le2\sqrt N$ the Gaussian density ratio is at least
$e^{-2s-s^2/(2N)}$. The translation leaves $G$ and the maximizing signing unchanged,
so the repaired signing is unchanged. The score gap and the
distance bound for the repair hold jointly with probability at least
$(1-o(1))e^{-2s-s^2/(2N)}$ uniformly in $s$.

\subsection{Matching the linear exponent and the degree bound}
\label{sec:noisematch}

\begin{theorem}\label{th:noisematch}
Fix $0<a<\sat$ and $\xi>0$. Let $(G,G')$ be a Gaussian pair
at correlation $1-\delta$ or a pair formed by independent replacement
at rate $\delta$ for standardized uniformly subgaussian entries.
There are $b,c_\xi,C_\xi>0$ and a signing rule $f$ attaining margin
$b/4$ with high probability such that for each $\delta\in[0,1]$
a predictor $g$ with shared independent randomness satisfies
\begin{equation}\label{eq:noisematch}
 \Pr\{Af(G)\ge (b/4)\one,\
             \|f(G)-g(G')\|^2\le\xi N\}
                      \ge c_\xi e^{-C_\xi N\delta}
\end{equation}
for all large $N$. In addition, one can choose a positive-margin signing rule $f$ that admits a vector approximation $P$ with $\E\|P(G)-f(G)\|^2/N\le\xi$
and degree at most $C_\xi N$. Here degree counts total Hermite
degree in the Gaussian model and the largest number of distinct
entries in a nonzero orthogonal component under replacement.
\end{theorem}
\begin{proof}
Use \eqref{eq:score} with a sufficiently small repair radius.
Let $h,h'$ be standard Gaussian fields at correlation $1-\delta$,
independent of the matrix pair. Write $x=x(G,h)$,
$x'=x(G',h')$. The expected loss in the second objective
of using the first maximizer satisfies
\begin{equation}\label{eq:scoreloss}
     0\le \E[F(G',h',x')-F(G',h',x)]\le C N\delta.
\end{equation}
The maxima have equal expectations. Given $G,h$, the change
in $Gx/\sqrt N$ has mean $-\delta Gx/\sqrt N$ and row variances
$2\delta-\delta^2$ for Gaussian noise or
$\delta+\delta(1-\delta)N^{-1}\sum_jG_{ij}^2$ for replacement.
Thus its expected squared norm is $O(N\delta)$ since
$\E\|A\|_{\op}^2=O(1)$. Taylor's inequality with $|\ell'|\le1$
and 1-Lipschitz derivative, and $\E[h'-h\mid G,h]=-\delta h$,
give \eqref{eq:scoreloss}.

For \eqref{eq:noisematch} the selector repairs $x$, while the
predictor returns $x'$ without repair.
Under a comparison law translate $h'$ by $L\delta x$, keeping
the other variables fixed. For $\delta>0$ the relative entropy
of the new joint law is
\[
            \frac{L^2\delta^2 N}{2(1-(1-\delta)^2)}
                    \le L^2\delta N/2 .
\]
With probability at least $3/4$ $F(G',h',x')-F(G',h',x)$ before translation is at most $4C N\delta$.
On this event the maximizer $y$ after translation satisfies
$L\delta\|x-y\|^2/2\le4C N\delta$. For sufficiently large
fixed $L$ this and the first repair give the desired error
with probability at least $1/2$ under the comparison law.
The binary entropy bound gives \eqref{eq:noisematch}, and
$\delta=0$ is immediate. In the original law both auxiliary fields
can be produced from shared independent seeds.

For the degree bound we need the signing to change little
on average. Use the same field $h'=h$ on both inputs, which
preserves \eqref{eq:scoreloss}.
If \eqref{eq:scoregap} holds at $x'$ and $\|x-x'\|\ge\eta\sqrt N$,
the loss is at least $s\eta^2/2$. For $0<s\le1$, Markov's inequality gives
\begin{equation}\label{eq:smallgap}
 \Pr\{\|x-x'\|\ge\eta\sqrt N\}
 \le Cs+CN\delta/(s\eta^2)+o(1).
\end{equation}
Choose $\eta,\zeta$, then $s$, then $N\delta$ sufficiently
small positive constants. The normalized expected squared
change after repair is arbitrarily small by boundedness.
Conditionally on $h$, orthogonality weights level $j$ by
$2(1-(1-\delta)^j)$ in this change, at least $2(1-e^{-1})$
above $1/\delta$. Truncation gives the required error on
average, so one can fix a seed with small error and high success
probability. Product degree counts entries per component and
agrees with multilinear degree on a binary alphabet.
\end{proof}

\begin{proof}[Completion of Theorem~\ref{th:predictB}]
Above $\areg$, apply \eqref{eq:identify} and
Theorem~\ref{th:sharpnoise} with $D_{a,A}=0$ for feasible signings.
Below $\sat$, Theorem~\ref{th:noisematch} with $\xi=4\varepsilon$
gives the matching lower bound since $\|x-y\|^2=4\dd(x,y)$.

For $0<N\delta\le1$ use the same field and repair both signings
within $\zeta\sqrt N$, with $2\zeta+\eta<2\sqrt\varepsilon$.
Taking $s=\sqrt{N\delta}$ in \eqref{eq:smallgap} gives
\begin{equation}\label{eq:smallfail}
             1-P_\varepsilon(f,f;\delta)
                \le C_\varepsilon\sqrt{N\delta}+o(1).
\end{equation}
This tends to zero for $N\delta\to0$. At $\delta=0$ copy the selector.
For Gaussian inputs below $\areg$, Corollary~\ref{cor:jointsolver}
gives the stronger conclusion for every $\delta=o(1)$.
\end{proof}

Thus the Gaussian capacity for predictable solutions is $\areg$.
Below it, for each fixed accuracy one may choose a solver and
then a fixed $\rho<1$ close enough to one to obtain a prediction
probability bounded away from zero. Above it even a list of
$\exp(o(N\delta))$ predictions fails when $N\delta\to\infty$,
by the union bound in \eqref{eq:predictionB}.

\section{A strict prediction gap at the critical scale}
\label{sec:window}

At $\delta=\lambda/N$, Theorem~\ref{th:noisematch} keeps the
success probability positive below storage capacity. For small
fixed $\lambda>0$, the upper bound $2e^{-c\lambda}$ still permits
success tending to one. To rule this out above regular capacity
we find a direction with conditional
variance of order $N$. For Gaussian noise we stop when it
appears. For replacement we locate it at a completed prefix
or detect a large jump at one entry.

\subsection{A direction of large conditional variance}\label{sec:postdir}

Throughout this section $a>\areg$. Fix the independent coins.
Let $\PP$ be the reference law.
For a Gaussian record $\meas$ as in Theorem~\ref{th:hybrid},
possibly empty, write $m_{\meas}$ for the known projection and
$P$ for the projection onto the unmeasured space. Conditional
on $\meas$, $G\sim\mathcal N(m_{\meas},P)$ by successive
orthogonalization as in Section~\ref{sec:scalarcount}. Every
completion on this affine space reproduces the record.

Start a stationary Ornstein--Uhlenbeck process $G_t$ at $G$
on this affine subspace, with conditional correlation $e^{-t}$
over duration $t$. Given $(\meas,G_t)$, reveal the initial point
using a fresh standard matrix Brownian motion $B$,
\begin{equation}\label{eq:reversebridge}
 G=m_{\meas}+e^{-t}(G_t-m_{\meas})
          +\sqrt{1-e^{-2t}}\,P B_1,\qquad
 \mathcal H_s=\sigma(\meas,G_t,B_{[0,s]}).
\end{equation}
In particular, at any stopping time $\tau\le1$ the reference
posterior is Gaussian with covariance
$(1-e^{-2t})(1-\tau)P$, by the strong Markov property.

For independent entries we use the stationary independent
replacement chain of Section~\ref{sec:doubling}, with empty
record. Given $G_t$, reveal $G$ one entry at a time,
using successive independent Brownian endpoints on a partition
of $[0,1]$. For each entry apply the conditional quantile to
$\Phi$ of the standardized endpoint. Include $G_t$ and
the revealed Brownian paths up to time $s$ in $\mathcal H_s$. At each fixed time the reference posterior is a product. Unopened entries retain their initial conditional law
and at most one entry is partially observed.

\begin{lemma}[A lower bound on the largest conditional covariance eigenvalue]\label{lem:postdir}
Suppose $\testR(a)$ fails. For either revelation there are
$\epsilon,c_0,c_1,C_1,\gamma>0$ with the following property.
Let $0\le D\le c_0N$ and let $E$ be an event of probability
at least $e^{-D}$ determined by $G$. Suppose a measurable cube
map $f$ satisfies $D_{a,A}(f(G))\le\epsilon$ on $E$.
Under $\mathbb Q=\PP(\cdot\mid E)$, for some deterministic
$t\in[c_1(D+1)/N,C_1(D+1)/N]$,
\begin{equation}\label{eq:dirhit}
 \mathbb Q\left\{\sup_{0\le s\le1}
 \|\operatorname{Cov}_{\mathbb Q}(f(G)\mid\mathcal H_s)\|_{\op}
       \ge\gamma N\right\}\ge\gamma .
\end{equation}
In the Gaussian case the constants are uniform over the records
allowed in Theorem~\ref{th:hybrid}.
\end{lemma}
\begin{proof}
Small conditional variance in every direction would let us
predict the conditional mean at a forbidden noise level.

Suppose the conclusion fails. Take counterexamples with $L\to\infty$,
$c_1=L$, $C_1=2^LL$, $\gamma=\epsilon=1/L$, and $c_0$ small
enough and $N$ large enough that $2^LL(D+1)/N\to0$.
Write $m_t=\E_{\mathbb Q}[f(G)\mid\meas,G_t]$.
Conditioning on $E$ changes only the initial distribution of
the forward chain. Hence
$\E_{\mathbb Q}[m_t\mid\meas,G_{2t}]=m_{2t}$.
Telescoping squared norms over $t=2^jL(D+1)/N$, $0\le j<L$,
selects a deterministic $t$ with
\[
 \E_{\mathbb Q}\|m_t-m_{2t}\|^2/N\le 1/L,\qquad
 t=o(1),\qquad D+1=o(Nt).
\]

For this $t$ let $X_s=\E_{\mathbb Q}[f(G)\mid\mathcal H_s]$,
with matrix of quadratic covariations $\Gamma_s=\langle X\rangle_s$, and let $K_s$ be the covariance
in \eqref{eq:dirhit}. These conditional moments have continuous
versions on $\mathbb Q$-almost every path by taking ratios of
Brownian martingales as in Section~\ref{sec:pin}.
Since $\tr K_s\le N$, failure of \eqref{eq:dirhit} yields
$\sup_s\|K_s\|_{\op}/N\to0$ in $L^2(\mathbb Q)$.
The conditional isometry gives
$\E_{\mathbb Q}[\Gamma_1-\Gamma_s\mid\mathcal H_s]=K_s$.
For either bilinear form $\langle U,V\rangle=\tr U\tr V$ or
$\tr(UV)$, continuity and conditional isometry give
$\E_{\mathbb Q}\langle\Gamma_1,\Gamma_1\rangle
=2\E_{\mathbb Q}\int\langle d\Gamma_s,K_s\rangle$
by integration over ordered times. For instance, in the sum over disjoint ordered
increments, condition the later ones at the earlier right endpoint. Bounded $X$ gives integrability of $(\tr\Gamma_1)^2$
by the martingale moment inequality.
Consequently
\[
 \E_{\mathbb Q}(\tr\Gamma_1)^2\le 2N^2,\qquad
 \E_{\mathbb Q}\tr(\Gamma_1^2)
 \le 2\E_{\mathbb Q}[(\sup_s\|K_s\|_{\op})\tr\Gamma_1]=o(N^2).
\]
Thus $\|\Gamma_1\|_{\op}=o_{\mathbb Q}(N)$.

By stationarity $A_t=G_t/\sqrt N$ satisfies the norm bound
and Proposition~\ref{prop:unirev} under $\PP$.
Also $\|A-A_t\|_{\op}=o_{\PP}(1)$ with exponentially small
tails at fixed tolerance. Use \eqref{eq:doublefixed} for
replacement. In the Gaussian case $G-G_t$ given $\meas$
has law $\mathcal N(0,2(1-e^{-t})P)$, so sphere nets suffice.
These estimates transfer to $\mathbb Q$ since $D=o(N)$.
By Section~\ref{sec:target}, $D_{a,A_t}(X_1)=o_{\mathbb Q}(1)$.
Lemma~\ref{lem:fixedpath} at the known $A_t$ gives $D_{a,A_t}(m_t)=o_{\mathbb Q}(1)$.

Thus $m_t,m_{2t}$ meet any fixed target and prediction
tolerances with probability $1-o(1)$ under $\mathbb Q$,
hence at least $e^{-D}(1-o(1))$ under $\PP$. Extend both
maps arbitrarily off their conditional supports. For Gaussian
inputs $G_t$ recovers $\meas$, and from a noisy copy $Y$ at
correlation $e^{-t}$ the predictor simulates $G_{2t}$ as
$m_{\meas}+PY$. Theorems~\ref{th:hybrid} and~\ref{th:sharpnoise}
therefore bound the respective probabilities by
$2e^{-cN(1-e^{-t})}$, contradicting $D+1=o(Nt)$.
\end{proof}

\subsection{Separation and Gaussian prediction error}\label{sec:gaussiangap}

\paragraph{Two separated sets.}
Let $K_s^{\mathbb Q}=\operatorname{Cov}_{\mathbb Q}(f(G)\mid\mathcal H_s)$
and $v=\gamma/2$ as in Lemma~\ref{lem:postdir}, with
$\mathbb Q=\PP(\cdot\mid E)$. When $\|K_s^{\mathbb Q}\|_{\op}\ge vN$, project $f(G)/\sqrt N$ onto a measurable unit eigenvector $w$ for the largest eigenvalue.
Then $S=w^\top f(G)/\sqrt N\in[-1,1]$ has conditional variance at
least $v$ under $\mathbb Q$. Write $m$ for its conditional mean.
Since $(S-m)^2\le2|S-m|$, each of $(S-m)_\pm$ has mean at least
$v/4$ and exceeds $v/8$ with probability at least $v/16$.
Thus for the reference posterior
\begin{equation}\label{eq:twosides}
 U_\pm=E\cap\{\pm(S-m)\ge v/8\},\qquad
 \PP(U_\pm\mid\mathcal H_s)\ge (v/16)\PP(E\mid\mathcal H_s).
\end{equation}
This also holds at stopping times with positive posterior mass.

\paragraph{Gaussian event bounds.}
For jointly Gaussian vectors with standard marginals and
cross-covariance $R$, $\|R\|_{\op}\le r<1$, let $p,q$ be the
probabilities of events on the respective vectors. The joint
probability $J$ satisfies \cite{Borell,MOS}
\begin{equation}\label{eq:reversehc}
 (pq)^{1/(1-r)}\le J\le(pq)^{1/(1+r)} .
\end{equation}
Indeed realize the vectors as Brownian endpoints with the
same cross-covariance. Add a positive constant to each event
probability conditional on its own past and raise both to
$1/(1\mp r)$. If the powers have relative diffusion vectors
$u,v$, their product has relative drift
$\pm r(\|u\|^2+\|v\|^2)/2+u^\top Rv$ by It\^o's formula.
The two signs give a submartingale and a supermartingale.
Pass to the endpoint and remove the constant by bounded convergence.

\paragraph{A common stopping rule.}
For both channels in \eqref{eq:strictgap} fix the coins and take
$E=\{Af(G)\ge0\}$. Assume $\PP(E)\ge1/2$, as otherwise the bound
holds with $c\le1/2$. Lemma~\ref{lem:postdir} with $D=\log2$
gives $t\asymp1/N$. Stop at the first time $\tau$ when
$\|K_\tau^{\mathbb Q}\|_{\op}\ge vN$ or the posterior mass of $E$
vanishes. The latter event is null under $\mathbb Q$.
If neither occurs, set $\tau=1$. Let $\mathcal J$ denote a hit of the covariance
threshold. The lemma gives $\PP(E\cap \mathcal J)\ge\gamma/2$.

\begin{proof}[Proof of \eqref{eq:strictgap} for Gaussian noise]
Write $\mathcal H=\mathcal H_\tau$ and take $K$ with $t\le K/N$.
The histories in $\mathcal J$ with $\PP(E\mid\mathcal H)\ge\gamma/4$
have probability at least $\gamma/4$.
On these histories \eqref{eq:twosides} gives each $U_\pm$
posterior mass at least $\gamma v/64$.
Generate $G_\rho$ using fresh independent Gaussian noise.
By \eqref{eq:reversebridge} the reference conditional covariance
of $G$ is $\sigma^2P$, with $0<\sigma^2\le 2K/N$ on these
histories. Indeed $K_1^{\mathbb Q}=0$ since $G$ is then
known, so a hit with positive posterior mass occurs before one.
After centering and scaling on the range of $P$, the two
matrices have correlation
\[
 r=\frac{\rho\sigma}{\sqrt{\rho^2\sigma^2+1-\rho^2}},
 \qquad \frac1{1-r}
 \le 2+\frac{2\rho^2\sigma^2}{1-\rho^2}
 \le 2+\frac{4K}{N\delta}.
\]
Fix the independent noise in the known subspace. One side of
$m$ for the prediction $w^\top g/\sqrt N$ has probability at
least $1/2$. Pair it with the opposite $U_\pm$ in
\eqref{eq:reversehc}. The resulting normalized Euclidean error
is at least $v/8$, forcing failure whenever
$\varepsilon\le(v/32)^2$ because $\|f-g\|^2=4\dd(f,g)$.
Averaging over histories, noise and coins bounds the failure
probability below by
\[
       \frac{\gamma}{4}
       \left(\frac{\gamma v}{128}\right)^{2+4K/(N\delta)} .
\]
This proves \eqref{eq:strictgap} for Gaussian noise.
\end{proof}

\subsection{Independent replacement without exact queries}
\label{sec:replacementgap}

\begin{proof}[Proof of \eqref{eq:strictgap} for independent replacement]
Write $X=G$, $Y=G^{[\delta]}$, $F=f(X)/\sqrt N$ and
$H=g(Y)/\sqrt N$. We bound $b=\PP(B)$ from below for
$B=\{\|F-H\|>2\sqrt\varepsilon\}$. Given $R=G_t$, reversibility
makes the $n=MN$ entries of $X$ independent with laws
\[
 \pi_i=(1-u)\delta_{R_i}+u\mu_i,\qquad u=1-e^{-t}\asymp 1/N,
\]
where $\mu_i$ is the original entry law. Use fresh randomness for $Y$ given $X$. It suffices to treat
$0<\delta\le u/2$. Larger rates follow by further independent
replacement, since the lower bound at $u/2$ is a positive constant.
Set $\theta=\delta/u$.

\paragraph{From continuous revelation to completed entries.}
Under $\PP$ let $\mathcal F_i=\sigma(R,X_1,\ldots,X_i)$,
$m_i=\E[F\mid\mathcal F_i]$ and
$K_i=\operatorname{Cov}(F\mid\mathcal F_i)$. Define
\[
 W=\max_{0\le i\le n}\|K_i\|_{\op},\qquad
 V=\max_{1\le i\le n}\|m_i-m_{i-1}\|^2 .
\]
At the common stopping time $\tau$, the covariance of $F$
under $\mathbb Q$ has norm at least $\gamma/2$ on $\mathcal J$.
By total covariance, the reference covariance dominates the covariance under
$\mathbb Q$ times $\PP(E\mid\mathcal H_\tau)$. Thus
\[
 \E\|\operatorname{Cov}_{\PP}(F\mid\mathcal H_\tau)\|_{\op}
       \ge(\gamma/2)\PP(E\cap \mathcal J)\ge\gamma^2/4 .
\]
During the revelation of entry $i$, given $\mathcal F_i$ the
remaining entries are independent of the path so far. Condition
also on $X_i$ and measure deviations from $m_{i-1}$ to get
\[
 \|\operatorname{Cov}_{\PP}(F\mid\mathcal H_s)\|_{\op}
 \le \E[\|K_i\|_{\op}+\|m_i-m_{i-1}\|^2\mid\mathcal H_s]
 \le \E[W+V\mid\mathcal H_s].
\]
By continuity the last bound holds simultaneously in $s$.
Stopping gives $\E(W+V)\ge\gamma^2/4$. Since $W\le1$ and $V\le4$,
for some fixed $\eta>0$ either $\PP(W\ge\eta)\ge\eta$ or
$\PP(V\ge\eta^2)\ge\eta$. Take $4\sqrt{\varepsilon_0}<\eta/4$.

\paragraph{A prefix with large variance.}
In the first case stop at the first prefix with
$\|K_i\|_{\op}\ge\eta$. Under the conditional product law
of the suffix, the projection argument
of \eqref{eq:twosides} applied to $F$ under $\PP$ gives two sets
of mass at least $\eta/16$ whose outputs are separated by
$\eta/4$.

We need two suffixes that share one observation, so that the
predictor must make the same choice for both. Draw the first
suffix from its conditional product law. Obtain the second by
independently redrawing each entry from $\pi_i$ with probability
$\theta$. To construct their common observation $Y$, use the
common value on each retained coordinate. On a redrawn coordinate realize
the two independent $\pi_i$ draws with independent Bernoulli$(u)$
marks, using $R_i$ for an unmarked draw and a fresh $\mu_i$ value
for a marked one. If neither is marked, output $R_i$. If just
one is marked, output its value. If both are marked, output an
independent $\mu_i$ draw. From either side, the observation
equals its own value when the other draw is unmarked and has
law $\mu_i$ otherwise. The overall rate is $\theta u=\delta$.
Use common noise on the prefix.

By product reverse hypercontractivity \cite[Lemma~7.4]{MOS}
the probability that the two suffixes lie on opposite specified
sides is at least
\[
 (\eta/16)^{(2-\sqrt{1-\theta})/(1-\sqrt{1-\theta})}
       \ge (\eta/16)^{4/\theta}.
\]
The finite-space inequality extends to real entries by approximating
both sets in measure on increasing finite coordinate partitions.
Projection onto each partition preserves the replacement coupling.
The common prediction must fail on at least one side. Both
input--observation pairs have the required conditional law, so
$2b\ge\eta(\eta/16)^{4/\theta}$.

\paragraph{A large jump at one entry.}
In the second case, given $\mathcal F_{i-1}$ write $m_i(x)$ for
the mean after revealing $X_i=x$. Let
\[
 A_i=\{x:\|m_i(x)-m_{i-1}\|\ge\eta\},\quad
 p_i=\pi_i(A_i),\quad D_i=\one_{\{X_j\notin A_j\ \forall j<i\}} .
\]
Since $\|m_i(R_i)-m_{i-1}\|\le2u$, for large $N$ we have
$R_i\notin A_i$ and $p_i=u\mu_i(A_i)$.
For $x\in A_i$ compare two inputs with identical remaining entries.
One has $X_i=x$ and retains it. The other has $X_i=R_i$ and
redraws to $x$. Use identical observations elsewhere. The expected
distance of the two outputs is at least
$\|m_i(x)-m_i(R_i)\|\ge\eta/2$. It is at most $4\sqrt\varepsilon$
if neither copy lies in $B$ and always at most two. Thus the two
conditional probabilities of $B$ sum to at least $\eta/8$.

These comparisons use kernels integrated over $x$, including
when $\mu_i$ is nonatomic. Integrate against $D_i u\mu_i(dx)$
on $A_i$, average over prefixes
and sum in $i$. The first jumps are disjoint, so
$\E\sum_i D_i p_i=\PP(V\ge\eta^2)\ge\eta$. The two experiments have respective
weights $u(1-\delta)\mu_i(dx)$ and at least
$(1-u)\delta\mu_i(dx)$ in the original law. Counting all possible
indices in the second experiment gives
\[
 \frac{\eta^2}{8}\le\frac b{1-\delta}
   +\frac{\E[\one_B L]}{(1-u)\theta},\qquad
 L=\sum_i D_i\one_{\{X_i=R_i,\,Y_i\in A_i\}} .
\]
The second experiment may count the same failure at several
indices. To control this multiplicity put $S=\sum_iD_ip_i$. The conditional expectation
of $\sum_{j\ge i}D_jp_j$ given $\mathcal F_{i-1}$ is the probability
of the first jump occurring in $[i,n]$, hence at most one. Thus
\[
 \E S^2\le 2\sum_i\E\Big[D_ip_i\sum_{j\ge i}D_jp_j\Big]
      \le 2\E S\le2 .
\]
Given $(R,X)$, $L$ is a sum of independent indicators with mean
at most $\theta S$. Hence $\E L^2\le\theta+2\theta^2$.
Cauchy--Schwarz gives $\eta^2/8\le2b+2\sqrt{b(1/\theta+2)}$,
so $b\ge c_\eta\theta$. In both cases $b\ge c\exp(-C/(N\delta))$
since $1/\theta=u/\delta=O(1/(N\delta))$. Averaging over
the coins completes the proof.
\end{proof}

\begin{proof}[Completion of Corollary~\ref{cor:window}]
In the interval $\areg<a<\sat$ the predictor may ignore the
exact record. At $\delta=\lambda/N$, Theorem~\ref{th:noisematch}
therefore gives a lower bound $c_\varepsilon e^{-C_\varepsilon\lambda}$
on the liminf of the optimal success probability.
The two channel estimates just proved bound the limsup
by $1-c e^{-C/\lambda}$. This proves \eqref{eq:critical} with
a common error tolerance for all $\lambda>0$.
For $0<\lambda\le1$, combine the same upper bound on success with
\eqref{eq:smallfail} to obtain \eqref{eq:smallwindow}.
\end{proof}

\section{Consequences and open questions}\label{sec:discussion}

\paragraph{Low-degree computation after exact queries.}
After $o(N^2)$ Gaussian measurements, two models have capacity
$\areg$. The first allows outputs approximable to arbitrary fixed
mean-square accuracy per coordinate by degree-$o(N)$ polynomials
in the residual with record-dependent coefficients. The second
rounds such polynomials as in Corollary~\ref{cor:roundlow}, with
$\E\|P\|^2=O(N)$. Corollaries~\ref{cor:sharplow} and~\ref{cor:roundlow}
give the upper bounds. Below $\areg$, use the signing from
Theorem~\ref{th:countB} as a constant polynomial given the record.
Rounding preserves it almost surely. Full-input polynomial-time
capacity remains open. How does unrestricted search compare with
inverting a generator that also produces a witness~\cite{SamplingPrep}?

\paragraph{Exact observations.}
One exact linear query can encode a finite-alphabet matrix. For a Gaussian
matrix, what fraction of $MN$ scalar queries is optimal when
$\areg<\alpha<\sat$? At $\alpha=\areg$, a constant number of products suffices
for any fixed root mean squared deficit \cite[Lemma~10]{Reg}.
How many queries suffice to satisfy all rows at this load?

\paragraph{Can the noisy copy guide the exact queries?}
Reversing the order in Theorem~\ref{th:bothB} lets the measured
subspace depend on the noise. The reversibility argument in
Section~\ref{sec:hybridprod} then needs a new justification.
Can this improve prediction?

\paragraph{Does the critical window have a limiting curve?}
Fix $\areg<\alpha<\sat$ and small $\varepsilon>0$. For Gaussian
noise with $0\le\beta\le\beta_0$ and independent replacement
with $\beta=0$, Corollary~\ref{cor:window} places every
subsequential limit of $P^*_{\varepsilon,N}(\lambda/N;\beta)$
strictly between zero and one for each $\lambda>0$.
Is the limit unique? How does it depend on the input law or
the Gaussian measurement budget $\beta$? Even the order of
failure as $\lambda\downarrow0$ is open in \eqref{eq:smallwindow}.

\clearpage
\appendix
\addtocontents{toc}{\protect\addvspace{1em}}
\section{An operator bound for adaptive Gaussian increments}
\label{sec:mgmatrix}

The error in Section~\ref{sec:msim} has a covariance that
depends on the answers. To bound its operator norm we control
row and column variances separately. For a covariance $S$ on
$m\times n$ matrices with the Frobenius inner product,
$m+n\le C_0N$, its partial traces are
$S_{\rm r}=\E GG^\top$ and $S_{\rm c}=\E G^\top G$ for
a centered Gaussian matrix $G$ of covariance $S$.

\begin{lemma}[Small partial traces]\label{lem:mgmatrix}
Consider a sequence of matrix increments $D_i$, conditionally
centered Gaussian given the past, with predictable covariances
$S_i$. The number of increments is bounded by a fixed polynomial
in $N$. Suppose almost surely
\begin{equation}\label{eq:mgconditions}
 S=\sum_i S_i\preceq C_0 I,\qquad
 S_{\rm r}\preceq b N I,\qquad S_{\rm c}\preceq b N I .
\end{equation}
For any fixed $0<b<1$ and sufficiently large $N$,
\begin{equation}\label{eq:mgmatrix}
   \Pr\left\{\left\|\sum_i D_i\right\|_{\op}>
                   C b^{1/8}\sqrt N\right\}
          \le \exp(-c\sqrt b\,N) .
\end{equation}
Here $C,c>0$ depend only on $C_0$. In particular, if the
partial traces have norms $o(N)$ uniformly, then each fixed
positive tolerance at scale $\sqrt N$ has exponentially small
failure probability.
\end{lemma}

\begin{proof}
Let $\mathcal F_i$ be the filtration of the increments and any
auxiliary randomness available through step $i$. Write $\E_i,\Pr_i$
for expectation and probability conditional on $\mathcal F_i$.
Increase $C_0$ to at least one and set $z=\sqrt b$.
To ensure $\|S_i\|_{\op}\le z$, split each increment into
$\lceil C_0/z\rceil$ conditionally independent Gaussian pieces
of equal covariance. A Gaussian bridge given their sum realizes
the split. Update the original process only at the sum, preserving
all subsequent conditional laws.

\paragraph{A short list of directions for any realized covariance.}
For a positive operator $B\preceq S$, consider the set
\[
       \mathcal T_B=\{B^{1/2}(uv^\top):\|u\|\le1,\ \|v\|\le1\}.
\]
All statements in this paragraph are deterministic in $B$.
The Gaussian width of this set is $\E\|G_B\|_{\op}$ for a
centered Gaussian matrix of covariance $B$. It is at most
\begin{equation}\label{eq:mgwidth}
        2\sqrt{bN}+C (bN)^{1/4}(\log(2+C_0N))^{3/4}
                         \le C\sqrt{bN}.
\end{equation}
Indeed use \cite[Corollary 2.2 and Lemma 2.5]{BBvH}, padding
with zeros to a square matrix. The squared variance parameter
there is at most $bN$ and the norm of the entry covariance is
bounded by $C_0$.

There is a $\sqrt z/8$-net in $\mathcal T_B$ with at most
$\exp(C bN/z)=\exp(C zN)$ points. A separated
set of size $L\ge2$ at that distance would have Gaussian width
at least $c\sqrt{z\log L}$ by comparison with $L$ independent
normals of variance $z/128$, using the Sudakov--Fernique
inequality. Use \eqref{eq:mgwidth} and take a maximal separated
set. A measurable version is obtained by greedily scanning a
fixed countable dense collection of pairs in the balls with a
slightly smaller separation.

For each net point $B^{1/2}T'$ form $F=B T'$ and retain its left
and right singular subspaces at singular values at least $z/4$,
with projections $P,P'$. These have dimension at most
$16C_0^2/z^2$. Whenever $T=uv^\top$ for vectors in the unit
balls and
\[
             z\le\langle T,BT\rangle_F\le 2z ,
\]
take a nearest net point. Then $\langle T,F\rangle_F\ge 3z/4$
and $\|F\|_F\le\sqrt{C_0}(\sqrt{2z}+\sqrt z/8)$. Dropping the
small singular values loses at most $z/4$, hence
\begin{equation}\label{eq:mgremove}
       \|Pu\|^2+\|P'v\|^2
            \ge 2\|Pu\|\,\|P'v\|\ge c\sqrt z .
\end{equation}

\paragraph{Action of future increments on the list.}
For a deterministic time $t$ and an $\mathcal F_t$-measurable
unit vector $w$ put $D_{>t}=\sum_{i>t}D_i$ and $Y=D_{>t}w$.
The total predictable covariance $V$ of the increments of $Y$
has $\tr V\le b N$ and $V\preceq C_0 I$, by \eqref{eq:mgconditions}.
For any deterministic vector $h$ the conditional exponential
martingale satisfies
\[
       \E_t\exp\{h^\top Y-h^\top Vh/2\}=1.
\]
Integrate in an independent standard Gaussian $h$ to obtain
\[
    \E_t\left[\frac{\exp(Y^\top(I+V)^{-1}Y/2)}
                         {\sqrt{\det(I+V)}}\right]=1 .
\]
Consequently $\Pr_t\{\|Y\|>L\sqrt{zN}\}\le
\exp(bN/2-L^2 zN/(2+2C_0))$. The same holds for the transpose.

For each time interval ending at $t$ use the list above for
its realized covariance sum $B$. This list is known at time
$t$. By conditional union bounds over its subspaces, $1/2$-nets
within them and the polynomially many intervals, with failure
probability at most $e^{-c zN}$,
\begin{equation}\label{eq:mgaction}
   \|P D_{>t}\|_{\op}+\|D_{>t}P'\|_{\op}
                                     \le C\sqrt{zN}
\end{equation}
simultaneously for all the lists, taking $L$ sufficiently large.
For fixed $b$ the number of net points per subspace is bounded
independently of $N$.

\paragraph{Bounding the number of variance threshold crossings.}
Start from fixed unit vectors $u_0,v_0$. Keep the current pair
$u,v$ fixed until the first time the accumulated scalar
variance $\langle uv^\top,B(uv^\top)\rangle_F$ reaches $z$.
It is then at most $2z$. Take the projections given by
\eqref{eq:mgremove} and replace the pair by
$(u-Pu,v-P'v)$. Restart with an empty covariance sum.
At most $C/\sqrt z$ replacements are possible because the
sum of the two squared norms starts at two and drops by at
least $c\sqrt z$ each time. All pairs used in the scalar sum
$\sum_i u_{i-}^\top D_i v_{i-}$ are predictable. Its total
conditional variance is at most $C\sqrt z$. Apply the scalar
exponential bound and a union bound over fixed $1/4$-nets
of both spheres. With failure probability at most $e^{-cN}$
the sum is bounded in absolute value by $C z^{1/4}\sqrt N$
for all those initial pairs.

Finally the difference from $u_0^\top(\sum_i D_i)v_0$
telescopes over the replacements. A replacement at $t$ contributes at most $C\sqrt{zN}(\|Pu\|+\|P'v\|)$ by \eqref{eq:mgaction},
by applying the difference of the two bilinear forms to
$D_{>t}$. The sum of the squared removed norms is at most two.
Cauchy--Schwarz gives a total error at most
$C\sqrt{zN}\,z^{-1/4}=C z^{1/4}\sqrt N$. Extending the sphere
nets proves \eqref{eq:mgmatrix}.
\end{proof}

\paragraph{Small independent errors in any basis.}
Let $(U_i)$ be a Frobenius orthonormal system and $Y_i$ independent
centered variables with uniformly bounded subgaussian norms.
For every $\eta>0$, if $\max_i\E Y_i^2$ is sufficiently small,
\begin{equation}\label{eq:roterror}
 \Pr\left\{\left\|\sum_iY_iU_i\right\|_{\op}>\eta\sqrt N\right\}
 \le e^{-c_\eta N}.
\end{equation}
It suffices to treat symmetric variables. On the displayed event
choose unit vectors $u,v$ such that
$|u^\top(\sum_iY_iU_i)v|>\eta\sqrt N$. An independent copy
has variance at most $\max_i\E Y_i^2$ in this direction by Bessel's
inequality, so subtracting it retains half the threshold with
conditional probability at least $1/2$.

For small fixed $t,p>0$ couple the magnitudes independently so
$|Y_i|\le t+C I_i(1+|g_i|)$ with independent Bernoulli$(p)$
indicators and standard normals, and attach independent signs.
Indeed above $t$ use the smaller of $\E Y_i^2/t^2$ and the
subgaussian tail. Above $t+C$ their geometric mean is dominated
by $p\Pr\{C(1+|g_i|)>u-t\}$ at threshold $u$, for $C$ large
depending only on the subgaussian bound and then variance small.

Condition on the indicators. Except with probability $e^{-c_pN}$,
both partial traces of the selected projection are bounded by
$C_0' pN I$ by matrix Chernoff \cite{Tropp}. Indeed the summands
$U_iU_i^\top,U_i^\top U_i$ are at most identity and their full sums
are bounded by $nI,mI$ by completing the basis.
By \eqref{eq:mgwidth} the selected Gaussian series has expected
operator norm $O(\sqrt{pN})$ and the full series $O(\sqrt N)$
by sphere nets. Both are 1-Lipschitz in their Gaussian coefficients.

Conditional on indicators satisfying the partial trace bounds, the log moment
generating function of the norm at $\lambda>0$ is thus at most
$C\lambda(t+\sqrt p)\sqrt N+C\lambda^2$. To see this, average over
signs first. The exponential of the norm averaged this way is even
and convex in each magnitude, hence increases under the domination
above. Split the dominating series into the full sign series
scaled by $t$, a selected sign series and a selected Gaussian
series. For each sign series Jensen allows replacement by
$\sqrt{\pi/2}$ times the Gaussian series, by averaging absolute
normals. H\"older's inequality combines the three possibly
dependent sums, and Gaussian concentration gives the bound.
Choose $t,p$ small and then $\lambda=c\eta\sqrt N$.

\section{Continuing a conditional mean at a fixed matrix}\label{sec:bulk}
In Section~\ref{sec:noisepath}, the matrix at one noise level
is known while the estimate of the signing continues to evolve.
We need to pass from a terminal estimate that admits a continuation
to the earlier conditional mean. This requires a spectral bound
uniform over covariances chosen after seeing the matrix. We give
its Gaussian proof first, since the fixed-weight estimate also
enters the proof for independent entries.

For a conditional covariance $W\succeq0$, $\tr W=N$, put
\[
 a_j=\sqrt{W_{jj}},\qquad
 b_i=\sqrt{(AWA^\top)_{ii}},\qquad H_W=N^{-1}\sum_j a_j.
\]
Call a sequence of such covariances diffuse if
$\|W\|_{\rm op}/N\to0$. In Lemma~\ref{lem:necessary}, $A=G/\sqrt N$ with independent
standard Gaussian entries in $G$, and $W$ may depend on $A$.
\begin{lemma}[A variance inequality for Gaussian matrices]\label{lem:necessary}
For any deterministic sequence $\epsilon_N\downarrow0$, with
probability tending to one, uniformly for
$\|W\|_{\rm op}\le N\epsilon_N$,
\begin{equation}\label{eq:reverse}
 \frac1N\sum_i(1-b_i)_+^2 \le H_W^2+o(1).
\end{equation}
\end{lemma}
\begin{proof}
For diagonal entries $p_j\in[\delta,L]$ and $d_i\in[0,L]$ let
$\bar p=N^{-1}\sum p_j$ and
$B=\bar p\,\diag(1/p_j)+A^\top\diag(d_i)A$.
For deterministic $p,d$ we claim
$\lambda_{\min}(B)\ge N^{-1}\sum_i d_i/(1+d_i)-o_{\mathbb P}(1)$
uniformly in the choice of arrays. For unit $v$, write the row
quadratic as the maximum of $2y^\top A v-\sum y_i^2/d_i$,
requiring $y_i=0$ when $d_i=0$. Restrict $y$ to a large ball,
which gives a lower bound. The Gaussian min--max comparison
\cite[Theorem~II.1(i)]{CGMT} replaces the bilinear term by
$2g^\top y/\sqrt N+2\|y\|h^\top v/\sqrt N$ for independent
standard Gaussian vectors $g,h$.
The second term is bounded below by
$-\|y\|^2-(h^\top v)^2/N$. By Cauchy--Schwarz,
\[
  (h^\top v)^2/N\le
   \left(N^{-1}\sum p_j h_j^2\right)\sum v_j^2/p_j
   =\bar p\sum v_j^2/p_j+o_{\mathbb P}(1)
\]
uniformly in unit $v$. Maximize over $y$ by taking
$y_i=g_i d_i/(\sqrt N(1+d_i))$, in the ball with high probability,
and apply the law of large numbers. This proves the assertion.

For data-dependent weights take $k\to\infty$ with
$k\epsilon_N\to0$ and $k\le\sqrt N$. The average of the lowest
$k$ eigenvalues is the minimum of $\tr(PB)/k$ over rank-$k$
projections. On $\|A\|_{\op}\le C$, each such trace average
is $2CL/\sqrt{kN}$-Lipschitz in the raw matrix by Cauchy--Schwarz.
Extend their minimum to the whole space. Its median inherits
the deterministic bound, so Gaussian concentration at fixed
accuracy has exponent of order $kN$. This absorbs a fixed fine
net of size $\exp(O(N))$ for the weights. Return to the common
norm event and use uniform continuity in the weights.
Only the bottom $k$ directions can now violate the lower bound,
and their share of $\tr W$ is at most $k\epsilon_N$.
Taking the trace against $W/N$ gives
\[
 \frac1N\sum_i\left(\frac{d_i}{1+d_i}-d_i b_i^2\right)
 \le \bar p\,\frac1N\sum_j a_j^2/p_j+o_{\mathbb P}(1).
\]
For $p_j=\max(\delta,\min(a_j,L))$ the two factors are at most
$H_W+\delta$ and $H_W+1/L$, respectively, using $\sum a_j^2=N$.
The supremum of $d/(1+d)-db^2$ over $d\ge0$ is $(1-b)_+^2$,
and capping $d$ at $L$ loses at most $1/(1+L)$. Let $\delta$
decrease and $L$ increase. This proves \eqref{eq:reverse}.
\end{proof}

\subsection{An exponential probability bound for independent entries}
\label{sec:unireverse}
\begin{proposition}\label{prop:unirev}
For independent centered unit-variance raw entries with a common
subgaussian bound, each fixed error $\eta>0$ in
\eqref{eq:reverse} has failure probability at most $e^{-c_\eta N}$
uniformly over all $W$ with $\|W\|_{\op}\le\epsilon_\eta N$,
for some $\epsilon_\eta>0$. The asymptotic bound persists under
an $o_{\mathbb P}(1)$ perturbation in normalized operator norm.
\end{proposition}
\begin{proof}
Keep the cutoffs of Lemma~\ref{lem:necessary} with errors
small compared to $\eta$. On bounded norm sets the quadratic
matrices are uniformly Lipschitz in $A$ in operator norm.
This proves the perturbation assertion once the bound is known
and lets us truncate entries at large fixed $K$, center and
rescale. Indeed the errors have uniformly small variances,
so \eqref{eq:roterror} controls the change except with
probability $e^{-c_KN}$.

With $C=\bar p\,\diag(1/p_j)$ and $D=\diag(d_i)$, transfer
the fixed-weight bound for $C+A^\top DA$ by spectrum universality
\cite[Theorem~2.8]{BvH}. Indeed apply it to the self-adjoint dilation of
$\binom{C^{1/2}}{D^{1/2}A}$. The independent centered entry summands have
$\sigma=O(1)$, $\sigma_*=O(N^{-1/2})$ and
$\bar R=O(\sqrt{(\log N)/N})$ by the entry variances, the
variance of unit bilinear forms and the expected maximum
summand norm, respectively. Hence $R=N^{-1/5}$ is admissible,
the summands meet the cutoff with high probability and
$t=4\log N$ gives $o(1)$ Hausdorff error. Since $C\succeq
(\delta/L)I$, the positive spectrum stays separated from the
forced zeros. Squaring its lowest point gives the required
eigenvalue, uniformly for deterministic weights.

For adaptive weights we need concentration of the same
bottom-$k$ average $F$ as in Lemma~\ref{lem:necessary}.
Fix large $k$ and put $f=-\min(F,L_0)$ with $L_0>M/N+1$.
At $F\le L_0$ take a minimizing projection $P$. Changing raw
entry $ij$ by $b$, $|b|\le6K$, increases $F$ by at most
\[
     \frac{2b\,d_i(AP)_{ij}}{k\sqrt N}
               +\frac{b^2d_iP_{jj}}{kN}.
\]
Thus for $f_{ij}$ the infimum of $f$ over that one input,
\[
 \sum_{ij}(f-f_{ij})^2\le C_1 K^4/(Nk).
\]
Here $\|DAP\|_F^2\le LkF$, $\sum P_{jj}^2\le k$ and
$M=O(N)$. At configurations with $F>L_0$ all the differences
are zero.

Write $\operatorname{Ent}(Z)=\E[Z\log Z]-(\E Z)\log(\E Z)$.
For $\lambda>0$, entropy tensorization gives
\[
 \operatorname{Ent}(e^{\lambda f})\le
 \frac{\lambda^2}2\E\left[e^{\lambda f}\sum_{ij}(f-f_{ij})^2\right].
\]
Indeed bound the one-coordinate entropy of $Z=e^{\lambda f}$
by $\E_{ij}[Z\log(Z/z)-Z+z]$ at $z=e^{\lambda f_{ij}}$
and use $x-1+e^{-x}\le x^2/2$ for $x\ge0$.
Integrating the derivative of $\lambda^{-1}\log\E e^{\lambda f}$
gives $\Pr(f-\E f>u)\le e^{-u^2Nk/(2C_1K^4)}$.
The deterministic edge bound and $F\ge0$ give the required
lower bound on $\E\min(F,L_0)$ up to $o(1)$. For fixed
accuracy choose $k$ large enough to absorb the diagonal mesh
of size $\exp(O_\eta(N))$. The exceptional eigenspaces carry
at most $k\epsilon_\eta$ of the normalized trace. Taking
$\epsilon_\eta$ sufficiently small completes the proof as
in Lemma~\ref{lem:necessary}.
\end{proof}

\subsection{From a fixed matrix to a scalar continuation}\label{sec:necessary}
\begin{lemma}[Continuation at a fixed design]\label{lem:fixedpath}
Let $A$ be known at the start of a continuous martingale $X$
in $[-1,1]^N$. Assume $\|A\|_{\op}=O_{\mathbb P}(1)$, the
uniform bound \eqref{eq:reverse} for diffuse covariances, and
$\|\langle X\rangle_{\rm end}\|_{\op}=o_{\mathbb P}(N)$,
where $\langle X\rangle_{ij}=\langle X_i,X_j\rangle$ is
the predictable quadratic covariation of coordinates $i,j$. Then
\[
 D_{a,A}(X_{\rm end})\to0\quad\Longrightarrow\quad
 D_{a,A}(X_{\rm start})\to0
 \qquad\text{in probability}.
\]
\end{lemma}
\begin{proof}
We use the common limit argument in Section~\ref{sec:revpath}.
For the fixed design set $Y=AX$ and use the clock
$t=\|X_{\rm start}\|^2/N+\tr\langle X\rangle/N$.
The block inequality needed there is immediate. On any fixed
interior interval of length $T$ the column bracket increment
$W$ has trace $NT$ and is diffuse. Apply \eqref{eq:reverse}
to $W/T$ and multiply by $T$ to get
\[
 N^{-1}\sum_i(\sqrt T-\sqrt{(AWA^\top)_{ii}})_+^2
       \le\left(N^{-1}\sum_j\sqrt{W_{jj}}\right)^2+o(1).
\]
This supplies the fixed-design block estimate used in
Section~\ref{sec:revpath}. It bounds the shortfall of the row
standard deviations in terms of the column standard deviations.
Suppose the implication fails along a subsequence. Let $Q_0,Q_1$
be the limiting initial and final values of $\|X\|^2/N$ along
the selected realizations. The column and row laws on $[Q_0,Q_1]$
and their variance measures $K_t,L_t$ satisfy
\begin{align}
 \partial_t\mu_t&=\tfrac12 K_t'',\qquad
 \partial_t\nu_t=\tfrac12 L_t'',\label{eq:twofp}\\
 a\int(\sqrt{d\nu_t}-\sqrt{dL_t})_+^2&\le h(t)^2
                                      \quad\text{a.e.} \label{eq:rowD}
\end{align}
The endpoint lies in $\mathcal S_a$ by closure. If $Q_0=Q_1$
the state laws coincide, contradicting failure. Otherwise attach its continuation
to time one as in Section~\ref{sec:join}.

Put $r=1-Q_0$, $u=(t-Q_0)/r$ and divide row positions by
$\sqrt r$. This gives \eqref{eq:fp} and leaves the row equation
and cost invariant. Apply the scalar diffusion construction of
Section~\ref{sec:projection} with $p=1,q=u$ and zero drift.
Its volatility $v$ obeys $a\E(1-v)_+^2\le h^2$.
The Brownian coupling there projects $v$ to the predictable
projection of $\min(v,1)$ given the original initial row and
the new Brownian path. Jensen preserves the budget. Replacing the smoothed initial row by the original one changes
the terminal value by a quantity tending to zero in $L^1$. Take a weak $L^2$ limit and test the budget on intervals.
Lower semicontinuity of the terminal mean negative part now
gives \eqref{eq:capacity} after rescaling. The initial law is therefore in $\mathcal S_a$,
a contradiction.
\end{proof}

\section{Prediction from a partially revealed matrix}
\label{sec:predict}

We prove the preliminary bound behind Section~\ref{sec:sharpnoise}
by following the conditional mean of a possibly discontinuous
selector. Appendix~\ref{sec:resampling} treats independent replacement.

\begin{theorem}[Prediction under Gaussian noise or independent replacement]\label{th:resampling}
Let the entries of $\Xi$ be independent, centered, of variance
one, uniformly subgaussian, and $A=\Xi/\sqrt N$ with $M/N\to a$.
Write $\Xi^{[\delta]}$ for the matrix obtained by replacing each
entry independently with probability $\delta$ by an independent
sample of its own distribution. If $\testR(a)$ fails, there are
$\epsilon,c>0$ and a finite $K$ such that, for all sufficiently
large dimensions, all $0<\delta\le1$ and all measurable
cube-valued maps $f,g$,
\begin{equation}\label{eq:resampling}
 \Pr\left\{D_{a,A}(f(\Xi))\le\epsilon,\quad
     \frac{\|f(\Xi)-g(\Xi^{[\delta]})\|^2}{N}\le\epsilon\right\}
       \le 2\exp\{-cN\delta^K\}.
\end{equation}
The maps can share independent randomness. The same estimate
holds for Gaussian inputs with correlation $1-\delta$ in place
of resampling. In particular the bound for predicting a signing
with small clipped deficit and small Hamming error is universal
up to changing constants.
\end{theorem}

After conditioning on success, we reveal enough output bits
to make the quadratic variation small in every direction
(Section~\ref{sec:pin}). The row fields acquire both drift and
noise. Sections~\ref{sec:joint}--\ref{sec:projection} bound their
joint cost and recover \eqref{eq:terminal}.

\subsection{Revealing a small number of output bits}
\label{sec:pin}

If \eqref{eq:resampling} fails for Gaussian noise, take
$\epsilon=1/k$, $c=e^{-k}$ and $K=k$ in successive failures.
Fix seeds so the joint event $\mathcal E$ has probability
$e^{-D_N}$ with $D_N+\log 2<e^{-k}N(1-\rho)^k$. Thus
\begin{equation}\label{eq:pinrates}
  L_N=\log\frac{N}{D_N+1}\longrightarrow\infty,\qquad
  1+\log\frac1{1-\rho}=o(L_N).
\end{equation}
We may raise $\rho$ to $\sqrt3/2$ if necessary. Add noise
inside the predictor and fix its seed by averaging. This
preserves the probability lower bound and \eqref{eq:pinrates}.

Let $B_s$ be a standard matrix Brownian motion under
$\mathbb P$, $0\le s\le1$, with $MN$ independent entries. Put
$p=\rho^2$, $s_0=2p-1$, $x=f(B_1)$ and $y=g(B_p/\sqrt p)$.
Then the event $\mathcal E$ has precisely the law required.
Write $\mathbb Q=\mathbb P(\cdot\mid\mathcal E)$.

For each threshold comparison draw a label $I_j=(i_j,r_j)$ independently of
everything else, with $i_j$ uniform on the columns and $r_j$
uniform on $[-1,1]$, independently. Write $U_j=\operatorname{sign}
(x_{i_j}-r_j)$ and $V_j=\operatorname{sign}(y_{i_j}-r_j)$.
The filtration $\mathcal F_s^l$ includes the path through $s$,
the first $l$ labels and their $U$ bits. We use conditional
moments under $\mathbb Q$.
Write
\[
   X_s^l=\E_{\mathbb Q}[x\mid\mathcal F_s^l],\quad
   K_s^l=\operatorname{Cov}_{\mathbb Q}(x\mid\mathcal F_s^l),
          \qquad k_s^l=\|K_s^l\|_{\rm op}/N .
\]

\paragraph{A conditional entropy estimate.}
Condition now on the path through $s_0$ before revealing any bits and on
any $l$ labels. Under the reference law the two remaining
normalized increments to $1$ and to $p$ have correlation
$\sqrt{(p-s_0)/(1-s_0)}=1/\sqrt2$. Thus by the upper bound in \eqref{eq:reversehc}, for $U=(U_j)_{j\le l}$
and $V=(V_j)_{j\le l}$ the reference probability of any pair of atoms is at most the
product of its reference marginal probabilities raised to
$\theta=(1+1/\sqrt2)^{-1}>1/2$. By the relative entropy
inequality on this finite partition, the conditional relative
entropy of the future under $\mathbb Q$ against the reference
law is at least
\[
  \theta(H_{\mathbb Q}(U)+H_{\mathbb Q}(V))-H_{\mathbb Q}(U,V)
   =(2\theta-1)H_{\mathbb Q}(U)
    -\theta H_{\mathbb Q}(U\mid V)
    -(1-\theta)H_{\mathbb Q}(V\mid U).
\]
These entropies are conditional on the specified history and
labels. Cross entropy against either reference marginal dominates entropy.
Each of the two conditional entropies on the right is bounded
by the entropy of the mismatch indicators.
Write $H_{\rm bin}(u)=-u\log u-(1-u)\log(1-u)$ with $0\log0=0$.
The mean fraction of mismatches is $\E_{\mathbb Q}\|x-y\|_1/(2N)\le
\sqrt\epsilon/2=:\omega$. The entropy chain rule for the path
law and concavity of binary entropy give
\[
 (2\theta-1)H_{\mathbb Q}(U\mid B_{\le s_0},I_1,\ldots,I_l)
       \le D_N+lH_{\rm bin}(\omega).
\]
By exchangeability and conditioning, the next bit's conditional
entropy is at most $H_{\mathbb Q}(U\mid B_{\le s_0},I_1,\ldots,I_l)/l$. For two independent posterior copies $X,X'$ of
a fresh coordinate the probability of different threshold bits,
averaged over its label threshold, is $\E|X-X'|/2$. Twice this
quantity dominates $\Var X=\E(X-X')^2/2$.
For a binary law $(p_i)$ the disagreement probability
$1-\sum_i p_i^2$ is bounded by its entropy. Hence
\begin{equation}\label{eq:pinend}
  N^{-1}\E_{\mathbb Q}\tr K_{s_0}^l
        \le C(D_N/l+H_{\rm bin}(\omega)).
\end{equation}

\paragraph{Summable conditional covariances.}
For every fixed $s$,
\begin{equation}\label{eq:pinsum}
 \sum_{l\ge0}\E_{\mathbb Q}(k_s^l)^2\le1 .
\end{equation}

Indeed, condition on $\mathcal F_s^l$ and on the new index $j$.
Even hiding the fresh threshold, its bit has conditional mean
$x_j$ given $x$, hence covariance vector $K_s^l e_j$ with $x$
and variance at most one. Linear regression gives an expected
gain at least $\|K_s^l e_j\|^2$ in the squared posterior mean
norm. Disclosing the threshold only increases that gain.
After dividing by $N$ and averaging over $j$, the increase
is at least $\tr((K_s^l)^2)/N^2\ge(k_s^l)^2$. Telescope.

\paragraph{Diffusion matrix before $s_0$.}
In the filtration enlarged by the labels and bits at time
zero, the following dynamics hold under $\mathbb Q$.
\begin{equation}\label{eq:pinmart}
   dB_s=dW_s+U_s^l\,ds,\qquad dX_s^l=V_s^l\,dW_s,\qquad
   \E_{\mathbb Q}\int_0^1\|U_s^l\|_F^2ds
                                  \le2(D_N+l\log 2).
\end{equation}
Here $W$ is matrix Brownian motion, vectorized in products.
Fix the labels and let $\mathcal A$ be the intersection of $\mathcal E$
with a bit atom of positive joint probability. The density
$Z_s=\PP(\mathcal A\mid B_{\le s})/\PP(\mathcal A)$ satisfies
$dZ_s=Z_sU_s^l\cdot dB_s$ until it hits zero, a null event
under the conditioned law. Girsanov gives $W$.
Applying It\^o to $Z_s\log Z_s$, stopping above zero and using
Fatou bounds the conditional drift energy by $-2\log\PP(\mathcal A)$.
Averaging costs twice $D_N$ plus twice the conditional entropy
of the bits, giving \eqref{eq:pinmart}. The quotient rule for
$\E[x\one_{\mathcal A}\mid B_{\le s}]/\PP(\mathcal A\mid B_{\le s})$ gives the
equation for $X^l$. Numerator and denominator are heat extensions
on $[0,p)$ and $[p,1)$ with continuous martingale versions
across $p$ and at time one.

For $s\le s_0$ the likelihood of the future, after conditioning
on $B_p$, has no further dependence on the present. Differentiating
the Gaussian transition density in the conditional ratio gives
\begin{equation}\label{eq:pingrad}
  V_s^l=\frac1{\sqrt{p-s}}\operatorname{Cov}_{\mathbb Q}
     \left(x,\frac{B_p-B_s}{\sqrt{p-s}}\ \bigg|\ \mathcal F_s^l\right).
\end{equation}
We use the increment to the \emph{prediction} time $p$ in this
identity. Let $d_s^l$ be the negative logarithm of the reference
conditional probability of the joint event and the specified
revealed bits given the past, for the observed labels and values.
The conditional law of the normalized increment relative to a
standard Gaussian has entropy at most $d_s^l$. Moreover
\[
 \mathbb Q\{d_s^l>D_N+l\log2+u\}\le e^{-u}\quad(u\ge0).
\]
Indeed sum the conditional probabilities below the indicated
cutoff over at most $2^l$ atoms before dividing by
$\mathbb P(\mathcal E)$. The labels may first be fixed.

For an increment covariance $\Sigma$ with that entropy bound,
$\sum_j(\lambda_j-1-\log\lambda_j)\le2d_s^l$ for its eigenvalues,
by the maximum entropy property of Gaussian densities with
given covariance. In particular the sum of eigenvalues above
4 is $O(d_s^l)$. Cauchy--Schwarz for cross covariances gives
a factorization $(K_s^l)^{1/2} C \Sigma^{1/2}$ with
$\|C\|_{\rm op}\le1$, valid also on the respective supports.
Separate the eigenspaces at 4 in \eqref{eq:pingrad}. This yields
\begin{equation}\label{eq:pinV}
   \frac{\|V_s^l\|_F^2}{N}\le
         \frac{C_0(1+k_s^l d_s^l)}{p-s}.
\end{equation}

\paragraph{Choosing the number of revealed bits.}
Let $\Gamma_t^l=\int_0^t V_s^l(V_s^l)^\top ds$.
By the martingale isometry,
$\E_{\mathbb Q}[\Gamma_1^l-\Gamma_s^l\mid\mathcal F_s^l]=K_s^l$.
Integrating over pairs of times, for any $t\le s_0$,
\[
 \frac{\E_{\mathbb Q}\tr((\Gamma_t^l)^2)}{N^2}
 \le 2\int_0^t
     \E_{\mathbb Q}\left[k_s^l\,\|V_s^l\|_F^2/N\right]ds
 \le C\int_0^t\frac{\E_{\mathbb Q} k_s^l+
                     l\,\E_{\mathbb Q}(k_s^l)^2+e^{-l}}{p-s}\,ds
\]
for $l\ge D_N+1$. In the second bound truncate $d_s^l$ at
$D_N+l\log2+l$, use its tail estimate and $k_s^l\le1$.
Average with weights proportional to $1/l$ for integers
\[
         N e^{-2L_N/3}\le l\le N e^{-L_N/3}.
\]
The normalization is asymptotic to $L_N/3$. The weighted
numerator before normalization is bounded by a constant at
each $s$, by \eqref{eq:pinsum} and Cauchy--Schwarz using
$\sum l^{-2}<\infty$. The time integral of $1/(p-s)$ to
$s_0$ is $\log(p/(1-p))=o(L_N)$. Hence some deterministic
$l=l_N$ gives $\|\Gamma_{s_0}^l\|_{\rm op}/N\to0$ in probability.
In the chosen range $l=o(N)$ and $(D_N+1)/l\to0$.
Equation~\eqref{eq:pinend} bounds the expected remaining
normalized trace by $o(1)$. We have proved
\begin{equation}\label{eq:pindiffuse}
       \|\Gamma_1^l\|_{\rm op}=o_{\mathbb Q}(N),
       \qquad
       \int_0^1\|U_s^l\|_F^2ds=o_{\mathbb Q}(N).
\end{equation}
In particular the design process $B_s/\sqrt N$ is uniformly
within $o_{\mathbb Q}(1)$ in operator norm of $W_s/\sqrt N$
by Cauchy--Schwarz.

\subsection{A spectral bound uniform over the observations}
\label{sec:joint}

The variance bound in Appendix~\ref{sec:bulk} concerns a fixed
matrix. When we reveal the matrix itself, the product of the
matrix and the conditional mean also acquires a drift. We use
the following estimate from \cite[Lemma~22, Eq.~(G.1)]{Reg}.

For $x\in\R^N$ define $\mathsf M_x(H)=Hx/\sqrt N$ on
$\R^{M\times N}$. Thus $\mathsf M_x=E_x^*/\sqrt N$ for the
map $E_x$ of Section~\ref{sec:scalarcount}. For an $N$ by $MN$ matrix $V$ set
\[
    b(V)_i=N^{-1/2}\sum_j V_{j,(ij)} .
\]
Cauchy--Schwarz gives $\|b(V)\|^2\le\|V\|_F^2$. In the product
rule for a row field, $\mathsf M_x$ acts on the matrix noise
and $b(V)$ is the drift from quadratic covariation. We integrate
over time because the variance rate can be large on short intervals.

\paragraph{Joint bound for a Gaussian block.}
There are sets of Gaussian matrices $A=G/\sqrt N$ of probability
tending to one on which the following implication holds for every
sequence of choices, including choices depending on $A$. Let $I$ be an interval of length
$P\le1$, $\|x\|^2/N=\tau=O(1)$ and let $V_s$ be square
integrable matrices as above. Set
\[
 W=\int_I V_s V_s^\top ds,\quad T=\tr W/N=O(1),\quad
 R_i=\int_I\|(A V_s+\mathsf M_x)_{i,:}\|^2ds,\qquad
 b_I=\int_I b(V_s)\,ds .
\]
If $\|W\|_{\rm op}=o(N)$, then
\begin{equation}\label{eq:joint}
 \frac{\|b_I\|^2}{NP}
    +\frac1N\sum_i\left(\sqrt{T+\tau P}-\sqrt{R_i}\right)_+^2
       \le \left(\frac1N\sum_j\sqrt{W_{jj}}\right)^2+o(1).
\end{equation}
A term with $P=0$ is zero. The bound also holds for
$A_s=W_s^0/\sqrt{sN}$ simultaneously over Brownian times
$s$ in any fixed compact subset of $(0,1]$, with $W^0$ a
standard matrix Brownian motion.

We use two features of \eqref{eq:joint}. The two costs are
added before comparison with the column variance. Also, the block,
the vector and the integrands can all depend on the realized
matrix. In particular a random block boundary need not be
independent of earlier answers.

If the filtration contains additional independent Brownian
coordinates, extend $\mathsf M_x$ by zero columns and let $b$
use only matrix coordinates. To check the same estimate,
write $\langle J_l,V\rangle_F=l^\top b(V)$.
Appending zero columns to $J_l$ as well preserves
\[
 \mathsf M_x\mathsf M_x^\top=\tau I,\qquad
 J_lJ_l^\top=\|l\|^2I/N,\qquad J_l\mathsf M_x^\top=x l^\top/N .
\]
These are the only identities on the driving space used in the
completion of the square in \cite[Appendix~G]{Reg}. The estimates
for the design are unchanged, and $W$ includes all columns of $V$.
Appendix~\ref{sec:respath} treats the different case where noise
coefficients vary with the entry.

\subsection{A matrix drift and a fractional endpoint}
\label{sec:revpath}

The endpoint argument of \cite[Lemma~8 and Appendix~H]{Reg}
starts from an unconditioned Gaussian matrix and ends near a
feasible signing. Conditioning on successful prediction introduces
a drift in the matrix. Moreover, doubling the noise time requires
a conclusion for conditional means that may still have fractional
coordinates. We give the extension using the target of
Section~\ref{sec:target}.

\begin{lemma}[Conditional means with a continuation]\label{lem:partialpath}

Let $M/N\to a>0$. Let $W$ be standard $M\times N$ matrix Brownian
motion and $X$ a continuous cube-valued martingale adapted to
the same filtration. For
predictable matrix processes $U_s\in\R^{M\times N}$ and
$V_s\in\R^{N\times MN}$ with square-integrable paths, suppose
\[
 A_s=\frac{1}{\sqrt N}\left(W_s+\int_0^s U_v\,dv\right),
 \qquad dX_s=V_s\,dW_s,\quad 0\le s\le1 .
\]

Write $\Gamma_s=\int_0^s V_v V_v^\top dv$. Then
\begin{equation}\label{eq:revhyp}
 \|\Gamma_1\|_{\rm op}/N\to0,\quad
 N^{-1}\int_0^1\|U_s\|_F^2ds\to0,\quad
 D_{a,A_1}(X_1)\to0
 \quad\Longrightarrow\quad \testR(a) .
\end{equation}
Convergence in probability suffices. It is enough that, along
a subsequence, all three quantities are bounded by a common
deterministic tolerance tending to zero on events of probability
bounded below by a positive constant.
\end{lemma}

\begin{proof}
Put $Y_s=A_s X_s$. By the product formula
\begin{equation}\label{eq:revito}
 dY_s=R_s\,dW_s+(b(V_s)+e_s)\,ds,\qquad
 R_s=A_s V_s+\mathsf M_{X_s},\qquad e_s=U_s X_s/\sqrt N.
\end{equation}
The mean integrated squared error
$N^{-1}\int\|e_s\|^2ds$ vanishes on the selected events.

\paragraph{One limit argument for fixed and evolving designs.}
In the evolving case set $t_0=\|X_0\|^2/N$,
$t=t_0+\tr\Gamma_s/N$, $p=s$, $u=t+p$, $q=pt$.
For Lemma~\ref{lem:fixedpath} take the same trace clock $t$
with $\Gamma=\langle X\rangle$, but $p=1$, $u=t+1$, $q=t$,
$Y=AX$ and zero drift. In both cases $p,t$ are nondecreasing
1-Lipschitz functions of $u$ on the active interval.
Use the stopping-time inverse, stop at trace $2N$ and extend
constantly outside that interval. At fixed design the martingale is constant on intervals of zero
quadratic variation.

We work on the events in \eqref{eq:revhyp}, or on events of
probability bounded below on which the fixed-design conclusion fails. We derive all martingale bounds under the original
law before restricting to these events. We may impose a fixed
large design norm bound with arbitrarily small loss of probability.

\emph{Compactness.} Both martingale parts have bracket trace at
most $CN\Delta$ on a clock block of length $\Delta$, by
\eqref{eq:revito} or $dY=A\,dX$, stopping also at the norm cutoff.
Both terminal brackets have operator norm $o(N)$. Indeed at fixed
design the second is $A\Gamma A^\top$. Otherwise freeze $A_s$
at the left endpoints of a fixed partition of Brownian time. The frozen
contribution to the row covariance norm is at most
$C\,(\#\text{blocks})\|\Gamma_1\|_{\op}$, the error covariance
is bounded by the squared design modulus times $2N$, and
$\mathsf M_X \mathsf M_X^\top\preceq I$. Refine using the Brownian modulus from
\cite[Appendix~G]{Reg} and the bound
$\sup_s\|A_s-W_s/\sqrt N\|_{\op}
 \le(N^{-1}\int_0^1\|U_s\|_F^2ds)^{1/2}$ on the selected events.

For $Z=X,Y$ with martingale part $M^Z$, the martingale maximal
inequality on a block $I$ starting at $s_0$ gives
$\E\sup_{s\in I}(\|M_s^Z-M_{s_0}^Z\|/\sqrt N)^4=O(\Delta^2)$.
The drift displacement in these units is $O(\sqrt\Delta)$
by Cauchy--Schwarz and $\int(\|b\|^2+\|e\|^2)\,ds=O(N)$.
Thus a union bound gives a vanishing modulus. We also need
the sum over blocks of block length times the coordinate
average of squared oscillations to vanish. For the martingale
part its expectation is $O(\Delta)$ by scalar Doob and the
trace bound, and the drift satisfies the same bound pathwise.

For a smooth test $\varphi$ with bounded first two derivatives
let $n=N$ or $M$, $H=\langle M^Z\rangle$ and
$w_i=\varphi'(Z_i)$. Freeze $w$ at each block start.
For $m$ blocks and $\omega_Z$ the maximum within-block
oscillation of $Z/\sqrt n$ in Euclidean norm,
\[
 \left\langle\frac1n\int w^\top dM^Z\right\rangle_{\rm end}
 \le C_\varphi\left(\frac{m\|H_{\rm end}\|_{\op}}n
                   +\omega_Z^2\,\frac{\tr H_{\rm end}}n\right).
\]
Indeed the frozen vector has squared norm $O(n)$ and the
difference has squared norm $O(n\omega_Z^2)$. Use the operator
norm on each frozen term and the trace on the differences.
First let $N\to\infty$ at fixed mesh, then refine. Stopping
when the bracket reaches a small constant makes the martingale
term uniformly negligible on paths with small bracket. In particular
the column test $x^2$ gives $\|X\|^2/N=t+o(1)$ uniformly,
excluding the trace cutoff.

\emph{Limit measures.} Choose realizations satisfying these
estimates on a diagonal of countably many smooth tests and
meshes, as in \cite[Appendix~H.1]{Reg}. Here the selected event may
have probability only $p_*>0$. On a dyadic mesh of width $\Delta$,
the fourth moment bound gives probability $O(\Delta^{1/2})$ for
a maximum normalized martingale oscillation exceeding $\Delta^{1/8}$.
Markov gives the same probability for a length-weighted average
of squared coordinate oscillations exceeding $\Delta^{1/2}$.
Start the meshes fine enough that the sum of both failure bounds
is less than $p_*/2$, leaving room for the norm cutoff and
the finitely many high-probability estimates at each stage. Extract uniform clock limits and
weakly continuous empirical limits $\mu_u,\nu_u$ by the moduli
and second moment bounds. Let $Q$ be the limiting terminal value of $\|X\|^2/N$.
The final pair at $(p,t)=(1,Q)$
belongs to $\mathcal S_a$ by closure. In the evolving case
the initial row law is $\delta_0$.

For $X$ weight the atom at coordinate $X_j$ by $d\Gamma_{jj}/N$.
For $Y$ use the analogous weights $d\langle Y_i\rangle/M$.
Express these measures in time $u$, writing $p'=dp/du$ and $t'=dt/du$. The trace bounds give subsequential limits
$t' K_u(dx)\,du$ and $L_u(dy)\,du$, with $K_u$ a probability measure and $L_u$ a finite measure of
uniformly bounded mass. Compactify the row line and keep
only the finite part for compactly supported tests.
The row drift measure, formed with $b_i\,ds/M$, has limit
$g_u\,d\nu_u\,du$ with
\begin{equation}\label{eq:driftnorm}
                    a\int g_u^2\,d\nu_u\le p't'\quad\text{a.e.}
\end{equation}
Indeed if $\mathfrak b$ is a limit of the signed drift measures,
then for continuous bounded $\ell$ and nonnegative time weights $\psi$,
\[
 2a\int\psi\ell\,d\mathfrak b
 -a\int\psi\ell^2\,d\nu_u\,dp
 \le\int\psi\,dt .
\]
This is $2\ell b-\ell^2\le b^2$ before passage to the limit,
using $\|b(V)\|^2\le\|V\|_F^2$. The $L^2$ dual with $\psi=1$
gives $\mathfrak b=\bar g\,d\nu_u\,dp$. Set $g=p'\bar g$
and localize in time to obtain \eqref{eq:driftnorm}, including
$g=0$ when $p'=0$.
The error $e$ vanishes in normalized integrated square.
It\^o's formula yields
\begin{equation}\label{eq:revfp}
 \partial_u\mu_u=\tfrac12 t' K_u'',\qquad
 \partial_u\nu_u=-(g_u\nu_u)'+\tfrac12 L_u'' .
\end{equation}
Spatial derivatives are distributional. The column law is constant
on plateaus of $t$ and Lipschitz on smooth tests in this clock.
Push $K_u\,dt$ to $t$ and use its affinity $h(t)$.

\paragraph{The common block limit.}
For $p>0$ we claim, almost everywhere,
\begin{equation}\label{eq:revjoint}
 a\left\{\int\frac{g_u^2}{p'}\,d\nu_u+
       \frac1p\int(\sqrt{q'\,d\nu_u}-\sqrt{dL_u})_+^2\right\}
       \le t'h(t)^2 .
\end{equation}
Use $0/0=0$ and a common dominating measure. Where $p=0$
the row is constant with $g=L=0$ a.e., by \eqref{eq:driftnorm},
the vanishing design norm near zero and
$\|R_s\|_F^2\le2\|A_s\|_{\op}^2\|V_s\|_F^2+2M$.

\paragraph{Rescaling a block of the matrix Brownian motion.}
On an interior block $I=[u_0,u_1]$ write $p_i=p(u_i)$,
$P=p_1-p_0$, $T=\Delta t$, $W=\Delta\Gamma$ and
$b_I=\int_{p_0}^{p_1}b(V_s)\,ds$. Work first with $p_0\ge\kappa>0$.
Let $R_i$ denote the increment of the bracket of row $i$.
In the evolving case freeze the Brownian design and column
vector at $p_0$, and write
\[
 A_*=\frac{W^{\rm Br}_{p_0}}{\sqrt{Np_0}},\qquad
 x_*=\frac{X_{p_0}}{\sqrt{p_0}},\qquad
 \widehat R_i=p_0\int_{p_0}^{p_1}
       \|(A_*V_s+\mathsf M_{x_*})_{i,:}\|^2ds .
\]
Here $W^{\rm Br}$ drives \eqref{eq:revito}. The time-uniform
part of \eqref{eq:joint} allows a random $p_0$.
Since $0\preceq W\preceq\Gamma_1$, the lemma yields
\[
 \frac{\|b_I\|^2}{NP}+
 \frac1{Np_0}\sum_i
      (\sqrt{p_0T+t(u_0)P}-\sqrt{\widehat R_i})_+^2
 \le\left(\frac1N\sum_j\sqrt{W_{jj}}\right)^2+o(1).
\]
Only the volatility term is rescaled. We used
$\|X_{p_0}\|^2/N=t(u_0)+o(1)$. In Section~\ref{sec:hybridprod}
replace $X$ by $X-z^0$ inside $\mathsf M$ and $t(u_0)$ by
$t(u_0)-E$. In either case the variance under the square
root is $\Delta q-PT$ up to $o(1)$, with $\sum_I PT$
at most the mesh size.

For the actual diffusion $R_s$ of \eqref{eq:revito} put
$\widehat R_s^{\,\rm mat}=\sqrt{p_0}(A_*V_s+\mathsf M_{x_*})$.
The reverse triangle inequality in space-time gives
\[
 \frac1N\sum_i(\sqrt{R_i}-\sqrt{\widehat R_i})^2
 \le\frac1N\int_{p_0}^{p_1}\|R_s-\widehat R_s^{\,\rm mat}\|_F^2ds
 \le C(T\omega_A^2+P\omega_X^2)+o(1),
\]
where $\omega_A,\omega_X$ are the oscillations on $I$ of
$A$ in operator norm and $X/\sqrt N$ in Euclidean norm.
The integrated matrix drift contributes $o(1)$ at fixed mesh.
The sum of the actual and frozen traces divided by $N$ is bounded
over the whole partition. Cauchy--Schwarz therefore gives
$\sum_{I,i}|R_i-\widehat R_i|/N=o(1)$ in successive limits.
At fixed design, the block bound follows directly from
\eqref{eq:reverse} applied to $W/T$ as in Appendix~\ref{sec:necessary}.
Set $P=b_I=0$, $p_0=1$ and $\Delta q=T$.

\paragraph{Testing the two rates on the same block.}
In both cases take bounded continuous row tests $l,d$ of compact
support, $d\ge0$, and a positive continuous column test $z$.
Let $l_I=(l_i)_i$ use the left row values. Take the minimum $d_i$
along each row path and the maximum $z_j$ along each column path
on $I$. Dualizing the squares on the left and using
Cauchy--Schwarz on the right gives, up to errors whose absolute values sum to $o(1)$,
\[
 \frac{2l_I^\top b_I-P\|l_I\|^2}{N}
 +\frac1{Np_0}\sum_i\left(\frac{d_i}{1+d_i}\Delta q-d_i R_i\right)
 \le\left(\frac1N\sum_j z_j\right)
       \left(\frac1N\sum_j W_{jj}/z_j\right).
\]
The choices of minimum and maximum matter because individual
bracket measures can concentrate. In fact
\[
 -d_i R_i\ge-\int_I d(Y_i)\,d\langle Y_i\rangle,\qquad
 W_{jj}/z_j\le\int_I z(X_j)^{-1}\,d\Gamma_{jj}.
\]
Thus both replacements by current values weaken the bound.
For the other terms it suffices to control average oscillations.
For example the total error in the linear drift term is at most
\[
 2\left(\frac1N\sum_I\int_I\|l_I-l(Y)\|^2\,dp\right)^{1/2}
  \left(\frac1N\int\|b\|^2dp\right)^{1/2}=o(1).
\]
The averages multiplying $\Delta q$ and $\sum_j W_{jj}/z_j$
use the same oscillation estimate since $\Delta q\le P+T$
and $\sum_j W_{jj}=NT$. One may first take Lipschitz tests
and then approximate continuous tests uniformly.

Pass to the limit at fixed mesh, then refine with nonnegative
continuous time weights. Bounded time densities permit block
limits, and the weighted block averages converge by differentiation.
For almost every $u$ this gives
\[
 a\left\{\int(2lg_u-p'l^2)d\nu_u+
 \frac1p\left(q'\int\frac d{1+d}\,d\nu_u-\int d\,dL_u\right)\right\}
 \le t'\mu_u(z)K_u(1/z).
\]
Optimize over countable dense test families. The $l$ term is
the square dual, the $d$ term uses
$\sup_{d\ge0}(rd/(1+d)-sd)=(\sqrt r-\sqrt s)_+^2$,
and the $z$ infimum is the squared affinity. To see the last
identity, use densities $m,k$ of $\mu_u,K_u$ relative to
$\mu_u+K_u$. Cauchy--Schwarz gives
$\mu_u(z)K_u(1/z)\ge(\int\sqrt{mk}\,d(\mu_u+K_u))^2$.
Take $z=\sqrt{(k+\eta)/(m+\eta)}$ and let $\eta\downarrow0$
for equality in the limit. For the row test use densities
of $q'\nu_u,L_u$ with respect to their sum. Where the latter
density vanishes and the former is positive, let $d$ tend
to infinity. Truncation followed by continuous approximation
in the sum of the finite measures justifies the extrema,
including singular parts. Exhaust $p>0$ by $\kappa\downarrow0$.
This proves \eqref{eq:revjoint}, hence also
\eqref{eq:twofp}--\eqref{eq:rowD} at fixed design.

\paragraph{Completing the path.}\label{sec:join}
If $Q<1$, append the continuation of Section~\ref{sec:target}
with $p=1$, $q=t$ and $t$ increasing from $Q$ to one. The
time change $t=Q+(1-Q)v$ in \eqref{eq:fp} and \eqref{eq:capacity}
gives \eqref{eq:revfp} with zero drift. The row rate has density
$\E[\sigma_v^2\mid Y_v]$ with respect to the current row law.
Conditional Jensen gives \eqref{eq:revjoint}. At $Q=1$ there
is nothing to append. The system now ends at $u=2$ with columns
on the signs and rows supported on $[0,\infty)$.

\subsection{Projecting the terminal margin}\label{sec:projection}
We need a correction measurable with respect to the scalar
Brownian path alone. We construct it allowing both a nonzero
initial row and previously measured directions, as required in
Section~\ref{sec:hybrid}. Write $T$ for the initial column time,
$E\in[0,T]$ for the initial Brownian time and $Y_*$ for the
square-integrable initial row. Allow a finite label in the
forward equation, with no change of label during the evolution.
Suppose that $p,q,t$ are nondecreasing absolutely continuous
clocks on $[T,2]$ starting at $(0,E,T)$, ending at $(1,1,1)$
and satisfying $q\le t$. Here the case without a transcript uses
$T=t_0$, $E=0$, $Y_*=0$. The same construction of a scalar
diffusion below applies to a fixed design, with zero drift
and $p=1$, $q=t$ on $[0,1]$.

\paragraph{A scalar row process.}
We use the smoothing argument of \cite[Appendix~H.4]{Reg}
conditional on each label of positive mass. Reduce the row
line modulo $2D$ and convolve $\nu,g\nu,L$ with the same
smooth strictly positive probability density on the circle,
concentrated near zero. Denote the three densities by $n,j,k$.
The drift and variance measures are smoothed before division
by the state density. The periodic diffusion on the line with
\[
      b=j/n,\qquad v=\sqrt{k/n},\qquad
      dY=b(u,Y)\,du+v(u,Y)\,dB_u
\]
starts from the smoothed initial law in $[-D,D)$. Its law
modulo $2D$ has density $n$. Indeed the forward equation is
preserved by convolution. For a fixed kernel the coefficients
have bounded spatial derivatives through order three, including
for $v$ since $k$ is bounded below by a positive multiple of the
mass of $L$ and its derivatives are bounded by multiples of that
mass. Set $v=0$ if this mass is zero. The time-averaged backward
tests of \cite[Appendix~H.4]{Reg} therefore give uniqueness also
for the conditional equations, whose rate masses are bounded
at each fixed finite resolution.

For Section~\ref{sec:hybcarry} the drift estimate must hold
simultaneously for every shift $\widetilde U$ constant on each
label. To see this, take $\lambda=\nu+L$, write $m=d\nu/d\lambda$,
$r=dL/d\lambda$, and denote the smoothing of $f\,d\lambda$ by
$K^*f$. Then $(n,j,k)=(K^*m,K^*(gm),K^*r)$ and
\[
 \frac{(j+p'\widetilde U n)^2}{n}
 \le K^*((g+p'\widetilde U)^2m),\qquad
 (\sqrt{q'n}-\sqrt k)_+^2
 \le K^*\!\left[(\sqrt{q'm}-\sqrt r)_+^2\right].
\]
These are Cauchy--Schwarz and the triangle inequality in the
kernel weights. Integrate and average with the original label
probabilities. First take $\widetilde U=0$.
It follows that at almost every time with $p>0$
\begin{equation}\label{eq:revcontrol}
 a\left\{\frac{\E b(u,Y)^2}{p'}+
           \frac{\E(\sqrt{q'}-v(u,Y))_+^2}{p}\right\}
        \le t'h(t)^2 .
\end{equation}
At $p=0$ both coefficients vanish almost everywhere.

For the fixed design use $b=0$ and \eqref{eq:rowD} instead.
The integrated expected squares of $b,v$ are bounded by the
drift estimate and total rate mass. Let $D\to\infty$ with
smoothing noise of vanishing second moment. Couple the initial
state by adding this noise to $Y_*$ and wrapping. It converges
to $Y_*$ in $L^2$ by square integrability. The terminal
representative has vanishing mean negative part for the same
reason, since the target is nonnegative. If $\bar Y_2$ denotes the representative, then
$|Y_2-\bar Y_2|\le2|Y_2|\one_{\{|Y_2|\ge D\}}$.
The lift has a uniformly bounded second moment by the isometry
and the drift estimate, so $\E|Y_2-\bar Y_2|=O(1/D)$.

\paragraph{A contraction.}
We extend \cite[Lemma~23]{Reg} to an initial observation at
Brownian time $E$ and keep the two inputs to the contraction.
This lets us charge several possible shifts of the initial row
against the same controls in Section~\ref{sec:hybcarry}.
For the rest of the argument use the evolving clocks, in
particular $p(T)=0$ and $p(2)=1$. The fixed-design application
in Lemma~\ref{lem:fixedpath} uses only the noise projection below.
Let $\mathcal H_E$ contain the initial marks, label and $Y_*$,
but exclude the independent smoothing noise.
Using fresh independent Brownian motions $B,B'$ with $B$ driving
the lift, set
\[
 dZ_{q(u)}=\sqrt{q'}(\theta\,dB_u+\sqrt{1-\theta^2}\,dB'_u),
 \qquad \theta=\min(1,\sqrt{q'}/v)
\]
with $\theta=1$ at $v=0$. This rotation keeps as much of the
row noise as the reference variance permits. Its bracket
from $T$ to $u$ is $q(u)-E$. For $u\le w$, the conditional
characteristic function of $Z_{q(w)}-Z_{q(u)}$ given the full
past at $u$ is $\exp[-\xi^2(q(w)-q(u))/2]$ at frequency $\xi$,
by the exponential martingale formula. Thus $Z-Z_E$ is Brownian
in this clock, constant on plateaus, with future increments
independent of the enlarged past. Put $\mathcal H_w=
\mathcal H_E\vee\sigma(Z_z-Z_E:E\le z\le w)$.
For predictable pairs in this filtration at time $q(u)$ set
\begin{equation}\label{eq:hybL}
 \mathcal L(F,C)=\int_T^2\sqrt{p'}F_u\,du+
                \int_T^2\sqrt{p/q'}\, C_u\,dZ_{q(u)} .
\end{equation}
Take zero at zero denominators. The map has norm at most one
from the direct sum of the two $L^2(du\,d\PP)$ spaces to
$L^2(d\PP)$. Indeed, test against $\xi\in L^2(\mathcal H_1)$,
write $M_w=\E[\xi\mid\mathcal H_w]$, $dM_w=z_w\,dZ_w$,
$H(w)=\E M_w^2$. The representation holds conditionally on
the independent initial information, with
$M_w=M_E+\int_E^w z_r\,dZ_r$. Conditional expectation in
the first integral and the isometry in the second give
\[
 \E[\xi\mathcal L(F,C)]
   =\int_T^2\E\big[\sqrt{p'}M_{q(u)}F_u+
             \sqrt{p q'}z_{q(u)}C_u\big]\,du .
\]
The two coefficients together form the adjoint applied to
$\xi$. Since $H(w)=H(E)+\int_E^w\E z_r^2\,dr$,
their squared norm is
\[
 \int_T^2 \{p'H(q)+p q'H'(q)\}\,du
   =[pH(q)]_T^2=\E\xi^2 .
\]
The substitution weights $H'=\E z^2$ by $q'$, which vanishes on
flat intervals. Also
$\mathcal L(\sqrt{p'}U,0)=U$ for every initial $U\in L^2$.

\paragraph{The projected margin.}
Project the lift onto $\mathcal H_1$. Up to the vanishing
initial error its endpoint is
\begin{equation}\label{eq:endprojection}
              Y_*+Z_1-Z_E+\mathcal L(F,C),
\end{equation}
where $F,C$ are the predictable projections of
$b/\sqrt{p'}$ and $-(\sqrt{q'}-v)_+/\sqrt p$.
Here and below the projections use $\mathcal H_{q(u)}$ at time
$u$. Write $b_u=b(u,Y_u)$ and $v_u=v(u,Y_u)$. To verify the
identity, let $\mathcal G_u$ be the full filtration of the lift,
including both Brownian motions and the smoothing noise.
Independence of future $Z$ increments gives
$\E[\xi\mid\mathcal G_u]=M_{q(u)}$. Thus the drift pairing
is $\int_T^2\E[M_{q(u)}b_u]\,du$, exactly the first adjoint
term. For the noise use
$d\langle B,Z_q\rangle_u=\sqrt{q'}\theta\,du$ to get
\[
\begin{aligned}
 \E\left[\xi\left(\int_T^2 v_u\,dB_u-(Z_1-Z_E)\right)\right]
  &=\int_T^2\E\big[z_{q(u)}(\sqrt{q'}v_u\theta-q')\big]\,du\\
  &=-\int_T^2\E\big[z_{q(u)}\sqrt{q'}(\sqrt{q'}-v_u)_+\big]\,du\\
  &=\int_T^2\E\big[z_{q(u)}\sqrt{p q'}\,C_u\big]\,du .
\end{aligned}
\]
On $q'=0$ these terms vanish, and on $p=0$ we have $q'=0$
almost everywhere for our clocks. Where $p'=0$, the drift
vanishes by \eqref{eq:driftnorm} and smoothing. This proves
\eqref{eq:endprojection} in duality against every $\xi$,
up to the projected initial error. Jensen and \eqref{eq:revcontrol}
give, for almost every $u$,
\begin{equation}\label{eq:projectioncost}
            a\E(F_u^2+C_u^2)\le t' h(t)^2 .
\end{equation}
This argument also preserves integrated squared costs after
adding $\sqrt{p'}$ times a bounded label function to $F$.
The shifted convolution estimate above applies first.
The shift is then already $\mathcal H_E$-measurable, so it
passes through conditional expectation. This is the step needed
for \eqref{eq:hybproj}.

Take a weak $L^2$ limit of the pairs on the common space of
the initial marks and independent Brownian future. The bound
persists by testing on intervals. On this space the operator
\eqref{eq:hybL} is the same for every smoothing kernel.
For the corresponding right side $R$ of \eqref{eq:endprojection},
conditional Jensen gives
\[
 \E R_-\le \E(Y_2)_-+\E|Y_T-Y_*|\longrightarrow0 .
\]
Since $\mathcal L$ is bounded linear and the mean negative part
is convex continuous on $L^2$, weak lower semicontinuity gives
nonnegativity of \eqref{eq:endprojection} in the limit.

\paragraph{Conclusion without exact observations.}
Here the initial information may be taken trivial. Symmetrize
the column laws and rates with an independent fair sign, which
preserves the equation and does not decrease the affinity by joint
concavity. Join zero to the symmetric initial law by
\eqref{eq:gridinterp} if $t_0>0$. The projected displacement
$D=\mathcal L(F,C)$ satisfies the total bound in
\eqref{eq:terminal} by contraction and \eqref{eq:projectioncost}.
At column time $r$, the contribution of all $u$ with $t(u)\le r$
is measurable through $Z_{\le r}$ since $q\le t$. Thus
\[
 a\E(D-\E_rD)^2
 \le a\int_{\{t>r\}}\E(F_u^2+C_u^2)\,du
 \le \int_r^1h(w)^2\,dw .
\]
This proves $\testR(a)$ and hence \eqref{eq:revhyp}.
\end{proof}

Under the conditioned law in Section~\ref{sec:pin}, \eqref{eq:pindiffuse}
and the prediction event give all three hypotheses of
Lemma~\ref{lem:partialpath}. Its conclusion contradicts failure of
$\testR(a)$, proving the Gaussian case of Theorem~\ref{th:resampling}.

\subsection{Small quadratic variation from overlap concentration}
\label{sec:overlap}

For a measurable signing map $f_N$ write
\[
 \chi_N(p)=\E R_N(p),\qquad
 R_N(p)=f_N(G)^\top f_N(G_p)/N
\]
where $G_p=pG+\sqrt{1-p^2}Z$ for an independent copy $Z$.
The hypothesis controls fluctuations about $\chi_N(p)$,
allowing rapid variation of this mean near $p=1$.

\begin{proposition}\label{prop:overlap}
Suppose on a sequence of Gaussian instances that
\begin{equation}\label{eq:oc}
     \sup_{p\in[0,1]}\operatorname{Var}R_N(p)\longrightarrow0 .
\end{equation}
If $\Pr\{V_A(f_N(G))\le\eta_N\}$ is bounded below by a positive
constant for $\eta_N\to0$, then $\testR(a)$, and thus $a\le\areg$ by \eqref{eq:identify}.
One can include independent random seeds shared by the two
replicas, using the unconditional variance in \eqref{eq:oc}.
One can also include auxiliary Gaussian coordinates resampled
at the same correlation.
\end{proposition}
\begin{proof}
Reveal $x=f_N(B_1)$ by a standard Brownian input with shared
seeds known initially. Set $X_s=\E[x\mid\mathcal F_s]$,
$K_s=\operatorname{Cov}(x\mid\mathcal F_s)$ and
$\Gamma=\langle X\rangle$. For auxiliary Gaussian coordinates
append independent Brownian motions and extend $\mathsf M_x,J_l$
by zero columns in Sections~\ref{sec:joint}--\ref{sec:revpath}.

Take two paths agreeing to $s$ with independent continuations.
Their terminal overlap has conditional mean $\|X_s\|^2/N$
given the common past and $X_s^\top X_t/N$ given also the
first path to $t\ge s$. Both are within $o(1)$ of $\chi_N(s)$
in $L^2$ uniformly by \eqref{eq:oc}. Conditional on the common
past the overlap has variance
\[
       \frac{\tr K_s^2+2X_s^\top K_s X_s}{N^2}.
\]
It follows that $\E\|K_s\|_{\rm op}^2/N^2=o(1)$ uniformly
in deterministic $s$.

We need uniformity also at random times. The continuous
nondecreasing function $\chi_N(s)=\E\|X_s\|^2/N$ admits for
each fixed $\delta>0$ a deterministic grid of at most
$2+1/\delta$ points with successive increases at most
$\delta$. On a grid interval $[a_0,b_0]$,
$\|X_{b_0}-X_{a_0}\|^2/N$ is within $o(1)$ in $L^2$ of
$\chi_N(b_0)-\chi_N(a_0)$ by the inner product identities.
For every $s$ in this interval,
\[
   \|K_s\|_{\rm op}\le
      \E[\|K_{b_0}\|_{\rm op}+
              \|X_{b_0}-X_{a_0}\|^2\mid\mathcal F_s].
\]
This is the conditional variance decomposition, bounding the
variance about $X_s$ by the squared displacement about the
earlier point. Apply Doob's inequality to deviations of the
right side divided by $N$ from the deterministic grid increase.
Taking $N$ large and then $\delta$ small gives
$\sup_s\|K_s\|_{\rm op}/N\to0$ in probability and $L^2$,
since the ratio is bounded by one.

Applying the ordered-time identity from the proof of
Lemma~\ref{lem:postdir} to this bound gives $\E\tr(\Gamma_1^2)=o(N^2)$.
Thus \eqref{eq:revhyp} applies since $D_{a,A}\le2V_A$ on signings, proving the assertion.
\end{proof}

\section{Prediction under independent replacement}
\label{sec:resampling}

Universality results for message passing \cite{BLM,WZF} compare
fixed iterations. Our selector can change every sign after
smoothing. We therefore compare the observation channels first
and smooth only the matrix used to test the output.

\subsection{Encoding a resampling event by Gaussian noise}
\label{sec:encoding}

As in \eqref{eq:pinrates}, a failure of \eqref{eq:resampling}
gives fixed seeds, vanishing tolerances and probability $e^{-D_N}$
with $L_N=\log(N/(D_N+1))\to\infty$ and $1+\log(1/\delta)=o(L_N)$.

For each fixed, sufficiently large integer $m$, partition a
standard Gaussian into $m$ equiprobable intervals indexed in increasing order. In each
coordinate, given its cell label $j$ and a uniform seed $U$
on $[0,1]$, return the quantile of the required entry law at
$(j-1+U)/m$. Use independent copies of this pair for each
entry. Refreshing both the cell and the seed with probability
$\delta$ realizes resampling.

We compare this to a channel keeping the seeds and making
the two underlying standard normals have correlation $\rho<1$,
independently across entries. For one cell variable the latter
transition is self-adjoint and positive semidefinite on uniform
labels, by Gaussian replication at correlation $\sqrt{\rho}$
and compression to the cells. The probability of leaving a
specified cell is at most $C_m\sqrt{1-\rho}$. Indeed the
unconditional probability of crossing any given level is at
most $\arccos(\rho)/\pi$ by counting the two possible crossings
on a Gaussian circle, and conditioning on a cell costs a factor
$m$. Choose $1-\rho=c_m\delta^2$ for sufficiently small
$c_m>0$. The transition matrix then has all eigenvalues at
least $1-\delta$, by the diagonal and off-diagonal row sums.
It fixes the constants. Tensoring with the identity on the
seed shows that the new channel dominates
$(1-\delta)I+\delta\Pi$ in positive semidefinite order,
where $\Pi$ is projection onto constants in the joint space.
The same order holds for the product channels by telescoping.

Write $\epsilon_N$ for the joint tolerance in \eqref{eq:resampling}.
Let $F=\{D_{a,A}(f(\Xi))\le\epsilon_N\}$ on the first input. For $b_N=\sqrt{(D_N+1)/N}$ use the
positive definite kernel
$\mathcal K(x,y)=\exp(-b_N\|x-y\|^2)$ on the cube.
It is an inner product of unit vectors, for example by the
Gaussian characteristic function. Apply Cauchy--Schwarz for
the resampling channel to the two feature maps of $f,g$,
multiplying the first by $\one_F$. The second squared norm
in this inner product is at most one. By the order just
proved, on the new channel, with primes denoting the second
input, we have
\[
 \E[\one_F\one_{F'}\mathcal K(f,f')]
       \ge \exp(-2D_N-2b_N N\epsilon_N),
\]
where $f'=f(\Xi')$ and $F'$ is the event $F$ for the second input.
On squared distances exceeding
$N(3\epsilon_N+4b_N)$ the kernel is at most
$\exp(-3b_N N\epsilon_N-4(D_N+1))$.
Thus an event of the required type, predicting the first
answer from the new channel, has probability $e^{-D_N'}$ with
\[
       D_N'+1\le C\sqrt{N(D_N+1)},\qquad
       \log\frac{N}{D_N'+1}\ge L_N/2-O(1).
\]
Its error tolerance still tends to zero. These estimates hold for each fixed $m$.

\paragraph{An input approximation valid on rare events.}
Approximate each first input entry by a smooth bounded
nondecreasing function $T_{ij}(G_{ij})$ of its normal alone.
For fixed accuracy $\eta>0$, truncate the quantile at a large
level and average on the $m$ cells. The mean squared error
of cell averaging is bounded by the squared total oscillation
divided by $m$. Smooth each jump in a narrow strip around
its Gaussian cut, then center and normalize to variance one.
The coupled error is arbitrarily small in $L^2$, uniformly
over entry laws, with common bounds on the first three
derivatives at fixed accuracy.

The smoothed profiles form a precompact finite-parameter family
with variance bounded away from zero before normalization.
Every limit is monotone and nonconstant, so $\E[G T_{ij}(G)]$
is uniformly positive. The subgaussian bound is uniform even
as the accuracy improves. Truncation and cell averaging preserve
it up to constants by Jensen. Interpolating adjacent steps
on strips of Gaussian mass at most $1/m$ increases the exponential
square moment by at most a constant factor, as does normalization
after adjusting the scale.

For $\widehat A=(T_{ij}(G_{ij}))/\sqrt N$, choosing the mean
square error sufficiently small gives
\begin{equation}\label{eq:binerror}
 \sup_{x\in[-1,1]^N} M^{-1}\|(A-\widehat A)x\|_1
 \le\sqrt{N/M}\|A-\widehat A\|_{\op}\le\eta
\end{equation}
outside probability $e^{-c_\eta N}$ by \eqref{eq:roterror}.
Intersect with the event in \eqref{eq:binerror} and fix the uniform seeds by averaging,
retaining probability at least $e^{-D_N'}/2$ since $D_N'=o(N)$.
This increases $D_{a,A}$ by at most $\eta$ and preserves
\eqref{eq:pinrates}.

\subsection{Equalizing the entry variances}
\label{sec:resclocks}

We change time separately for each entry $e$ so all conditional
means have variance $s$ at time $s$. Fix the approximation accuracy.
For standard normals $G_1,G_2$ of correlation $v\in[0,1]$ define
\[
 F_e(v)=\E T_e(G_1)T_e(G_2),\qquad \tau_e=F_e^{-1}.
\]
The Hermite expansion and derivative bounds give $F_e(0)=0$,
$F_e(1)=1$ and common strictly positive lower and finite upper
bounds on $F_e'$ on $[0,1]$. Also $F_e''$ is bounded by
$\E T_e''(G)^2$. Thus the $\tau_e$ have uniformly bounded
first and second derivatives with first derivatives bounded
away from zero. With independent Brownian motions $B_e$ put
\[
  Z_{e,s}=\int_0^s \sqrt{\tau_e'(v)}\,dB_{e,v},\qquad
  m_e(s,z)=\E T_e(z+\sqrt{1-\tau_e(s)}\,G).
\]
Use $G_e=Z_{e,1}$ in the encoding. The raw conditional means
$m_e(s,Z_{e,s})$ have variance $s$, by Gaussian replication,
despite the different entry laws. Under the original Brownian
law their coefficients
\[
  D_{e,s}=\sqrt{\tau_e'(s)}\,\partial_z m_e(s,Z_{e,s})
  \quad\text{satisfy}\quad \E D_{e,s}^2=1 .
\]
The identity holds throughout by continuity. The functions
$m_e$ and the coefficient functions are bounded and jointly
Lipschitz in time and space at this fixed accuracy, by the
heat equation and the first three derivative bounds.

Choose $p=1-c(1-\rho)$ with a sufficiently small positive
constant at this accuracy, and $p\ge3/4$, so that
$\tau_e(p)\ge\rho^2$ for every coordinate. The prediction
input of correlation $\rho$ can be obtained from the vector
of $Z_{e,p}$ by diagonal rescaling and adding independent normals,
by ordinary Gaussian regression. Fix these extra normals to retain
the event probability. The event is now a function of
$(Z_{\cdot,p},Z_{\cdot,1})$. Use $s_0=2p-1$.
The two standardized remaining increments to $p$ and to 1
after $s_0$ have correlations
\[
 \sqrt{\frac{\tau_e(p)-\tau_e(s_0)}{1-\tau_e(s_0)}}\le r_*<1
\]
uniformly at the fixed accuracy by the two derivative bounds.
The entropy comparison of Section~\ref{sec:pin} works with
$\theta=1/(1+r_*)$ by bounding the cross term
by $r_*\|a\|\|b\|$.

In the gradient formula \eqref{eq:pingrad} use the standardized
increments to $p$ of $Z$. Column $e$ of the cross covariance
is multiplied by
$\sqrt{\tau_e'(s)/(\tau_e(p)-\tau_e(s))}$, bounded by a
constant times $(p-s)^{-1/2}$. This follows by differentiating
the transition density given $Z_{\cdot,s}$, since the future
event and threshold bits are functions of the two terminal observations
and the fixed labels. The increment covariance entropy bound
still applies. Thus \eqref{eq:pinV} holds with constants allowed
to depend on the fixed accuracy. Because
$\log(p/(1-p))=o(L_N)$, the harmonic selection proof gives
\eqref{eq:pindiffuse}. We henceforth work under the conditioned law in
\eqref{eq:pinmart}, suppress the bit count $l$, and write
$\Gamma_s=\int_0^s V_vV_v^\top dv$.

\subsection{Joint variance bound with entry-dependent noise coefficients}
\label{sec:respath}

Along the changed Brownian path put
$A_s=(m_e(s,Z_{e,s}))/\sqrt N$, so $A_1=\widehat A$. Its
differential is $D_s\odot(dW_s+U_s ds)/\sqrt N$, with $\odot$
denoting coordinatewise multiplication. We prove that the same
limiting joint budget \eqref{eq:revjoint} holds by matching
the variance clocks.

\paragraph{Spectral estimates for the smoothed design.}
First replace the driving process $B$ by $W$, removing the matrix drift.
For fixed $s>0$ write $A=A_s/\sqrt{s}$. Its raw entries are
independent, centered and standardized, with a common subgaussian
bound. We need the two trace estimates behind \eqref{eq:joint},
since the Gaussian block inequality alone does not account for
the coefficients $D_{ij,s}$.

The diagonal test matrices are $\mathsf B,\mathsf D$.
Let $\mathsf B$ be a positive diagonal $N$-by-$N$ matrix with
$\tr\mathsf B=N$ and entries bounded above and away from zero.
For $\mathsf D=\diag(d_i)$ with $0\le d_i\le C_D$, put
$\lambda_i=d_i/(1+d_i)$, $b_0=N^{-1}\sum_i\lambda_i$ and
\[
 F=I-b_0\mathsf B+\mathsf B^{1/2}A^\top\mathsf D A\mathsf B^{1/2}.
\]
Fix a stability margin $\sigma>0$ and require
$(\tr\mathsf B^2/N)(\sum_i\lambda_i^2/N)\le1-\sigma$.
For some $c>0$ and fixed integer $k$, with high probability
simultaneously for all such weights,
\begin{equation}\label{eq:jointres}
 \begin{gathered}
 \#\{\text{eigenvalues of }F<c\}\le k,\qquad
 L=\mathsf B^{1/2}(F\vee cI)^{-1}\mathsf B^{1/2},\\
 N^{-1}\tr L=1+o(1),\qquad
 N^{-1}\tr(\mathsf D-\mathsf D ALA^\top\mathsf D)=b_0+o(1).
 \end{gathered}
\end{equation}
The maximum is in the spectral calculus. For Gaussian $A$ these
are \cite[Eqs.~(G.2)--(G.3)]{Reg}. We explain how to transfer
them to the present design.

First fix the diagonals independently of $A$. Along a convergent
subsequence of their empirical laws put $b=\lim b_0$,
$C=\diag(\lambda_i)$ and for $0\le t\le1$ set
\[
 \mathsf D_t=tC/(I-tC),\qquad
 F_t=I-tb\mathsf B+\mathsf B^{1/2}A^\top\mathsf D_t A\mathsf B^{1/2}.
\]
For the Gaussian comparison design, \cite[Eq.~(G.4)]{Reg} gives
a positive gap for $F_t$, including single-row deletions.
Transfer this gap at each point of a fixed fine time mesh by
the self-adjoint dilation of Section~\ref{sec:unireverse}.
Specifically, take a fixed $K$ making $(1+K)I-tb\mathsf B\succeq I$.
The squared singular values of
\[
 \begin{pmatrix}((1+K)I-tb\mathsf B)^{1/2}\\
          \mathsf D_t^{1/2}A\mathsf B^{1/2}\end{pmatrix}
\]
are the eigenvalues of $F_t+KI$. The diagonal factors are bounded,
so the same comparison parameters apply. The nonzero singular
values are separated from zero. Subtract $K$ after squaring and
reduce the gap by a fixed factor. On the common operator norm
ball the minimum eigenvalue is $O_\eta(N^{-1/2})$-Lipschitz in
the underlying standard normals. Concentration about the median
and a union bound over deletions give the gap simultaneously.
Uniform continuity in $t$ then extends it to $[0,1]$.

For the two traces, set
\[
 L_t=\mathsf B^{1/2}F_t^{-1}\mathsf B^{1/2},\quad
 s_N=\tr L_t/N,\quad
 e_N=\tr(\mathsf D_t-\mathsf D_t A L_t A^\top\mathsf D_t)/N.
\]
Condition on all but one row or column and use the quadratic
form bound of \cite{RV} on the independent omitted vector.
The diagonal scaling is deterministic at this step. The rank-one
update and Schur complement in \cite[Eqs.~(G.5)--(G.6)]{Reg} give
\[
 e_N=\frac1N\sum_i\frac{\mathsf D_{t,i}}{1+\mathsf D_{t,i}s_N}+o_{\PP}(1),
 \qquad
 s_N=\frac1N\sum_j\frac{\mathsf B_j}{1+\mathsf B_j(e_N-tb)}+o_{\PP}(1).
\]
These estimates hold uniformly by quadratic concentration on
a fixed fine mesh followed by refinement. The gap controls the
inverses and their derivatives in $t$. The limiting
branch $(1,tb)$ starts at the unique solution for $t=0$ and
has derivative product at most $t^2(1-\sigma)<1$. Continuity
and local uniqueness keep the limit on this branch.
At $t=1$ this proves both traces, since $b_0-b=o(1)$.
The deterministic estimates are uniform over the allowed weights
by subsequential compactness of their empirical laws.

Finally allow adaptive diagonals. On the norm ball the average
of the lowest $k$ eigenvalues and the two regularized traces
are respectively $O_\eta(1/\sqrt{kN})$- and $O_\eta(1/N)$-Lipschitz
in the underlying normals. These are the estimates of
\cite[Appendix~G]{Reg} composed with the entry maps at fixed
accuracy. Extend from the ball before applying Gaussian concentration.
The first estimate at a fixed fraction of the gap with large
fixed $k$, and the other two at any fixed accuracy, absorb
the corresponding diagonal nets of size $\exp(O(N))$.
This proves \eqref{eq:jointres} by a diagonal choice.

On a fixed interval of length $h$ the raw endpoint increments
are independent, centered and of variance $h$. The same dilation
comparison at the upper edge, with uniform integrability from
subgaussian sphere nets, bounds the expected squared normalized
operator norm by $C_a h+o(1)$. Doob gives the same bound up to
a factor four for the interval supremum. On finite grids this
supremum is $C_\eta/\sqrt N$-Lipschitz in the Gaussian increments
since each entry uses a separate block of normals and linear forms
of norm at most one. Gaussian concentration and continuity give
a $C_a'\sqrt h$ modulus with high probability on any fixed mesh.
Thus operator perturbation extends \eqref{eq:jointres} uniformly
to compact subintervals of $(0,1]$.

For the coefficients define $H_{ij,s}=D_{ij,s}^2-1$. Uniformly
in time,
\begin{equation}\label{eq:entryaverages}
 \|H_s\|_{\rm op}=o(N),\quad
 \max_i\left|N^{-1}\sum_j H_{ij,s}\right|
   +\max_j\left|M^{-1}\sum_i H_{ij,s}\right|=o(1)
\end{equation}
with high probability. At fixed times use sphere nets and
scalar concentration for the independent bounded centered entries.
Over intervals of length $h$, each entry's maximum displacement
has mean $O_\eta(\sqrt h)$ by the derivative bounds and Brownian
maximal inequality. Concentrate the independent maxima along
rows and columns and refine the mesh. The operator norm of
a displacement is at most the geometric mean of the maximum
absolute row and column sums.

Restoring $U$ changes the raw means, $D_s$ and $H_s$ in Frobenius
norm by at most
\[
 C_\eta(\int\|U_s\|_F^2ds)^{1/2}=o_{\mathbb P}(\sqrt N)
\]
uniformly in time. Thus the design changes by $o_{\mathbb P}(1)$
in operator norm, the averages in \eqref{eq:entryaverages}
by $o_{\mathbb P}(1)$, and $N^{-1}\int\|D_s\odot U_s\|_F^2ds
=o_{\mathbb P}(1)$.

\paragraph{Completing the square with varying coefficients.}
In the proof of \eqref{eq:revito} use
\[
 \mathsf M_{x,s}(H)=(D_s\odot H)x/\sqrt N,\qquad
 b_s(V)_i=N^{-1/2}\sum_j D_{ij,s}V_{j,(ij)}.
\]
Use $D_s\odot U_s$ in the error term. Equation
\eqref{eq:entryaverages} bounds $\|b_s(V)\|^2$ by
$(1+o(1))\|V\|_F^2$, gives $\|\mathsf M_{X_s,s}\|_{\rm op}\le1+o(1)$
on the cube and gives
$\|\mathsf M_{x,s}-\mathsf M_{y,s}\|_F^2\le(a+o(1))\|x-y\|^2$.
Therefore the compactness and empirical variation proof of
Section~\ref{sec:revpath} goes through up to the terminal second moment $Q$, which can be less than one.

On a block with left endpoint $s_1>0$, freeze
$A=A_{s_1}/\sqrt{s_1}$ and $x=X_{s_1}/\sqrt{s_1}$ as in
Section~\ref{sec:revpath}. Retain $D_s$ at its actual time. We only need the linear
drift test with bounded $l_i$, as in the proof of
\eqref{eq:revjoint}. The completing-square calculation holds
with $\mathsf M_{x,s}$ and $J_{l,s}$ representing $l^\top b_s$.
In fact $\mathsf M_{x,s}\mathsf M_{x,s}^\top$ is diagonal and the sum of
absolute differences from $\tau I$ is bounded by
\[
    N^{-1}\sqrt M\,\|H_s\|_{\rm op}\|(x_j^2)_j\|_2=o(N).
\]
Similarly $J_{l,s}J_{l,s}^\top$ differs from
$\|l\|^2 I/N$ by $o(N)$ in trace norm. The cross matrix has
entries $x_j l_i D_{ij,s}^2/N$, hence has Frobenius norm
$O_\eta(1)$ and contributes at most $O_\eta(\sqrt N)$
against the bounded-operator-norm coefficient. These estimates
are uniform over the bounded tests and coordinates, allowing
the selected directions to depend on the data.

Write $R_i=\int_I\|(AV_s+\mathsf M_{x,s})_{i,:}\|^2 ds$ and
$b_I=\int_I b_s(V_s)\,ds$, with $P,T,\tau,W$ as in
Section~\ref{sec:joint}. In the quadratic form with coefficient
$\mathsf B^{-1/2}F\mathsf B^{-1/2}$, lifting $F$ to $F\vee cI$ costs at most
$O(k\|W\|_{\op})=o(N)$. Completing the square against
$J_{l,s}-A^\top\mathsf D\mathsf M_{x,s}$ and inserting
\eqref{eq:jointres} therefore gives the linear-test form of
\cite[Eq.~(G.7)]{Reg},
\begin{equation}\label{eq:jointtest}
 \frac{2l^\top b_I-P\|l\|^2}{N}
 +\frac1N\sum_i\{\lambda_i(T+\tau P)-d_i R_i\}
 \le \frac{\tr(\mathsf B^{-1}W)}N+o(1).
\end{equation}
We keep $l$ bounded coordinatewise, as needed for the weak
equation. In particular we need not take $l=b_I/P$.

Here is how the stability restriction is removed. If $T\to0$,
use Cauchy--Schwarz on the drift and
$\sum_i|\|(\mathsf M_{x,s})_{i,:}\|^2-\tau|=o(N)$ for the noise.
Otherwise pass to a subsequence on which $T,\tau,P$ converge
and $T$ stays bounded below. Write
$w_j=\sqrt{W_{jj}/T}$, $u_i=(1-\sqrt{R_i/(T+\tau P)})_+$ and
$h=\lim N^{-1}\sum_j w_j$, $J=\lim N^{-1}\sum_i u_i^2$.
Use $\mathsf B_j$ proportional to $w_j$ clipped to $[\eta_0,L_0]$
with mean one after normalization, and $\lambda_i=\theta u_i$,
$0<\theta<1$. As in \cite[Appendix~G]{Reg}, the right side is
at most $Th^2$ in the limit after removing the cutoffs and the
row sum divided by $N$ is at least $(T+\tau P)\theta J$ in the
limit. For $h>0$ every $\theta^2J<h^2$ is admissible with
sufficiently wide cutoffs. Taking $l=0$ first forces $J\le h^2$,
since otherwise $\theta\uparrow h/\sqrt J$ gives a contradiction.
Now keep the desired $l$ and send $\theta\uparrow1$.
If $h=0$, the clipped weights become constant in empirical law
at fixed cutoffs. Taking $l=0$ and small fixed $\theta$ gives
$J=0$, and repeating with the given $l$ bounds the drift.
This proves the joint bound with the linear drift test.
The remaining freezing errors and passage to
\eqref{eq:revjoint} use only the estimates already proved.

\paragraph{Taking the limit.}
Let $\eta\downarrow0$ diagonally. At each accuracy choose $N$
large enough for the first finitely many meshes, cutoffs and tests,
including vanishing $C_\eta/\sqrt N$, drift errors and
$k_\eta\|\Gamma_1\|_{\op}/N$ for the exceptional ranks in
\eqref{eq:jointres}. The modulus and trace bounds used for
compactness have uniform limiting constants. By \eqref{eq:binerror}
the terminal distance tends to zero. Sections~\ref{sec:revpath}
and~\ref{sec:projection} now give $\testR(a)$, proving
Theorem~\ref{th:resampling}.

\section{Local perturbations from conditional variance}
\label{sec:sensitivity}

How close can two inputs be if their outputs are far apart?
We require both inputs to lie in a prescribed set of successful
instances. Distances refer to raw entries.

\begin{theorem}[Local changes on a prescribed set]\label{th:localchange}
Use either input law of Theorem~\ref{th:sharpnoise} and
suppose $\testR(a)$ fails. There are constants $\epsilon,c,C>0$
such that for any $0\le D\le cN$, any measurable set $E$ of
probability at least $e^{-D}$, and any cube-valued map $f$
with $D_{a,A}(f(G))\le\epsilon$ throughout $E$, there are
$G,H\in E$ with
$\|f(G)-f(H)\|^2\ge\epsilon N$ and the input bounds given below.
\begin{enumerate}
\item For Gaussian entries we can require
\begin{equation}\label{eq:gsmall}
                         \|G-H\|_F\le C(D+1)/\sqrt N,\qquad \meas(G)=\meas(H).
\end{equation}
Here $\meas$ is any fixed deterministic adaptive strategy of
at most $\beta N^2$ scalar queries, for sufficiently small $\beta$.
\item For all the independent subgaussian arrays, including
Gaussian ones, we can instead require
\begin{align}
 \#\{\text{changed entries}\}&\le C\sqrt N(D+1),\notag\\
 \#\{\text{changes in any row or column}\}&\le C(D+1+\log N),
                                                 \label{eq:smallcount}\\
                \max_{ij}|G_{ij}-H_{ij}|&\le C .\notag
\end{align}
\end{enumerate}
The two assertions may use different pairs. All constants
are uniform in the indicated maps and sets for sufficiently
large dimensions.
\end{theorem}

For any signing, each normalized field changes by at most
$C(D+1)/\sqrt N$ in \eqref{eq:gsmall} and
$C^2(D+1+\log N)/\sqrt N$ in \eqref{eq:smallcount}.
At fixed $D$ this gives the common solutions in
Corollary~\ref{cor:localfront}.

\subsection{Transport between large parts of a product space}

Index the entries of an array by $i$. Fix reference values $r_i$ and
write $p_i=P\{X_i\ne r_i\}$ for a product law $P$. Any law $Q$ with
relative entropy $D_{\rm KL}(Q\Vert P)\le D$ admits a coupling with
$P$ such that, with probability at least $3/4$, the number of
disagreements in $J$ is bounded simultaneously for every row,
every column and the full array by
\begin{equation}\label{eq:couplecells}
  C\{\sqrt{(D+1)\textstyle\sum_{i\in J}p_i}+D+1+\log(N+M)\}.
\end{equation}
Generate entries successively by maximal coupling of the next
conditional $Q$ law given its past to the fixed $P$ marginal.
Their relative entropy $d_i$ controls the conditional mismatch
probability $v_i\le 2\sqrt{p_i d_i}+d_i$. Indeed, integrate
$|q-p|\le 2\sqrt p\,|\sqrt q-\sqrt p|+(\sqrt q-\sqrt p)^2$
off the reference singleton using densities against the sum
of the two laws. This bounds total variation by Cauchy--Schwarz
and $\int(\sqrt q-\sqrt p)^2\le d_i$.
By the chain rule $\E\sum_i d_i\le D$, so $\sum_i d_i\le8(D+1)$
except with probability $1/8$. For each $J$ the exponential of
the count minus $(e-1)\sum_{i\in J}v_i$ has mean at most one by
conditioning. A union bound and Cauchy--Schwarz prove
\eqref{eq:couplecells}. Two such couplings through a common
$P$ sample give twice this bound with positive probability.

\subsection{From conditional variance to changes of the matrix}
\label{sec:postchange}

\begin{proof}[Proof of Theorem~\ref{th:localchange}]
Use Lemma~\ref{lem:postdir} with the given Gaussian record for
\eqref{eq:gsmall} and the replacement chain for \eqref{eq:smallcount}.
Under $\mathbb Q=\PP(\cdot\mid E)$ the probability that $\PP(E\mid\mathcal H_s)$
ever falls below $e^{-D-u}$ is at most $e^{-u}$ by stopping at
the first crossing. Choose $e^{-u}<\gamma$. By continuity some
deterministic time in a countable dense set admits a history
with posterior mass at least $e^{-D-u}$ and covariance norm at
least $\gamma N/2$. The sets in \eqref{eq:twosides} then have
reference posterior mass at least $e^{-D-C}$ and squared
output separation at least $(v/4)^2N$, where $v=\gamma/2$.

The Gaussian posterior has the prescribed record and covariance
at most $2tI$. Distance to $U_+$ is 1-Lipschitz and vanishes
with probability at least $e^{-D-C}$. Gaussian concentration
bounds its mean by $C'\sqrt{t(D+1)}$ and puts its tail beyond
a larger multiple below the mass of $U_-$. Approximating the
infimum and using $t\le C_1(D+1)/N$ gives \eqref{eq:gsmall}.

For replacement, use $G_t$ as reference at unopened entries
and the revealed values elsewhere, counting the partially observed entry as one disagreement. Each unopened entry has $p_i\le t$.
Thus $\sum p_i$ is at most $CN(D+1)$ in total and $C(D+1)$
per row or column. Conditioning this product law on $U_+$ or $U_-$ gives a law
of relative entropy at most $D+C$ with respect to it. Coupling through the
posterior in \eqref{eq:couplecells} gives both count bounds.

\paragraph{Bounding the sizes of changes.}
For the last bound in \eqref{eq:smallcount}, apply the count
argument to bounded variables from the outset.
At a fixed sufficiently large cutoff $R$, represent each raw
entry by independent draws of an indicator of
$|G_{ij}|>R$, a value from the conditional tail law when needed,
and an independent value from the conditional law on $[-R,R]$.
Use the tail value or the bounded value according to the
indicator. Center and standardize the bounded values to get
a design $Z$ with a common subgaussian bound independent
of sufficiently large $R$. The raw differences $G_{ij}-Z_{ij}$
are independent centered uniformly subgaussian with variances
uniformly tending to zero as $R\to\infty$.

Take the constants in the count argument uniformly for this
common bound. By \eqref{eq:roterror}
we can make $\|(G-Z)/\sqrt N\|_{\op}$ smaller than any needed
fixed tolerance, except with probability at most $e^{-c_R N}$.
By Section~\ref{sec:target} the change in target distance is
uniformly small. Reduce the tolerance and $c$ accordingly. Restrict $E$ to the event of small operator norm error and fix the
indicators and tail values, retaining mass at least $e^{-D}/2$
in the product of bounded standardized variables. The count
conclusion on this set at $D+\log 2$ gives the desired two
points. Returning to $G$ cannot increase the counts and changes
each affected entry by at most $2R$. The proof allows decreasing
$\epsilon$ once more to use the same symbol for the input
target and the output separation.
\end{proof}

\begin{corollary}[Approximation on sets of given probability]
\label{cor:largelip}
Suppose $\testR(a)$ fails. Let $F$ be $L$-Lipschitz from the raw
matrix in Frobenius norm to $\R^N$ in Euclidean norm. Suppose that
on a set of probability at least $e^{-D}$ a cube map $f$ satisfies
$D_{a,A}(f(G))\le\epsilon$ and $\|F(G)-f(G)\|\le\epsilon\sqrt N$.
For sufficiently small fixed $\epsilon>0$,
\begin{equation}\label{eq:largelip}
 L\ \ge\
 \begin{cases}
       cN/(D+1), &\text{Gaussian},\\
       cN^{1/4}/\sqrt{D+1}, &\text{independent subgaussian}.
 \end{cases}
\end{equation}
Here $0\le D\le c_0N$ for sufficiently small $c_0>0$.
For signings $V_A(f(G))\le\epsilon/2$ suffices in place of the
first condition.
If one may choose from $l$ such maps for each input, replace $D$
by $D+\log l$ throughout, including in the restriction on $D$. Independent shared seeds are
allowed. In particular at fixed positive probability the
Gaussian lower bound on $L$ is linear in $N$.
\end{corollary}
\begin{proof}
For one map use the triangle inequality on the pair from
Theorem~\ref{th:localchange}. In the second case the raw
Euclidean distance is at most $C' N^{1/4}\sqrt{D+1}$.
For a list, fix the seeds by averaging and select a map that
succeeds on a set of probability at least $e^{-D}/l$.
\end{proof}

\subsection{Matching upper bounds on prescribed probability scales}
\begin{theorem}[Robust subsets and approximation]\label{th:matchnoise}
Fix $0<a<\sat$, $\zeta>0$ and $0<P<1$. In the independent
standardized uniformly subgaussian model, there is a positive-margin
selector, successful with high probability, with the
following guarantees. For each $1\le s\le N$ there is a set of
probability at least $e^{-C_\zeta s}$ on which it succeeds and
admits approximation within $\zeta\sqrt N$ by each of the two
classes of maps below.
\begin{enumerate}
\item A map of Euclidean Lipschitz constant at most $C_\zeta N/s$
in the raw matrix.
\item For entries supported on sets with uniform positive minimum
spacing, a map of Euclidean Lipschitz constant at most
$C_\zeta N^{1/4}/\sqrt s$.
\end{enumerate}
On the same set, any two outputs differ by at most
$3\zeta\sqrt N$ in Euclidean norm if the raw matrices differ
on at most $c_\zeta s\sqrt N$ entries by a bounded amount per
entry, where $c_\zeta$ may also depend on that bound.

One deterministic selector works for all $s$. The sets and
approximants may depend on $s$.
For $s=1$ the set can have probability at least $P$. Constants
may depend on $P$. These rates match
Theorem~\ref{th:localchange} and Corollary~\ref{cor:largelip}
up to constants for $\areg<a<\sat$.
\end{theorem}

\begin{proof}
Use the score and
repair of Section~\ref{sec:score} with radius $\zeta\sqrt N/2$.
For each integer $2\le j\le N$, apply \eqref{eq:scoregap} with
$s=j$ and average over the translated field under the original
Gaussian density. This fixes a deterministic field $h_j$ for
which repair and the gap hold on a measurable set $E_j$ of
matrices of probability at least $e^{-Cj}$. For $j=1$ use a
sufficiently small positive translation parameter depending on
$P$ to get $\PP(E_1)\ge(1+P)/2$. In all cases the gap is
at least $c_P j\|x-y\|^2/N$.

We now make the choice of field a single function of the matrix.
Every atom of the matrix law has mass at most $e^{-cN^2}$. Indeed, for
independent copies $X,X'$ of one entry,
$\E(X-X')^2=2$ and $\E(X-X')^4=O(1)$ imply
$\PP(X\ne X')\ge c$ by Cauchy--Schwarz. Hence each entry atom
has mass bounded away from one, and the entries are independent.
Choose $H>C$ so large that
\[
  \sum_{k>j}2e^{-Hk}\le \tfrac12e^{-Cj}\quad(j\ge2),\qquad
  \sum_{k\ge2}2e^{-Hk}\le(1-P)/2,\qquad
  2e^{-Hj}\le\tfrac12 e^{-Cj}\quad(j\ge2).
\]
In decreasing order $j=N,\ldots,2$ take disjoint $F_j\subset E_j$
of masses between $e^{-Hj}$ and $2e^{-Hj}$. Enough mass remains
by the first bound. The nonatomic part can be divided exactly,
and adding atoms until the target is reached overshoots by at
most $e^{-cN^2}<e^{-HN}$ for large $N$. Set
$F_1=E_1\setminus\bigcup_{j\ge2}F_j$. It has mass at least $P$.

On $F_j$ use the repaired output for $h_j$. Elsewhere choose
the first signing of margin $b/4$ if one exists and a default
signing otherwise. This is a measurable selector with
high-probability success by Proposition~\ref{th:nearstatic}.
For real $s$ use $F_{\lceil s\rceil}$ and enlarge the probability
constant. On each such set the field is fixed.
For $G,H$ in this set let $x,y$ be the respective maximizers.
Since the penalty is $1$-Lipschitz, adding the two score gaps
cancels the common field and gives
\[
 c_Ps\|x-y\|^2/N
 \le B\min\{\sqrt M\,\|G-H\|_F,\ \|G-H\|_1/\sqrt N\},
\]
with entrywise $\ell^1$ norm.
The entry count bound makes $\|x-y\|\le\zeta\sqrt N$ upon
choosing $c_\zeta$ small. The repairs increase the distance by at most $\zeta\sqrt N$.

If the entry values have minimum spacing $\Delta>0$, $\|G-H\|_1\le\|G-H\|_F^2/\Delta$ on
the support. The entrywise estimate gives a Lipschitz
constant $C N^{1/4}/\sqrt s$ for the maximizers on $F_{\lceil s\rceil}$.
Extend by the Euclidean extension theorem of Kirszbraun and
clip to the cube.

For the first bound we have
$\|x-y\|^2/N\le C\sqrt N\|G-H\|_F/s$. Therefore
\[
     \|x-y\|^2 \le
       (C_\zeta N/s)^2\|G-H\|_F^2+
                 \one_{\{x\ne y\}}\zeta^2 N/4
\]
by the elementary quadratic inequality. On the graph whose
points are $(G,\zeta\sqrt N\, e_x/(2L))$, with $e_x$ orthogonal
unit labels for the finitely many signings and $L=C_\zeta N/s$,
the assignment of $x$ is $L$-Lipschitz. Apply Kirszbraun's theorem, project onto the cube and evaluate
the extension at $(G,0)$. Its distance from $x$ is at most
$\zeta\sqrt N/2$.

\end{proof}

\section{Polynomial algorithms and approximation bounds}
\label{sec:rotated}
Throughout, $a>\areg$, so $\testR(a)$ fails by \eqref{eq:identify}.
We distinguish the degree needed to approximate a signing, the
degree needed to find one by rounding, and the number of terms
in an approximation of any degree.

\subsection{Approximation degree and randomized rounding}
\label{sec:sharplow}
Both lower bounds use the same noisy evaluation. Fix the seed
and, for Gaussian inputs, condition on the exact record, possibly
empty. Write $G=m+H$ with $m$ the known projection and $H$
standard Gaussian in the unmeasured space. The predictor forms
$\widehat G=m+\Pi_\perp G_\rho$, where $\Pi_\perp$ projects onto
that space. For independent replacement use the refreshed
matrix $\widehat G$ directly. In both cases $\rho=1-\delta$.

Let $P^{=j}$ denote Hermite degree $j$ on the Gaussian residual
or the sum of centered product terms supported on $j$ entries.
The noise operator multiplies order $j$ by $\rho^j$ in either
case. For a centered product, refreshing even one entry makes
the conditional expectation zero.
Use the same polynomial on both inputs, writing
$\widehat P=P(\widehat G)$. Orthogonality followed by averaging
over records and seeds gives, for degree at most $d$,
\[
 \E\|P-\widehat P\|^2
   =2\sum_{j=0}^d(1-\rho^j)\E\|P^{=j}\|^2
   \le 2d\delta\,\E\|P\|^2.
\]
Ordinary total degree bounds product degree since a monomial
uses at most as many entries as its degree.

\begin{corollary}[Necessary degree]\label{cor:sharplow}
Fix $p>0$. For sufficiently small $\epsilon>0$,
let $f$ be a signing rule with $\Pr\{V_A(f(G))\le\epsilon\}\ge p$.
Approximation with $\E\|P-f\|^2\le\epsilon N$ requires degree
$\Omega(N)$ in Gaussian chaos or in the orthogonal product
decomposition for independent standardized uniformly subgaussian
entries. If $f_i(G)=\operatorname{sign}(P_i(G))$ almost surely for
polynomials $P_i$ on a Gaussian input, then
$\max_i\deg P_i=\Omega(\sqrt N)$.

In the Gaussian case both conclusions hold also for the
remaining Gaussian coordinates after at most $\beta N^2$
adaptive scalar observations for small enough $\beta>0$.
Coefficients may depend measurably on the entire exact record.
\end{corollary}
\begin{proof}
Set $\delta=C/N$ with $C$ large enough that \eqref{eq:sharpnoise}
and \eqref{eq:hybrid} give a joint probability below $p/2$.
Taking $g=f$ on $\widehat G$ and using $D_{a,A}\le2V_A$ on
signings forces $\E\|f(G)-f(\widehat G)\|^2\ge c_pN$.
For small $\epsilon$ the triangle inequality then gives
$\E\|P-\widehat P\|^2\ge c_pN/4$ and $\E\|P\|^2\le4N$.
The preceding estimate implies $d=\Omega(N)$.

For threshold outputs use the Gaussian rotation argument of
Kane \cite{Kane}. Rotate two independent standard residuals
by angle $\theta$ in their common plane. Each polynomial
restricts to a trigonometric polynomial of degree at most $d$,
either identically zero or with at most $2d$ roots per turn.
From a uniform angle a shift by $\arccos(1-\delta)$ changes
each sign with probability at most $d\arccos(1-\delta)/\pi$
with a fixed convention at zero. This gives $d=\Omega(\sqrt N)$.
\end{proof}

The rounded output need not approximate the polynomial.
For the rule of Huang and Sellke \cite[Eq.~(1.5)]{HSLow},
sharing the thresholds still gives a predictor.

\begin{corollary}[Low-degree algorithms with random thresholds]\label{cor:roundlow}
Fix $\alpha>\areg$ and $0<C<\infty$. Let $P$ be a vector polynomial
of degree at most $d$ with $\E\|P\|^2\le CN$. Draw $U_1,\ldots,U_N$
independently and uniformly on $[-1,1]$, independently of the
input and all algorithmic randomness. Return
$x_i=2\one_{\{P_i\ge U_i\}}-1$. We allow either of the following inputs.
\begin{enumerate}
\item For Gaussian $G$, first take at most $\beta N^2$ adaptive
exact scalar measurements for sufficiently small fixed $\beta>0$.
Use a polynomial in the remaining Gaussian coordinates. Its
coefficients and the orthonormal basis of the unmeasured subspace
may depend on the record, which may be empty.
\item For independent standardized uniformly subgaussian entries,
use a polynomial in the entries without prior measurements.
\end{enumerate}
Independent random seeds are allowed. The degree bound holds
for each seed and record, and the second moment bound is unconditional.
For some $c,\varepsilon>0$, all large $N$ and $0\le\delta\le1$,
\begin{equation}\label{eq:roundlow}
 \Pr\{Ax\ge0\}\le\Pr\{V_A(x)\le\varepsilon\}
 \le 2e^{-cN\delta}+\frac{1}{\varepsilon}\sqrt{\frac{Cd\delta}{2}} .
\end{equation}
In particular, if $d=o(N)$, even zero-margin feasibility has
probability $o(1)$.
\end{corollary}
\begin{proof}
The noisy evaluation above gives
$\E\|P-\widehat P\|^2\le2Cd\delta N$, using the moment
bound only after averaging. Round $\widehat P$ with the
same independent thresholds to obtain $\widehat x$.
Writing $[z]_1=\max(-1,\min(z,1))$, we have
\[
 \Pr\{x_i\ne\widehat x_i\mid P,\widehat P\}
   =\tfrac12|[P_i]_1-[\widehat P_i]_1|,
 \qquad
 \frac{\E\dd(x,\widehat x)}N
   \le\frac{\E\|P-\widehat P\|_1}{2N}
   \le\sqrt{Cd\delta/2}.
\]
On $\{V_A(x)\le\varepsilon,\ \dd(x,\widehat x)\le\varepsilon N\}$
we have $D_{\alpha,A}(x)\le2\varepsilon$ and
$\|x-\widehat x\|^2/N\le4\varepsilon$.
Choose $\varepsilon$ small enough for \eqref{eq:sharpnoise}
and \eqref{eq:hybrid}. They bound this event by $2e^{-cN\delta}$.
Markov's inequality bounds the remaining probability, giving
\eqref{eq:roundlow}. For feasibility alone one can apply
Theorems~\ref{th:predictB} and~\ref{th:bothB} directly.

Taking $\delta=[N(d+1)]^{-1/2}$ proves the claim. More quantitatively,
for $1\le d\le N$ take $\delta=\log(eN/d)/(cN)$ to get
$O_{\alpha,C}(\sqrt{(d/N)\log(eN/d)})$ for a fixed input family.
For $d=0$ take $\delta=1$.
\end{proof}

The threshold identity requires independence from both polynomial
values. For deterministic signs the Gaussian bound in
Corollary~\ref{cor:sharplow} is $\Omega(\sqrt N)$.

\subsection{Hermite expansions after an orthogonal change of coordinates}
High degree alone allows a single term. To bound the number of
terms we resample basis coordinates, which detects how many
distinct coordinates each term uses.

\begin{theorem}[Exponential lower bound on the number of Hermite terms]\label{th:hermitesparse}
Fix a positive lower bound $p$
on success probability. There exist $\epsilon,c>0$ with the
following property for Gaussian inputs. If a cube map $f$
satisfies $\Pr\{D_{a,A}(f(G))\le\epsilon\}\ge p$ and a vector
polynomial $P$ has $\E\|P(G)-f(G)\|^2\le\epsilon N$, then in
\emph{every}
orthonormal coordinate system of the $MN$ raw entries its
expansion in normalized product Hermite polynomials has at least
$e^{cN}$ distinct multi-indices with nonzero vector coefficient.
This bound holds at every degree and also applies to
signings with sufficiently small clipped deficit $V_A$.
\end{theorem}
We count a multi-index once even if it contributes to several
output coordinates. All coordinates use the same basis.

\subsection{Resampling arbitrary orthogonal coordinates}\label{sec:rotres}

Given the record of Theorem~\ref{th:hybrid}, possibly empty,
write $G=m_{\meas}+\sum_i Z_i U_i$ in any record-measurable
orthonormal basis of the unmeasured space. Replace each $Z_i$
independently by a fresh standard normal with probability $\delta$.
Both endpoints reproduce the record and basis, so this channel
is reversible. We prove \eqref{eq:sharpnoise} uniformly over
these bases. Fix the independent coins.

For a preliminary power bound suppose there are failures as
in \eqref{eq:pinrates}, at vanishing errors and probability
$e^{-D_N}$. Apply Section~\ref{sec:encoding} to the residual
normals. The positive kernel comparison holds given each
record and hence after integration, with the record kept
common. Encode $Z_i$ by the cell of a standard normal $H_i$
and an independent uniform seed within the cell. The comparison
gives shared seeds, correlation $1-c_m\delta^2$ on the $H_i$,
vanishing error and negative log probability
$O(\sqrt{N(D_N+1)})=o(N\delta^2)$ for every fixed cell count $m$.

Replace $Z_i$ by $H_i$ only in the matrix argument of $D_{a,A}$. The errors are
conditionally independent, centered, uniformly subgaussian and
have uniformly small variance for large $m$, by quantile
approximation. By \eqref{eq:roterror} the operator error at
normalized scale is below any fixed tolerance except with
probability $e^{-c_m' N}$, uniformly in the record.
The new first matrix is standard Gaussian unconditionally.
The selector recovers the record and can reconstruct the
encoded input using the shared seeds. The predictor can restore
the known projection of a noisy copy before encoding its residuals.
Taking the tolerance small contradicts Theorem~\ref{th:hybrid}.

The marginals are Gaussian and, as $\delta\to0$, the residual
differences satisfy \eqref{eq:roterror} conditionally. This gives
\eqref{eq:doublefixed}, so doubling as in Section~\ref{sec:sharpnoise}
yields the linear exponent.

\paragraph{Hermite terms involving many distinct coordinates.}
Let $f_{\ge}$ be the sum of the terms in the conditional
Hermite expansion of $f$ that use at least $\gamma N$ distinct
residual coordinates. For any cube map with
$\Pr\{D_{a,A}(f(G))\le\epsilon\}\ge p/2$, take $\epsilon$ sufficiently
small for the rotated bound. For some $\gamma,b>0$,
\begin{equation}\label{eq:highsupport}
          \E\langle f_{\ge},P\rangle/N\ge b
          \quad\text{if}\quad \E\|P-f\|^2\le\epsilon N .
\end{equation}
Indeed choose $\delta=L/N$ so the rotated bound is below $p/4$.
Taking the same rule on both inputs forces expected squared
change at least $c_pN$. The part below the cutoff contributes
at most $2\gamma LN$ by orthogonality, since a component on
$k$ coordinates has correlation $(1-\delta)^k$. The rest
contributes at most $2\E\|f_{\ge}\|^2$. Choose $\gamma$ small,
then use Cauchy--Schwarz to replace one copy of $f_{\ge}$ in
its squared norm by $P$, with error at most $\sqrt\epsilon$ after division by $N$.

\subsection{Counting coefficients}\label{sec:hermitesparse}

\begin{proof}[Proof of Theorem~\ref{th:hermitesparse}]
Let $h_j=(-1)^j\phi^{(j)}/(\sqrt{j!}\,\phi)$ be the normalized
probabilists' Hermite polynomial. There is an absolute $\theta<1$ with
\[
                      \E|h_j(Z)|\le\theta\quad(j\ge1)
\]
for a standard normal $Z$. Indeed the inequality is strict
for each $j$ by Cauchy--Schwarz. On $[-R,R]$ the integral
of $|h_j|\phi$ is at most
\[
      \frac{2R}{2\pi\sqrt{j!}}
                      \int_{\R}|t|^j e^{-t^2/2}\,dt
                 =O_R(j^{-1/4})
\]
by the Fourier formula for $\phi^{(j)}$ and Stirling's formula.
On the complement use Cauchy--Schwarz and then let $R\to\infty$.

Write $P=\sum_\beta c_\beta\prod_i h_{\beta_i}(Z_i)$, with
multi-indices $\beta$ and vector coefficients $c_\beta$. Let
$P_{\ge}$ retain the terms with $\#\{i:\beta_i>0\}\ge\gamma N$. Conditional on the
record, orthogonality, the cube bound and independence give
\begin{equation}\label{eq:hermitesmall}
 \left|\E[\langle f_{\ge},P\rangle\mid\meas]\right|
 =\left|\E[\langle f,P_{\ge}\rangle\mid\meas]\right|
 \le \sqrt N\,\theta^{\gamma N}\sum_\beta\|c_\beta\|.
\end{equation}
For the empty record \eqref{eq:highsupport} forces
$\sum_\beta\|c_\beta\|/\sqrt N\ge b\theta^{-\gamma N}$.
Since $\sum_\beta\|c_\beta\|^2=\E\|P\|^2\le4N$, Cauchy--Schwarz
forces exponentially many terms. The bound is uniform over
bases. For signings use $D_{a,A}\le2V_A$.
\end{proof}

\subsection{Ordinary monomials and cancellation}\label{sec:ordinary}

A single ordinary monomial can expand into exponentially many
Hermite terms. Thus counting Hermite terms alone says little
about the size of a monomial expansion. We also need to control
cancellation among monomials with arbitrary coefficients.

\begin{corollary}\label{cor:monomial}
Under the hypotheses of Theorem~\ref{th:hermitesparse}, let $l$
be the number of ordinary monomials of $P$ in any orthonormal
coordinate system and $d$ the largest individual exponent,
taking both at least one by convention. Then
\begin{equation}\label{eq:monomials}
                   d(d+\log N)\log(2l)\ge cN .
\end{equation}
In particular, fixed individual exponents require at least
$\exp(c_d N/\log N)$ monomials, uniformly in the total degree.
For multilinear polynomials the
stronger exponential bound follows directly from
Theorem~\ref{th:hermitesparse}.
\end{corollary}

\begin{proof}
Write $n=MN$ and $v_j(z)=z^j/(\E Z^{2j})^{1/2}$ for
$Z\sim\mathcal N(0,1)$. Use the normalized monomials
$V_\beta=\prod_{i\le n}v_{\beta_i}(Z_i)$ in the indicated
coordinates. Here $\langle\cdot,\cdot\rangle$ on scalar functions
denotes integration of their product under the Gaussian law.
Write $P=\sum c_\beta V_\beta$ with at most $l$
nonzero vector coefficients. We first prove the estimate
\begin{equation}\label{eq:grammono}
   H:=\max_\beta\|c_\beta\|
                 \le \|P\|_{L^2}
                    \exp\{C d(d+\log(2n))\log(2l)\}.
\end{equation}
We can suppose $H>0$. Choose $\nu$ attaining the maximum
and take the scalar component in direction $c_\nu/H$,
writing $a_\beta$ for its coefficients. For complex $z$ define
\[
  F(z)=\sum_\beta a_\beta\,\langle V_\beta,V_\nu\rangle
                               z^{\#\{i:\beta_i\ne\nu_i\}} .
\]
Then $F(0)=H$ and $|F(z)|\le lH$ on $|z|\le R=1+1/(8d)$.
Indeed two different univariate powers of opposite parity are
orthogonal, and the largest correlation among unequal powers
of the same parity occurs for $d,d-2$ when $d\ge2$. This follows
from the Gaussian moment ratios, since moving the smaller
exponent up by two towards the larger increases the correlation.
The largest ratio is $\sqrt{(2d-3)/(2d-1)}\le1/R$.

For each $j\le d$ choose the dual polynomial $w_j$ with
$\langle w_j,v_k\rangle=\one_{\{j=k\}}$ for $0\le k\le d$
and $\|w_j\|_2\le 4^d$. For this bound, expand the normalized
Hermites up to $d$ in the $v_k$ basis. The absolute coefficient
of $v_k$ in $h_i$ for $i-k=2s\ge0$ is
\[
       \frac{\sqrt{i!}\sqrt{\E Z^{2k}}}{2^s s! k!}
          \le \sqrt{\binom ik}\,2^{k/2}\le 2^d .
\]
Using the column of these coefficients as the coordinates of
$w_j$ in the Hermite basis proves the claim. Now $F(z)$ is the
bilinear integral pairing of the scalar polynomial with
\[
              \prod_{i\le n}
                    \big(v_{\nu_i}+(1-z)(w_{\nu_i}-v_{\nu_i})\big).
\]
Each difference is orthogonal to $v_{\nu_i}$. Consequently
$|F(z)|\le e\|P\|_{L^2}$ when $|1-z|\le 4^{-d}/\sqrt n$,
by multiplying the univariate squared norms.

The map $w=R(z-1)/(R^2-z)$ takes $|z|<R$ onto the unit disk
and sends $0$ to $-1/R$. Its inverse $z=R(1+Rw)/(R+w)$ sends
$|w|\le r=4^{-d}/(8\sqrt n)$ into $|1-z|\le4^{-d}/\sqrt n$.
Hadamard's three-circle inequality gives
\[
       H\le (e\|P\|_{L^2})^\theta(lH)^{1-\theta},
       \qquad
       \theta=\frac{\log R}{\log(1/r)}
                    \ge\frac{c}{d(d+\log(2n))}.
\]
This proves \eqref{eq:grammono}.

The product noise operator $T_z$ multiplies each orthogonal component
depending on the coordinate set $I$ and centered separately in
each of its coordinates by $z^{|I|}$. For some absolute $R_0>1$,
\[
      \E\big|\E v_j+z(v_j-\E v_j)\big|\le1
                         \qquad (|z|\le R_0,\ j\ge1).
\]
Indeed on $|z|\le1$ the second moment is at most one.
The first absolute moment is strictly smaller than one since
the modulus is nonconstant for $z\ne0$ and $|\E v_j|<1$.
Compactness extends the bound past the unit disk for each $j$.
Stirling gives $\E|v_j|=\E|Z|^j/(\E|Z|^{2j})^{1/2}\to0$,
so radius two works for all large $j$.

Conditionally on the record put
$J(z)=\E[\langle f,T_zP\rangle\mid\meas]/N$.
The tensor bound and $|f_i|\le1$ give $|J(z)|\le lH/\sqrt N$
on $|z|\le R_0$. Summing Cauchy's coefficient estimates from
$\lceil\gamma N\rceil$ upwards yields
\[
 |\E[\langle f_{\ge},P\rangle\mid\meas]|/N
       \le C R_0^{-\gamma N}lH/\sqrt N .
\]
For the empty record, \eqref{eq:grammono} makes this exponentially
small if \eqref{eq:monomials} fails for sufficiently small $c$,
contrary to \eqref{eq:highsupport}.
\end{proof}

\subsection{Sparse expansions in a data-dependent basis}
\label{sec:hybsparse}

\begin{corollary}\label{cor:hybsparse}
Fix $p>0$. After at most $\beta N^2$ exact
measurements as in Theorem~\ref{th:hybrid}, choose any
orthonormal basis of the unexplored subspace and a polynomial
$P$ in these coordinates, both measurably from the transcript.
Suppose a cube map $f$ satisfies
\[
 \Pr\{D_{a,A}(f(G))\le\epsilon\}\ge p,\qquad
 \E\|P-f(G)\|^2\le\epsilon N .
\]
For sufficiently small $\beta,\epsilon,c>0$, the Hermite
expansion of $P$ has at least $e^{cN}$ terms with probability
at least $p/2$ over the transcript. The ordinary monomial
bound \eqref{eq:monomials} also holds with probability at
least $p/2$, using the same conventions as Corollary~\ref{cor:monomial}.
\end{corollary}
\begin{proof}
If a bound fails, set $f,P$ to zero outside the transcripts
violating it. Success still has probability at least $p/2$,
and the approximation error only decreases. On retained transcripts
\eqref{eq:hermitesmall} or Cauchy's coefficient estimate above with
\eqref{eq:grammono} and $n\le MN$ gives
\[
 |\E[\langle f_{\ge},P\rangle\mid\meas]|/N
 \le e^{-c'N}(\E[\|P\|^2\mid\meas]/N)^{1/2}
\]
for small $c$. Average and use $\E\|P\|^2\le4N$ to contradict
\eqref{eq:highsupport}.
\end{proof}

\section*{AI Disclosure}
\addcontentsline{toc}{section}{AI Disclosure}
OpenAI Codex assisted with drafting and revising the text and proofs
throughout the paper, organizing the results and preparing the figures.
It assisted with the initialization and finite-precision analysis,
including the comparison in Section~\ref{sec:rotation}, and
with the prediction argument in Corollary~\ref{cor:jointsolver}.
It also helped develop the critical-window arguments in
Sections~\ref{sec:gaussiangap} and~\ref{sec:replacementgap},
including the coupling for independent replacement, and assisted
with Corollary~\ref{cor:roundlow} and the proofs in
Sections~\ref{sec:doubling}, \ref{sec:hybridprod} and~\ref{sec:hybcarry}
and Appendix~\ref{sec:predict}.
\begingroup
\raggedright
\phantomsection

\endgroup

\end{document}